\documentclass[12pt,letterpaper]{article}
\usepackage[utf8]{inputenc}
\usepackage{amsmath,amssymb,amsthm,mathtools}
\usepackage{booktabs}
\usepackage{array}
\usepackage{geometry}
\usepackage{comment}
\usepackage[square,authoryear]{natbib}
\usepackage{hyperref}
\hypersetup{colorlinks=true,linkcolor=blue!50!black,citecolor=blue!50!black,urlcolor=blue!50!black}
\usepackage{xcolor}
\usepackage{graphicx}
\usepackage{tikz}
\usetikzlibrary{arrows.meta,positioning}
\usepackage[most]{tcolorbox}
\usepackage{setspace}
\usepackage{etoolbox}
\AtBeginEnvironment{table}{\singlespacing}\AtBeginEnvironment{figure}{\singlespacing}\AtBeginEnvironment{tcolorbox}{\singlespacing}\AtBeginEnvironment{thebibliography}{\onehalfspacing}
\usepackage[font={singlespacing}]{caption}
\newtheorem{proposition}{Proposition}
\newtheorem{theorem}{Theorem}
\newtheorem{lemma}{Lemma}
\newtheorem{corollary}{Corollary}
\newtheorem{remark}{Remark}
\newtheorem{tool}{Lemma}

\newcommand{\E}{\mathbb{E}}
\newcommand{\pa}{\mathrm{Pa}}
\newcommand{\indep}{\perp\!\!\!\perp}
\newcommand{\nindep}{\not\!\perp\!\!\!\perp}
\newcommand{\TV}{d_{\mathrm{TV}}}
\newcommand{\KL}{\mathrm{KL}}

\tcbset{algo/.style={colback=white, colframe=black!45, coltitle=white, fonttitle=\bfseries\small, fontupper=\small, left=4pt, right=4pt}}

\title{Copula E-values for Conditional Independence, with Error Control on the Causal Skeleton}
\author{Elena Bortolato$^{1}$\thanks{Corresponding author: \texttt{elena.bortolato@cunef.edu}} \ and Enrico Roma$^{2}$\\[6pt]
{\normalsize $^{1}$CUNEF Universidad, Madrid, Spain}\\
{\normalsize $^{2}$Epilogy (Epidemiology in Dermatology and Evaluation of Therapeutics),}\\
{\normalsize IMRB, INSERM, Universit\'e Paris-Est Cr\'eteil, F-94010 Cr\'eteil, France}}
\date{}

\begin{document}
\maketitle
\tableofcontents

\begin{abstract}
Constraint-based causal discovery reconstructs the skeleton of a causal DAG from a sequence of adaptive, dependent conditional-independence (CI) tests, with unknown conditional laws. We propose copula e-values, nonparametric estimates of the growth-rate optimal model-X e-value: on the uniform scale of the conditional probability integral transforms, this e-value is the likelihood ratio given by the copula density of the transformed pair. We instantiate this idea in three variants. e-Lancaster estimates the copula density with a tensor-product Legendre expansion, capturing dependence in spread and skewness as well as in the mean; e-Lancaster-Z lets the expansion coefficients vary with the conditioning variables; and e-NCP uses a learned low-rank expansion. When the conditional laws are estimated, a doubly normalised e-value is doubly robust: an exact identity links its mean inflation to the product of the two calibration errors. Edge e-values, the minimum e-value of a pair over its tested conditioning sets, combined with e-BH or e-Bonferroni, control the FDR or FWER of the skeleton under arbitrary dependence, provided that a fixed separating set of each non-adjacent pair is tested. Simulations with nonlinear mechanisms show high power with low empirical FDR. On the Sachs protein network, our methods recover more consensus edges than competing approaches.
\end{abstract}


\section{Introduction}\label{sec:intro}

Testing conditional independence (CI) is a basic task in statistics, underpinning variable selection, confounding assessment, and the learning of graphical models. It is also intrinsically difficult: \citet{shah2020hardness} show that, over all distributions with a density satisfying $X\indep Y\mid Z$, no test can simultaneously (i) control type-I error at level $\alpha$ and (ii) have power greater than $\alpha$ against any alternative with a density.
 Any practical CI test must therefore leverage additional structure in the conditional laws. For instance, the Generalized Covariance Measure (GCM) of \citet{shah2020hardness} requires sufficiently accurate estimation of the conditional \emph{means} of $X$ and $Y$ given $Z$, while the model-X framework \citep{candes2018} assumes that the conditional law of $X$ given $Z$ is known. In practice, many CI tests effectively reduce the problem to detecting dependence in conditional means, even though CI is a fully distributional property. As a result, departures from conditional independence that manifest in higher-order features---such as conditional variances, skewness, or tail behavior---without shifting the mean might remain undetected.  A first goal of this work is therefore a CI test that detects dependence in the whole conditional law, not only in the mean, while keeping finite-sample validity.  

{
Causal discovery is the application that motivates this work. Its goal is to recover the directed acyclic graph (DAG) that generated the data, which observational data identify only up to a Markov equivalence class, represented by a completed partially directed acyclic graph (CPDAG) \citep{spirtes2000}. Constraint-based methods such as the PC algorithm first estimate the \emph{skeleton}, the undirected version of the graph, from many CI tests $X_i\indep X_j\mid X_S$, and then orient as many of its edges as the CPDAG allows. With an oracle that answers every CI query correctly, PC recovers the CPDAG exactly; with statistical tests, two difficulties arise. First, the tests are numerous and dependent: they share the data, and each pair is tested with several conditioning sets. They are also chosen adaptively: which tests are run depends on the outcomes of earlier ones. Second, errors propagate: a true edge removed by mistake shrinks the neighbor sets used later, so that the separating set of another pair may never be tested and a false edge survives \citep[Sec.~5.1]{strobl2019pcp}.}
 
Deciding whether an edge belongs to the skeleton cannot rest on a single CI test, since each pair is probed with several conditioning sets, and controlling each test does not control the graph: error control on the skeleton needs one edge-level statistic per pair, followed by a multiple-testing procedure over the pairs. PC$_{\mathrm{fdr}}$ \citep{li2009pcfdr} and PC-p \citep{strobl2019pcp} take as edge statistic the largest p-value over the conditioning sets tested for the pair, and \citet{leiner2025scalable} target subgraph-level guarantees, also with p-values. Two issues remain open. The edge p-values come from dependent tests that share the data and the conditioning sets, and are not known to satisfy the positive dependence under which BH \citep{bh1995} is valid; the Benjamini--Yekutieli correction \citep{by2001}, valid under any dependence, costs a factor $\log m$ in power, with $m$ the number of hypotheses. And these guarantees assume that every CI test is correctly specified, which fails when the conditional laws are estimated. The e-BH procedure \citep{wang2022ebh} controls the FDR of e-values under arbitrary dependence, but, to our knowledge, edge-level e-values have not been proposed, and the effect of estimated conditional laws on graph-level error control is not understood. The second goal of this work is skeleton-level error control that holds whatever the dependence among the edges, with estimated and possibly misspecified conditional laws.

\subsection{Motivating examples} 
\subsubsection{Dependence beyond the mean.} 
Table~\ref{tab:motivating1} shows on a single test why targeting the conditional mean is not enough. When $X$ changes only  the spread of $Y$, the distilled conditional randomisation test, which uses the residual covariance, rejects in 16\% of the runs, and the predictor-based e-values of \citet{reyero2026sequential}, which bet on a squared-error loss, in none; our e-value,  which estimates the whole copula density of the transformed pair and lets it vary with $Z$ (e-Lancaster-Z, Section~\ref{sec:zlanc}), rejects in every run, and it also detects a quadratic dependence that the residual covariance misses and an effect of $X$ whose sign changes with $Z$. All tests keep the level under the null.

\begin{table}[htbp]\centering\footnotesize
\caption{Single test of $X\indep Y\mid Z$, $n=1000$, 100 runs: rejection rate of $e\ge20$ (of $p\le0.05$ for the dCRT). $Z$ and $X$ are independent standard normal; null: $Y=0.5Z+\varepsilon$; quadratic: $Y=0.5(X^2-1)/\sqrt2+0.5Z+\varepsilon$; variance only: $Y=(0.4+0.6|X|)\varepsilon+0.5Z$; effect modification: $Y=0.5ZX+0.5Z+\varepsilon$. All methods use the same sample split and estimated conditional laws.}\label{tab:motivating1}
\begin{tabular}{lccc}\toprule
dependence & e-Lancaster-Z & predictor-based e & dCRT\\\midrule
none (null) & 0.00 & 0.01 & 0.04\\
quadratic, in the mean & 1.00 & 1.00 & 0.10\\
in the variance only & 1.00 & 0.00 & 0.16\\
effect modification & 1.00 & 1.00 & 0.05\\
\bottomrule\end{tabular}
\end{table}

\subsubsection{Error control beyond the single test.} Natural edge-selection rules can fail to recover the skeleton even when all e-values are valid (Table~\ref{tab:motivating}). For instance, PC's rule~A retains an edge whenever every (valid) CI test for that pair satisfies $e\ge 1/\alpha$. This controls each individual test, but not the false discoveries in the resulting graph: with e-values calibrated so the null tail nearly attains Markov's bound, the skeleton FDR is 0.555, even under an exhaustive search. Rule C applies e-BH only to the $m_A$ edges kept by rule A, with family size $m_A$ instead of the number of pairs: each of these edges has $e\ge1/\alpha\ge1/q=m_A/(q\,m_A)$, so e-BH keeps all of them and rows A and C coincide; the error is to choose the family after the selection. Rule B applies e-BH to all the CI tests run by the search and keeps a pair when every one of its tests is rejected; it controls the errors among tests, not among edges, and under PC-stable its FDR reaches 0.114. Only e-BH over one e-value per pair, the smallest over its tested conditioning sets (rule D), stays below $q$ in both examples; Proposition~\ref{prop:edge} shows why.

\begin{table}[htbp]\centering\footnotesize
\caption{Error control on the skeleton needs an edge-level correction. Setting~(a): random DAGs with 30 nodes and 5 linear Gaussian edges, exhaustive search over $|S|\le3$, e-values $e=10^4$ if $p\le2\cdot10^{-5}$, $e=20$ if $2\cdot10^{-5}<p\le0.04$ and $e=0$ otherwise, from the exact Fisher-$z$ p-value (a valid calibrator, with $\Pr(e\ge20)=0.04$ under the null), 100 runs. Setting~(b): random twelve-node DAGs with nonlinear edges, PC-stable search with $|S|\le3$, e-Lancaster e-values, 200 runs. $n=1000$, $q=0.1$, $\alpha=0.05$. Monte Carlo standard errors in brackets. Underlined: FDR above $q$.}\label{tab:motivating}
\begin{tabular}{lcccc}\toprule
& \multicolumn{2}{c}{Setting (a)} & \multicolumn{2}{c}{Setting (b)}\\
\cmidrule(lr){2-3}\cmidrule(lr){4-5}
rule & FDR & power & FDR & power\\\midrule
A: every test of the pair has $e\ge1/\alpha$ (PC) & \underline{0.555 (0.012)} & 1.00 (0.00) & 0.030 (0.004) & 0.91 (0.01)\\
B: e-BH over all CI tests & 0.000 (0.000) & 1.00 (0.00) & \underline{0.114 (0.006)} & 0.92 (0.01)\\
C: e-BH over the edges kept by A & \underline{0.555 (0.012)} & 1.00 (0.00) & 0.030 (0.004) & 0.91 (0.01)\\
D: e-BH over the edge e-values of all pairs & 0.000 (0.000) & 1.00 (0.00) & 0.025 (0.003) & 0.88 (0.01)\\
\bottomrule\end{tabular}
\end{table}

\subsection{Preview of contributions}

The paper makes three contributions, two on the test and one on its use in causal discovery, each addressing a gap that existing methods leave open.
\begin{enumerate}\renewcommand{\labelenumi}{(\roman{enumi})}
\item[(i)] \textbf{A nonparametric estimator of the optimal model-X e-value.} Against an alternative under which $Y$ has conditional density $q(y\mid x,z)$, the growth-rate optimal model-X e-value is $q(y\mid x,z)/q(y\mid z)$; \citet{grunwald2024modelx} characterise it but do not estimate it. After the conditional transforms $U=F_{X\mid Z}(X\mid Z)$ and $V=F_{Y\mid Z}(Y\mid Z)$ it is the conditional copula density of $(U,V)$ given $Z$, equal to one under the null (equation~\eqref{eq:gro} and Remark~\ref{rem:copulascale}). We estimate it by a Legendre expansion with sample moments as coefficients (e-Lancaster; \citealp{neyman1937,lancaster1958}), by the same expansion with coefficients depending on $Z$ (e-Lancaster-Z), and by a low-rank expansion learned by a neural network (e-NCP). The score is nonparametric; the conditional distribution functions that define $U$ and $V$ are estimated with a model chosen by the user.

\item[(ii)] \textbf{Double normalisation and double robustness.} In causal discovery the transforms $\hat U=\hat F_{X\mid Z}(X\mid Z)$ and $\hat V=\hat F_{Y\mid Z}(Y\mid Z)$ are estimated, and clipping and discretisation break their uniform marginals even under the null. Sinkhorn scaling of the bivariate grid restores them and makes the e-value exact if \emph{either} conditional law is known. When both are estimated, an exact identity gives the mean of the e-value as $(1+\lambda\beta)^{n_1}$, with $\beta$ driven by the product of the two calibration errors (Theorems~\ref{thm:dr} and~\ref{thm:drz}), and any FDR or FWER guarantee inflates by at most this factor. The factor tends to one when both conditional models are consistent; with one consistent and one misspecified model it stays bounded for a balanced split but does not tend to one, and with both misspecified it grows with $n_1$.

\item[(iii)] \textbf{Edge e-values for causal discovery.} For a pair $(i,j)$, the edge e-value $E_{ij}=\min_S e_{ij\mid S}$ is the smallest e-value over the conditioning sets $S$ tested for the pair. With e-BH or e-Bonferroni it controls the FDR or the FWER of the skeleton under arbitrary dependence among the tests, using only the Markov property: faithfulness is needed to detect the true edges, not to control the false ones. The guarantee holds whenever a fixed separating set of every non-adjacent pair is tested, which an exhaustive search over sets of size at most the largest in-degree ensures and adaptive PC searches may not. With estimated conditional laws the error rates inflate by at most the factor of (ii), and the skeleton is recovered consistently (Theorems~\ref{cor:dr} and~\ref{thm:consistency}).

\end{enumerate}

\subsection{Related work}

CI tests differ in what must be correct for them to be valid, and in how they treat $X$ and $Y$. Both points matter here: our goal is finite-sample validity when the conditional laws are estimated, and in causal discovery every variable plays the role of $X$ in some tests and of $Y$ in others.

\emph{Classical tests} typically treat $X$ and $Y$ symmetrically: they adjust \emph{both} variables for $Z$ (explicitly or implicitly), so the test statistic is invariant to swapping $X$ and $Y$. For instance, Fisher-$z$ tests partial correlations and is exact for linear Gaussian data; its nonparanormal version \citep{harris2013npn} applies it to normal scores. KCI \citep{zhang2011kci} is a nonparametric kernel test with cost $O(n^3)$, and RCIT \citep{strobl2019rcit} approximates it with random Fourier features at a cost linear in $n$. The GCM \citep{shah2020hardness} tests the covariance of the residuals of two regressions on $Z$ and detects dependence in the conditional means; its weighted version \citep{scheidegger2022wgcm} multiplies the residual products by functions of $Z$ and also detects dependence that changes with $Z$. Validity is asymptotic and requires the models of both variables to be estimated well enough; for the GCM, and for the test of \citet{zhang2026drci}, which estimates both conditional laws with generative networks, it is enough that the \emph{product} of the two estimation errors is small, a property called double robustness.

\emph{Model-X tests} \citep{candes2018} treat the two variables asymmetrically. The law of $X$ given $Z$ is assumed known and is used to resample $X$ or to normalise a likelihood ratio; nothing is assumed on $Y$, which the statistic may use in any way, for instance through a predictor fitted by machine learning. If the law of $X$ given $Z$ is correct the test is exact in finite samples, whatever the statistic. The distilled CRT \citep{liu2022dcrt} makes it cheap, and \citet{niu2024reconciling} show that with a residual statistic and both laws estimated it is doubly robust like the GCM. E-values entered CI testing in this setting: \citet{shaer2023modelx} and \citet{grunwald2024modelx}, who characterise the growth-rate optimal model-X e-value $q(y\mid x,z)/q(y\mid z)$, and the sequential kernel test of \citet{he2026skci}. Concurrently with us, \citet{reyero2026sequential} bet with the loss of a predictor of $Y$ at the observed $X$ and at a copy of $X$ drawn from its law given $Z$; they bound the inflation of their e-values by a product of an error in the law of $X$ and an error of the predictor of $Y$, and with a squared-error loss they detect dependence in the conditional mean. In causal discovery, however, model-X is circular: every variable plays the role of $X$ in some test, and knowing all these conditional laws amounts to knowing the joint law, and hence the graph. The laws must be estimated, and the exactness of model-X becomes approximate.

Outside the conditional setting, e-value tests of independence bet with a kernel witness \citep{podkopaev2023skit}, a trained classifier \citep{podkopaev2023predictive} or the cell frequencies of a grid of ranks \citep{henzi2024rank}; binning spreads the evidence over many cells and is weak against smooth departures (Supplementary Section~\ref{app:eindep}).

Our score descends from the smooth tests of goodness of fit. \citet{neyman1937} embedded the uniform density in a family generated by the shifted Legendre polynomials, which has power against departures in the first $K$ moments, where omnibus tests such as Pearson's $\chi^2$ \citep{pearson1900} have little \citep{rayner1989}; \citet{lancaster1958} extended such expansions to bivariate laws, which on the rank scale give smooth tests of independence \citep{kallenberg1999}. We use the truncated expansion not as a statistic but as the alternative density, estimated on one half of the data and evaluated as a likelihood ratio on the other, with the order $K$ averaged over rather than selected. \citet{szabadvary2026legendre} also bet with shifted Legendre polynomials, on conformal p-values, to test exchangeability. Our e-values combine the classical and the model-X views. Like the partial copula \citep{bergsma2011partial}, its weighted version \citep{bianchi2023wpc} and the partial-copula test of \citet{petersen2021qr}, which estimates the conditional transforms by quantile regression, they treat $X$ and $Y$ symmetrically, through their conditional transforms; these tests return p-values whose validity is asymptotic and requires both conditional models to be estimated well. Like model-X e-values, they are exact in finite samples, here when \emph{either} conditional law is correct; when both are estimated, an exact identity bounds the inflation of their mean by the product of the two calibration errors. Table~\ref{tab:positioning} in Supplementary Section~\ref{app:methods} summarises these works.

\subsection{Organisation of the paper}
The remainder of the paper is organized as follows. Section~\ref{sec:background} recalls e-values and multiple testing. Section~\ref{sec:method} presents the test, its variants, and the theory with estimated conditional laws. Section~\ref{sec:causal} applies it to causal skeleton learning, with edge e-values and their error control. Section~\ref{sec:exp} reports simulations and the analysis of the Sachs data, and Section~\ref{sec:disc} concludes. Proofs and additional results are deferred to the Supplementary Material.

\section{Background on e-values}\label{sec:background}

\subsection{E-values}
An e-value for a null hypothesis $H$ is a statistic $E\ge0$ with $\E_P[E]\le1$ for every $P\in H$. Rejecting when $E\ge1/\alpha$ has level $\alpha$, since by Markov's inequality $\Pr_P(E\ge1/\alpha)\le\alpha\,\E_P[E]\le\alpha$. Large values are evidence against $H$, and $E$ can be read as the payoff of a fair bet against $H$: one pays one unit and receives $E$, which under $H$ does not gain on average \citep{ramdas2023game}. Three operations preserve e-values. \emph{Averaging:} any average of e-values is again an e-value, whatever their dependence, since $\E_P[\sum_kw_kE_k]=\sum_kw_k\E_P[E_k]\le1$ for weights $w_k\ge0$ summing to one. \emph{Multiplying conditionally valid factors:} if $W_1,\dots,W_n\ge0$ satisfy $\E_P[W_t\mid W_1,\dots,W_{t-1}]\le1$, their product is an e-value; in particular, for a score $h\ge0$ with $\E_P[h]\le1$ and a betting fraction $\lambda\in[0,1]$, the product $\prod_t\{1-\lambda+\lambda h(D_t)\}$ over independent observations $D_t$ is an e-value, and $1-\lambda$ protects it against values of $h$ close to zero. \emph{Calibrating p-values:} if $p$ is a p-value and $f:[0,1]\to[0,\infty)$ is decreasing with $\int_0^1f(u)\,du\le1$, then $f(p)$ is an e-value \citep{vovk2021evalues}; for instance $f(p)=\alpha^{-1}\mathbf 1\{p\le\alpha\}$, or the calibrator $f(p)=(1-p+p\log p)/\{p(\log p)^2\}$.

For a simple null $P$ and an alternative $Q$, the canonical e-value is the likelihood ratio $dQ/dP$, which maximises the growth rate $\E_Q\log E$ among all e-values \citep{grunwald2024safe}: for any $E$ with $\E_P[E]\le1$, Jensen's inequality gives $\E_Q\log E-\E_Q\log(dQ/dP)=\E_Q\log(E\,dP/dQ)\le\log\E_P[E]\le0$. For conditional independence the null is composite. In the model-X setting \citep{candes2018} the law $P_{X\mid Z}$ of $X$ given $Z$ is known and the null consists of all laws of $(X,Y,Z)$ under which $X$ has that conditional law and is independent of $Y$ given $Z$; against an alternative under which $Y$ has conditional density $q(y\mid x,z)$, the growth-rate optimal e-value is
\[
\frac{q(Y\mid X,Z)}{q(Y\mid Z)},\qquad q(y\mid z)=\int q(y\mid x',z)\,dP_{X\mid Z}(x'\mid z),
\]
whose mean is one under every law in the null, because given $(Y,Z)$ the variable $X$ has law $P_{X\mid Z}$ \citep{grunwald2024modelx}.

\subsection{Multiple testing with e-values}\label{sec:ebh}

Consider $m$ null hypotheses $H_1,\dots,H_m$, for instance the CI hypotheses tested in a study, with e-values $e_1,\dots,e_m$, and let $\mathcal N$ be the set of true nulls. Bonferroni ($p_k\le\alpha/m$, or $e_k\ge m/\alpha$) controls the FWER under any dependence. BH \citep{bh1995} controls the FDR only for independent or positively dependent p-values, and its Benjamini--Yekutieli variant pays a factor $\sum_{k\le m}1/k\approx\log m$ under arbitrary dependence. e-BH \citep{wang2022ebh} orders the e-values $e_{(1)}\ge\dots\ge e_{(m)}$ and rejects the $k^*$ largest, with
\begin{equation}\label{eq:ebh}
k^*=\max\Big\{k:\ e_{(k)}\ge\frac{m}{q\,k}\Big\};
\end{equation}
it controls the FDR at level $q$ under \emph{any} dependence, with no correction. With $R=k^*$ rejections, every rejected $k$ has $e_k\ge m/(qR)$, so $\mathbf 1\{k\text{ rejected}\}/\max(R,1)\le q\,e_k/m$. Hence
\[
\mathrm{FDR}=\E\sum_{k\in\mathcal N}\frac{\mathbf 1\{k\text{ rejected}\}}{\max(R,1)}\le\frac qm\sum_{k\in\mathcal N}\E[e_k]\le q\,\frac{|\mathcal N|}{m}\le q .
\]
The bound uses only $\E[e_k]\le1$ for each true null, which is why dependence does not matter.

In a graph the hypotheses of interest are the edges, not the CI tests that the search runs; Section~\ref{sec:causal} shows why the difference matters and defines e-values for edges.

\section{The proposed test}\label{sec:method}

For random variables $X$, $Y$ and $Z$, we construct an e-value for $X\indep Y\mid Z$. The idea is to remove $Z$ before measuring dependence: each of $X$ and $Y$ is transformed by its conditional distribution function given $Z$, and under the null the two transforms are independent and uniform, whatever the laws of the variables. On this scale the optimal e-value is a density on the unit square whose null value is known, equal to one, so that conditional independence reduces to testing a copula against the uniform. We estimate this density on one half of the data, with a truncated orthogonal expansion, a neural network or a kernel estimator, and bet with it on the other half. The resulting e-value is exact when either conditional law is known; when both are estimated, its excess over one is a product of the two estimation errors, so that a good model for one of the two variables suffices. The construction applies to discrete and mixed variables through a randomised transform, and to many tests at once at a cost that grows linearly with their number. It has limits: dependence that changes sign with $Z$ and cancels on average, and dependence at frequencies beyond the truncation of the expansion, are not seen, and a variant whose score depends on $Z$ addresses the first. In the experiments, the variables are the nodes $X_i$ of a graph, $X=X_i$, $Y=X_j$ and $Z=X_S$.

\subsection{A Lancaster e-value for conditional independence}\label{sec:lancaster}

We split the sample into a training half of $n_0$ points and a test half of $n_1$ points.

\paragraph{Step 1: conditional probability integral transforms.} The aim of Step~1 is to map $(X,Y)$ to the copula scale given $Z$.

Assume first, as in the model-X setting \citep{candes2018}, that the conditional distribution function $F_{X\mid Z}$ is known and continuous in $x$, and let $U=F_{X\mid Z}(X\mid Z)$. For $u\in(0,1)$ let $x_u(z)$ satisfy $F_{X\mid Z}(x_u(z)\mid z)=u$, so that $\{U\le u\}=\{X\le x_u(z)\}$ given $Z=z$. Three facts follow.
\begin{enumerate}\renewcommand{\labelenumi}{(\alph{enumi})}
\item \emph{$U$ is uniform and independent of $Z$, with or without the null.} Given $Z=z$, $\Pr(U\le u\mid Z=z)=\Pr\{X\le x_u(z)\mid Z=z\}=u$ for every $u$ and almost every $z$: $U$ given $Z=z$ is uniform on $[0,1]$ for almost every $z$. A conditional law that does not depend on $z$ means that $U$ is uniform and independent of $Z$.
\item \emph{Under the null, $U$ is independent of $(Y,Z)$.} If $X\indep Y\mid Z$,
\[
\Pr(U\le u\mid Y=y,Z=z)=\Pr\{U\le u\mid Z=z\}=\Pr\{X\le x_u(z)\mid Z=z\}=u,
\]
where the first equality is the null hypothesis.
\item \emph{Under the null, $U$ is independent of $V$ given the training half.} The transform of $Y$ uses an estimator $\hat F_{Y\mid Z}$ fitted on the training half (any nondecreasing function in $y$ taking values in $[0,1]$). We condition throughout on the training half and the fitted models, and write $\mathrm{train}$ for this conditioning. Then $V=\hat F_{Y\mid Z}(Y\mid Z)$ takes values in $[0,1]$ whether or not $\hat F_{Y\mid Z}$ is correct, and given $\mathrm{train}$ it is a fixed function of $(Y,Z)$. A test point is independent of the training half, so (b) holds given $\mathrm{train}$, and therefore $\Pr(U\le u\mid V,\mathrm{train})=u$: $U$ is uniform and independent of $V$.
\end{enumerate}
The two transforms play different roles: with known $F_{X\mid Z}$, $U$ is exact and uniform, whereas $V$ may carry an estimation error, and its law need not be uniform. The independence of the uniform $U$ from $V$, fact (c), is all that validity requires (Proposition~\ref{prop:valid}).

In our experiments both conditional laws are unknown. We therefore estimate $\hat F_{X\mid Z}$ and $\hat F_{Y\mid Z}$ on the training half and form the \emph{conditional copula pseudo-observations}
\[
\hat U=\hat F_{X\mid Z}(X\mid Z),\qquad \hat V=\hat F_{Y\mid Z}(Y\mid Z)
\]
on the test half.

Concretely, we use normal scores, a degree-2 polynomial regression of each variable on the conditioning set, and Gaussian residuals. The normal score of a value $x$ is the inverse-normal transform of its (smoothed) empirical rank among the training values: $s(x)=\Phi^{-1}\{(r+\frac12)/(n_0+1)\}$, where $r$ is the number of training values strictly below $x$; test points are scored against the training values, so $(r+\frac12)/(n_0+1)\in[\frac1{2(n_0+1)},1-\frac1{2(n_0+1)}]$ and the scores are finite. We regress $s(X)$ on the normal scores of the variables in $Z$ using an intercept, linear terms, and all squares and pairwise products (degree-2 polynomial features). Writing the fitted conditional mean as $\hat\mu(z)$ and the training residual standard deviation as $\hat\sigma$, we define $\hat F_{X\mid Z}(x\mid z)=\Phi\{(s(x)-\hat\mu(z))/\hat\sigma\}$, and analogously $\hat F_{Y\mid Z}(y\mid z)$.

With estimated $\hat F_{X\mid Z}$, $\hat U$ is no longer exactly uniform given $Z$, although under the null it is still independent of $Y$ given $Z$, being a function of $(X,Z)$. Assuming that $\hat U$ has a conditional density given $Z=z$, we write it as $1+a(u,z)$, $u\in[0,1]$, and call $a$ the \emph{calibration error} of $\hat F_{X\mid Z}$: $\int_0^1a(u,z)\,du=0$. The calibration error $b(v,z)$ of $\hat F_{Y\mid Z}$ is defined analogously from the conditional density $1+b(v,z)$ of $\hat V$ given $Z=z$; $a\equiv0$ (resp. $b\equiv0$) when $\hat F_{X\mid Z}=F_{X\mid Z}$ (resp. $\hat F_{Y\mid Z}=F_{Y\mid Z}$).

\begin{figure}[htbp]\centering
\includegraphics[width=\textwidth]{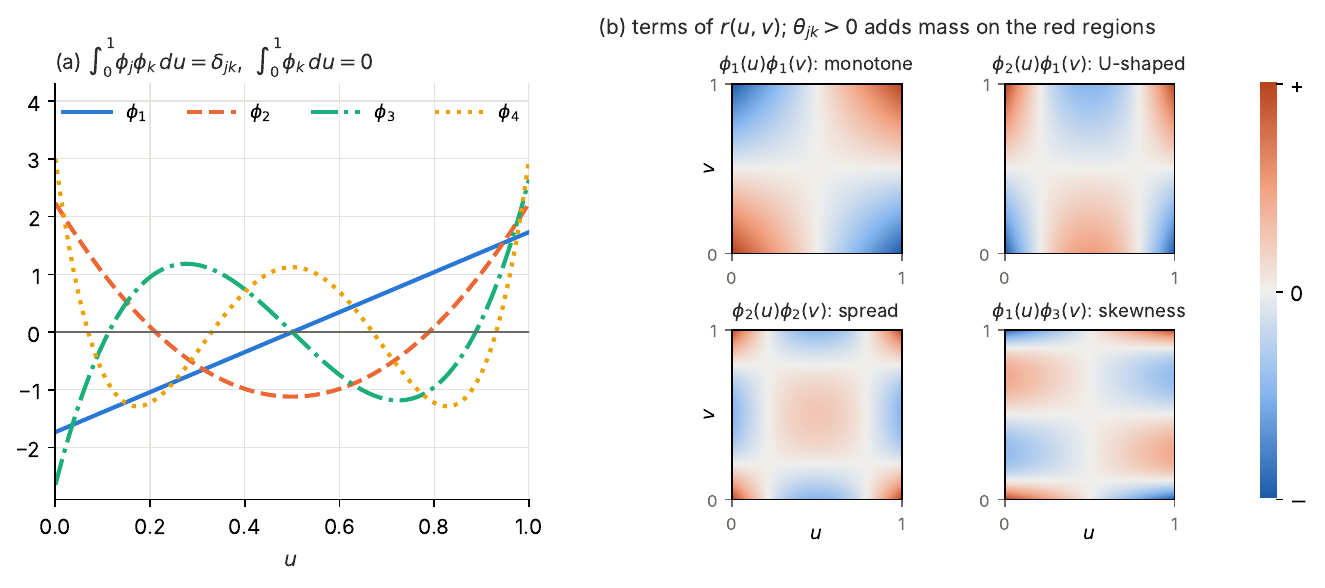}
\caption{(a) The shifted Legendre polynomials $\phi_1,\dots,\phi_4$, orthonormal for the uniform law on $[0,1]$. (b) Four tensor-product terms $\phi_j(u)\phi_k(v)$ of the expansion of $r$; a positive coefficient $\theta_{jk}$ adds probability to the red regions and removes it from the blue ones, without changing the uniform marginals.}\label{fig:legendre}
\end{figure}

\paragraph{Step 2: a Lancaster score.} As in Step~1, $U$ is exact for now ($a\equiv0$). Write the joint density of $(U,V)$ as $1+r(u,v)$: $r$ contains the dependence between $U$ and $V$, that is, the departure from conditional independence that we want to detect, and no calibration error of $U$; under the null and with exact transforms, $r\equiv0$. The calibration error $a$, a different departure, concerns only the law of $U$ and is treated in \S\ref{sec:robust}. We expand $r$ in the shifted Legendre polynomials $\phi_0\equiv1$ and $\phi_k(u)=\sqrt{2k+1}\,P_k(2u-1)$, for example $\phi_1(u)=\sqrt3(2u-1)$ and $\phi_2(u)=\sqrt5(6u^2-6u+1)$. They form an orthonormal basis of $L^2([0,1])$ for the \emph{uniform} law: $\int_0^1\phi_j\phi_k\,du=\delta_{jk}$, and $\int_0^1\phi_k\,du=0$ for $k\ge1$, so each $\phi_k$ has mean zero and variance one when $u$ is uniform (Figure~\ref{fig:legendre}a). Hence the products $\phi_j(u)\phi_k(v)$ form an orthonormal basis of $L^2([0,1]^2)$, and each is a pattern of dependence between $U$ and $V$ (Figure~\ref{fig:legendre}b): a positive coefficient on $\phi_1\phi_1$ moves mass to the diagonal (monotone dependence), on $\phi_2\phi_1$ makes $V$ large when $U$ is extreme (U-shaped dependence), on $\phi_2\phi_2$ makes $V$ more dispersed when $U$ is extreme (dependence in the spread), and on $\phi_1\phi_3$ changes the asymmetry of $V$ with $U$ (dependence in the skewness). Conversely, if all coefficients are zero, then $r\equiv0$ and $(U,V)$ is uniform on $[0,1]^2$: $U$ and $V$ are independent, which is the null.
On the training half we estimate $r$ by the truncated expansion
\[
\hat\theta_{jl}=\frac1{n_0}\sum_{t\in\mathrm{train}}\phi_j(U_t)\phi_l(V_t),\qquad \hat r_K(u,v)=\sum_{j,l=1}^{K}\hat\theta_{jl}\,\phi_j(u)\phi_l(v).
\]
The coefficient $\hat\theta_{11}$ is Spearman's rank correlation of $U$ and $V$. The coefficients are sample moments, so the score needs no bandwidth or training; since $\int_0^1\phi_j=0$ it is centred in both arguments, which the double robustness of Theorem~\ref{thm:dr} uses; and the $\phi_j$ are bounded and Lipschitz on $[0,1]$, which gives the rates of Proposition~\ref{prop:rates}. At small $K$ polynomials adapt poorly to oscillating or local dependence; e-NCP (\S\ref{sec:ncp}) learns the basis instead.

With exact transforms the joint density $c$ of $(U,V)$ is the copula density, the likelihood ratio of dependence against independence. In the basis above, $c=\sum_{j,k\ge0}\theta_{jk}\,\phi_j\otimes\phi_k$ with $\theta_{jk}=\E[\phi_j(U)\phi_k(V)]$, which is why sample moments estimate the coefficients. The terms with a zero index are fixed by the uniform marginals: $\theta_{00}=1$, and $\theta_{j0}=\E[\phi_j(U)]=0$, $\theta_{0k}=0$ for $j,k\ge1$. Hence
\[
c(u,v)=1+r(u,v),\qquad r(u,v)=\sum_{j,k\ge1}\theta_{jk}\,\phi_j(u)\phi_k(v),
\]
the expansion of \citet{lancaster1958} in its general form, with a full matrix of coefficients. Being a likelihood ratio, $1+r$ is the log-optimal e-value for $(U,V)$: betting with it maximises $\E\log e$, which then equals the Kullback--Leibler divergence from independence.

\paragraph{Step 3: a doubly normalised score.} The truncation at $K$ keeps the marginals of $1+\hat r_K$ uniform but may make it negative, so we clip it: $g_K=(1+\hat r_K)_+$. The clipped score is no longer a density with uniform marginals, since clipping adds mass: if $\int\hat r=0$ under independence, then $\E[(1+\hat r)_+]=1+\E[(1+\hat r)_-]\ge1$, so the clipped score alone is not an e-value. Validity needs exactly these two marginal conditions: $\int_0^1H(u,v)\,du=1$ for every $v$ makes $\E[H(U,V)]=1$ when $U$ is uniform and independent of $V$, and $\int_0^1H(u,v)\,dv=1$ for every $u$ does the same when $V$ is. Dividing $g_K$ by $\int_0^1g_K(u,v)\,du$ would restore the first and break the second, and it would require computing that integral numerically for every $v$. We obtain both conditions on a grid.
\begin{enumerate}
\item \emph{Grid.} Split $[0,1]$ into $B$ cells of width $1/B$ with centres $\xi_a=(a-\frac12)/B$, and form the $B\times B$ matrix $M_{ab}=\max\{g_K(\xi_a,\xi_b),\epsilon\}$, positive by the floor $\epsilon$.
\item \emph{Sinkhorn scaling} \citep{sinkhorn1967}. Divide every row of $M$ by its mean, then every column by its mean, and repeat until all row and column means are one. The row means are checked after each column sweep, so on exit the column means are exactly one and the row means are within a tolerance $\mathrm{tol}$ of one. Finally divide the matrix by $\max\{1,\max_a\bar M_a\}\in[1,1+\mathrm{tol}]$, where $\bar M_a$ is the mean of row $a$; then every row and column mean is at most one. Call the result $M^\star$.
\item \emph{Extension.} Let $H_K(u,v)=M^\star_{a(u)b(v)}$, where $a(u)$ is the cell containing $u$: $H_K$ is constant on each cell.
\end{enumerate}
Because $H_K$ is piecewise constant, its integrals are finite sums: for $v$ in cell $b$, $\int_0^1H_K(u,v)\,du=\frac1B\sum_aM^\star_{ab}$, the mean of column $b$, which is at most one; likewise $\int_0^1H_K(u,v)\,dv$ is a row mean. The two conditions therefore hold, as inequalities, with no numerical integration, which a continuous score would need. On the test half we compute
\begin{equation}\label{eq:condren}
e_{ij\mid S}=\prod_{t\in\mathrm{test}}\big\{1-\lambda+\lambda H_K(U_t,V_t)\big\},\qquad\lambda=\tfrac12 .
\end{equation}
We use $B=50$, $\epsilon=10^{-6}$ and $\mathrm{tol}=10^{-10}$, which typically takes a few tens of sweeps; the matrix is positive, so the scaling converges \citep{sinkhorn1967}, although the number of sweeps needed grows with the ratio of its largest to its smallest entry, and the implementation warns if $5000$ sweeps do not reach the tolerance. On exit all row and column means of $H_K$ are at most one and at least $1-2\,\mathrm{tol}$ (Remark~\ref{rem:numexact}). Mixing with one ($\lambda<1$) prevents a single near-zero factor from wiping out the product. The true density $c=1+r$ satisfies both conditions, since its marginals are uniform; Step~3 restores them after truncation and clipping.

\begin{proposition}[Validity]\label{prop:valid}
Let $X\indep Y\mid Z$, and let $H_K$ have row and column means at most one, as on exit from Step~3. If the continuous $F_{X\mid Z}$ is known, then $\E[H_K(U_t,V_t)\mid\mathrm{train},Y_t,Z_t]\le1$ for every test point; if the continuous $F_{Y\mid Z}$ is known, then $\E[H_K(U_t,V_t)\mid\mathrm{train},X_t,Z_t]\le1$. In both cases $\E[e_{ij\mid S}\mid\mathrm{train}]\le1$.
\end{proposition}
\noindent Since the row and column means are also at least $1-2\,\mathrm{tol}$, in both cases $\E[e_{ij\mid S}\mid\mathrm{train}]\ge(1-2\lambda\,\mathrm{tol})^{n_1}$, which for $\mathrm{tol}=10^{-10}$, $\lambda=\frac12$ and $n_1\le10^4$ is above $1-10^{-6}$: the e-value is exact up to a negligible loss, whichever law is known.
\begin{proof}
Given the training data, $H_K$ is fixed. If $F_{X\mid Z}$ is known, then given $(Y_t,Z_t)$ the value $V_t$ is fixed and $U_t$ is uniform, so the conditional mean is the column mean $\int_0^1H_K(u,V_t)\,du\le1$. If $F_{Y\mid Z}$ is known, the same argument with the roles exchanged gives the row mean $\int_0^1H_K(U_t,v)\,dv\le1$. Each mixed factor therefore has conditional mean at most one, and the test points are independent given the training data, so the mean of the product is the product of the means.
\end{proof}

\begin{remark}[Mixtures and symmetry]\label{rem:mix}
The truncation order $K$ is a tuning parameter. Since averages of e-values are e-values, we average the e-values obtained with $K\in\{1,4\}$, at no cost in validity:
\[
e_{ij\mid S}=\tfrac12\big(e_{ij\mid S,1}+e_{ij\mid S,4}\big),
\]
where $e_{ij\mid S,K}$ is \eqref{eq:condren} with truncation $K$. Here $K$ takes only the two values 1 and 4, not $1,\dots,4$. The construction is symmetric in the two variables: exchanging $X$ and $Y$ transposes the estimated coefficients and the matrix $M$, and the limit of the Sinkhorn scaling commutes with transposition; its finitely many sweeps, which end on the columns, commute with it only up to the tolerance. By Proposition~\ref{prop:valid} each e-value has mean at most one if either conditional law is correct, so the average has too. In the implementation, e-Lancaster is computed for one ordering of the pair. The choice of the truncation order is studied in Section~\ref{sec:kchoice}: a fixed small $K$ misses dependence it cannot represent, a fixed large $K$ loses power on simple dependence, and the mixtures are never far from the best fixed order.
\end{remark}

\begin{remark}[Unknown conditionals]\label{rem:unknown}
The default conditional model of Step~1 is a homoscedastic Gaussian location model on the normal-score scale; it is the default because it is simple and fast for thousands of tests. Since the normal score $s$ is a step function, the pseudo-observations $\hat U,\hat V$ are discrete given the training half, so the conditional densities $1+a$ and $1+b$ need not exist; this does not affect the theory, which uses only the probabilities of the cells of Step~3 (Remark~\ref{rem:cells}). With flexible regressions, such as the gradient-boosting model of \S\ref{sec:reyerograph}, the transforms of the training points that enter Step~2 should be computed out of fold, by cross-fitting within the training half, so that an overfitted regression does not shrink the training residuals.

The nonparametric part of the method is the Lancaster score of Step~2, not this conditional model: the e-value is defined whatever the estimator, but it is exact only if one of the two conditional laws is correct (Proposition~\ref{prop:valid}), and its approximate validity depends on the model through the calibration errors of Theorem~\ref{thm:dr}. \S\ref{sec:consistency-exp} replaces this default by consistent spline and neural models.
\end{remark}

\subsection{A Lancaster e-value that depends on the conditioning set}\label{sec:zlanc}

The score $g(U,V)$ of \S\ref{sec:lancaster} ignores $Z$. It detects every dependence between $X$ and $Y$ given $Z$ that survives in the joint law of the transformed pair $(U,V)$, but not dependence that changes with $Z$ and averages out, such as an effect of $X$ on $Y$ whose sign depends on $Z$ (effect modification). This is the blind spot of assumption (C3) in Theorem~\ref{thm:consistency}. The same loss of conditional dependence through the partial copula motivates the weighted partial copulas of \citet{bianchi2023wpc}, and its loss through the residual covariance the weighted GCM of \citet{scheidegger2022wgcm}. Since $\E[\phi_j(U)\phi_k(V)\mid Z=z]$ is the Lancaster coefficient of the conditional law of $(U,V)$ given $Z=z$, our remedy is to let the coefficients depend on $z$:
\[
r(u,v,z)=\sum_{j,k\le K}\theta_{jk}(z)\,\phi_j(u)\phi_k(v),\qquad \theta_{jk}(z)=\sum_{l=0}^{L}\Gamma_{l,jk}\,\psi_l(z),
\]
with $\psi_0\equiv1$ and $\psi_1,\dots,\psi_L$ the normal scores of the $L=|S|$ conditioning variables. The $\phi$'s describe the shape of the dependence on the copula scale, as in \S\ref{sec:lancaster}; the $\psi$'s describe how it changes with $z$, here linearly in the normal scores. The coefficients $\Gamma$ are fitted by ridge regression of the products $\phi_j(U_t)\phi_k(V_t)$ on $\psi(Z_t)$ over the training half, which gives $\hat\Gamma$; the penalty added to the residual sum of squares is $\mathrm{tr}(\Gamma^\top\Omega\Gamma)$ with $\Omega=\mathrm{diag}(0,1,\dots,1)$, so that the intercept is not penalised, and after division of the normal equations by $n_0$ it adds $\Omega/n_0$ to the empirical second-moment matrix of $\psi(Z)$ (Lemma~\ref{lem:zest}). Since test points are scored against the training values, $|\psi_l|\le\Phi^{-1}\{1-1/(2n_0+2)\}=O(\sqrt{\log n_0})$; the asymptotic theory of Supplementary Section~\ref{app:ztheory} assumes a bounded basis fixed in advance, which this basis satisfies only up to this logarithmic factor. For each test point the clipped score $(1+\hat r(\cdot,\cdot,Z_t))_+$ is doubly normalised as in Step~3, on $B=20$ cells, which gives a function $H(u,v,Z_t)$ with $\int_0^1H(u,v,Z_t)\,du=\int_0^1H(u,v,Z_t)\,dv=1$, and
\begin{equation}\label{eq:condrenz}
e_{ij\mid S}=\prod_{t\in\mathrm{test}}\big\{1-\lambda+\lambda H(U_t,V_t,Z_t)\big\}.
\end{equation}
The extra cost is small in the fit and larger in the normalisation: for each tested triple, one ridge regression, since the $K^2$ products share the regressors $\psi(Z_t)$; and one Sinkhorn scaling per test point instead of one per triple. This is \eqref{eq:condren} with one change: the score has $Z$ as a third argument. In \eqref{eq:condren}, $Z$ enters only through the transforms $U_t=F_{X\mid Z}(X_t\mid Z_t)$ and $V_t=F_{Y\mid Z}(Y_t\mid Z_t)$, and the score $H_K(u,v)$ is the same function for every value of $Z$; in \eqref{eq:condrenz} the score itself changes with $Z_t$. The e-value has mean at most one if either conditional law is correct, for the same reason as before: given $(V_t,Z_t)$, $U_t$ is uniform, or given $(U_t,Z_t)$, $V_t$ is uniform, and $H(\cdot,\cdot,Z_t)$ integrates to at most one in $u$ and in $v$, since the tolerance is checked and the final division of Step~3 applied for every test point. We use the average of this e-value and of the e-Lancaster e-value of \S\ref{sec:lancaster} (over $K\in\{1,4\}$), which we call \emph{e-Lancaster-Z}. Being an average, it is always at least half the e-Lancaster e-value, so in the worst case it needs twice the evidence to reject; under effect modification, where e-Lancaster stays near one, it is about half the conditioning-dependent e-value, which can be large.

\begin{remark}[The copula scale: residuals and the optimal e-value]\label{rem:copulascale}
The CI tests used in causal discovery work on the original scale or on residuals. Residuals remove only the conditional mean: under the heteroscedastic null $X=\sigma(Z)\varepsilon_1$, $Y=\sigma(Z)\varepsilon_2$ they are dependent through $\sigma(Z)$, and restricting the test to their covariance, as the GCM and the residual dCRT do, restores validity but misses dependence in the spread or shape (Supplementary Section~\ref{sec:residual}). The conditional transforms remove the whole conditional law, as in the partial copula of \citet{bergsma2011partial}, and on their scale the target is the optimal e-value itself. Given $Z=z$, the map $(x,y)\mapsto(u,v)=(F_{X\mid Z}(x\mid z),F_{Y\mid Z}(y\mid z))$ has Jacobian $f_{X\mid Z}(x\mid z)\,f_{Y\mid Z}(y\mid z)$, so the density of $(U,V)$ given $Z=z$ is
\begin{equation}\label{eq:gro}
c(u,v\mid z)=\frac{f_{XY\mid Z}(x,y\mid z)}{f_{X\mid Z}(x\mid z)\,f_{Y\mid Z}(y\mid z)}=\frac{f_{Y\mid X,Z}(y\mid x,z)}{f_{Y\mid Z}(y\mid z)},
\end{equation}
the conditional copula density, equal to one exactly under the null. The right-hand side is the growth-rate optimal model-X e-value of \citet{grunwald2024modelx} for the true alternative, $q(Y\mid X,Z)/\int q(Y\mid x',Z)\,dP_{X\mid Z}(x'\mid Z)$ with $q=f_{Y\mid X,Z}$; they work on the original scale, where $q$ must be chosen or learned as a conditional density. Their denominator, an average over $x'\sim P_{X\mid Z}$, becomes on our scale the integral over $u\in[0,1]$, which is the normalisation in $u$ of $H$. e-Lancaster-Z estimates $c(\cdot\mid z)$ through $\theta_{jk}(z)=\E[\phi_j(U)\phi_k(V)\mid Z=z]$; e-Lancaster, whose score ignores $z$, estimates its average over $Z$, which is optimal when the dependence does not change with $Z$ and blind when it averages out. Unlike the reduction of the predictor-based e-values to the density of two losses, ours keeps the model-X null itself, with the known null value one for every $z$.
\end{remark}

The ridge regression is symmetric in the two variables (exchanging $X$ and $Y$ transposes its coefficients), so, as for e-Lancaster, one ordering of the pair suffices.

\subsection{A neural (NCP) e-value for conditional independence}\label{sec:ncp}

The Lancaster expansion uses a fixed polynomial basis. Neural Conditional Probability \citep{kostic2024ncp} learns the same object, the dependence kernel $1+r(u,v)=\sum_i\sigma_iu_i\otimes v_i$, with neural singular functions. We use this idea as a second score inside the same calibration. With the transforms $U,V$ of Step~1, small networks $f,k:[0,1]\to\mathbb R^{\bar d}$ (two hidden layers of width 16, rank $\bar d=4$) define
\[
g_{\rm NCP}(u,v)=\big(1+\tilde f(u)^\top\tilde k(v)\big)_+ ,\qquad \tilde f(u)=f(u)-\int_0^1f(s)\,ds,\quad \tilde k(v)=k(v)-\int_0^1k(s)\,ds .
\]
To train the networks, write $\hat r=\tilde f^\top\tilde k$ for the fitted dependence and $P_U\otimes P_V$ for the law of a mismatched pair $(U,V')$, with $V'$ an independent copy of $V$. The networks are fitted on the training half so that $\hat r$ is close to the true dependence $r$ in $L^2(P_U\otimes P_V)$:
\[
\|\hat r-r\|^2=\E_{P_U\otimes P_V}[\hat r(U,V')^2]-2\,\E_{P_U\otimes P_V}[\hat r(U,V')\,r(U,V')]+\E_{P_U\otimes P_V}[r(U,V')^2].
\]
The last term does not depend on the networks, and the middle one can be estimated without knowing $r$: since $1+r$ is the density of the observed pair $(U,V)$ with respect to $P_U\otimes P_V$, $\E_P[\hat r(U,V)]=\E_{P_U\otimes P_V}[\hat r(1+r)]=\E_{P_U\otimes P_V}[\hat r]+\E_{P_U\otimes P_V}[\hat r\,r]$. Substituting, the distance equals, up to a constant,
\[
\mathcal L(f,k)=\E_{P_U\otimes P_V}\big[\hat r(U,V')^2\big]-2\Big(\E_P\big[\hat r(U,V)\big]-\E_{P_U\otimes P_V}\big[\hat r(U,V')\big]\Big).
\]
Each term is an average over the data: $\E_P$ over the observed pairs $(U_t,V_t)$ and $\E_{P_U\otimes P_V}$ over the mismatched pairs $(U_s,V_t)$, $s\ne t$. The second term rewards a score that is larger on observed pairs than on mismatched ones, which is where the dependence shows, and the first penalises its size. Over scores of rank $\bar d$, the minimiser of $\|\hat r-r\|^2$ is the truncation of the singular value decomposition of $r$ to its $\bar d$ leading singular functions, so $\mathcal L$ is the population objective of a truncated SVD of the dependence kernel; it is not the exact NCP training loss. Here $1+r$ is the density of $(U,V)$ with respect to $P_U\otimes P_V$; it coincides with the density with respect to the uniform law of Step~2 when the transforms are calibrated, and otherwise the loss targets the best rank-$\bar d$ approximation of $dP_{UV}/d(P_U\otimes P_V)-1$ in $L^2(P_U\otimes P_V)$. Since the loss is bilinear in $(\tilde f,\tilde k)$ and the coordinates are not constrained to be orthogonal, it identifies the product $\hat r$, not the individual singular functions, which is all the score uses.

The centring of $f$ and $k$, computed by the midpoint rule on 200 nodes inside both the loss and the e-value (we write $k$ for the second network, to keep $h$ for the renormalised score of \S\ref{sec:robust}), makes every coordinate $\tilde f_l,\tilde k_l$ integrate to zero on $[0,1]$, up to the quadrature error, like the Legendre polynomials. The score $\hat r=\sum_l\tilde f_l\otimes\tilde k_l$ then has the same structure as the Lancaster expansion. Once the score is doubly normalised on the cells, its first-order bias is governed by the Sinkhorn row defect and not by the centring (Theorem~\ref{thm:dr}); centring matters for a score normalised in $u$ only, through Lemma~\ref{lem:clipdefect}, and it improves power: on CI tests extracted from a twelve-node graph, the median $\log E$ on true edges rises from 45.8 to 47.9, matching the Lancaster score (47.5). The e-value is then \eqref{eq:condren} with $g_K$ replaced by $g_{\rm NCP}$, and Proposition~\ref{prop:valid} applies unchanged: \emph{validity does not depend on how well, or how badly, the network is trained.}

\paragraph{Batch training.} A causal-discovery run requires thousands of CI e-values: 23\,232 network fits per run in our exhaustive experiment, two per test: one for each ordering of the pair, whose doubly normalised e-values are averaged, which is valid because each is an e-value under model-X for its first variable. We train all networks simultaneously with \texttt{jax.vmap}. Each network has $\tanh$ activations and is trained by 200 AdamW steps (learning rate $10^{-2}$ with cosine decay to 5\% of it, weight decay $10^{-3}$) on minibatches of 128 points drawn without replacement from the whole training half at every step; within a minibatch the product-measure expectations of the loss are averages over the $128\cdot127$ mismatched pairs. Inputs are $\Phi^{-1}(u)/1.5$, with $u$ clipped to $[10^{-3},1-10^{-3}]$, to resolve the tails. The fitted score is evaluated on $50\times50$ cells, floored at $10^{-6}$ and scaled by 30 Sinkhorn sweeps ending on the columns, so that model-X validity for the first variable is exact; the row defect after these sweeps is not checked in the runs reported here, so validity for the second variable holds up to that defect. This takes about 12\,ms per network on a CPU.

Unlike e-Lancaster, the NCP score is not symmetric in the two variables; the average of the e-values of the two orderings is valid because each is doubly normalised, hence exact if the law of its first variable is correct and exact up to the row defect if that of the second is.

\paragraph{Combining the two scores.} Averages of e-values are e-values, so the test-by-test mean $e^{\rm mix}_{ij\mid S}=\tfrac12(e^{\rm Lanc}_{ij\mid S}+e^{\rm NCP}_{ij\mid S})$ is valid. It is a safe default when it is unknown which score suits the data.

\subsection{A kernel e-value}\label{sec:kde}

The construction accepts any nonnegative score. A third natural choice is a kernel density estimate of the copula of $(U,V)$, the likelihood-ratio counterpart of the Gaussian-kernel HSIC used in the adaptive independence tests of \citet{albert2022hsic}. We bin the training pairs on a $50\times50$ grid of cells and smooth the counts with a product Gaussian kernel of bandwidth $w$, between cell centres and without boundary correction; a constant $10^{-12}$ keeps the matrix positive. Unlike the Legendre expansion, this estimate is not centred, so it must be doubly normalised: the matrix is Sinkhorn-scaled as in Step~3 (25 sweeps, after which the row means are checked to be within $10^{-8}$ of one) and used as the score $H$ in \eqref{eq:condren}. We average the e-values over $w\in\{0.05,0.1,0.2,0.4\}$, as \citet{albert2022hsic} aggregate over bandwidths, and over the two orderings of the pair, since the kernel score is not symmetric. We call the result e-KDE.

\subsection{Discrete, mixed and high-dimensional variables}\label{sec:discrete}

Nothing in the construction requires continuous variables. If $X$ has atoms, the randomised transform $U=F_{X\mid Z}(X^-\mid Z)+W\{F_{X\mid Z}(X\mid Z)-F_{X\mid Z}(X^-\mid Z)\}$, with $W\sim\mathrm{Unif}(0,1)$ independent of the data, is exactly uniform and, under the null, independent of $(Y,Z)$ when $F_{X\mid Z}$ is the correct conditional distribution function; the same holds for $Y$. Proposition~\ref{prop:valid} and the identity of Theorem~\ref{thm:dr} are therefore unchanged for binary, ordinal, count or mixed variables. What changes is the model that estimates the conditional distribution functions: a logistic or multinomial regression for a binary or nominal variable, a cumulative-link model for an ordinal one, and, for mixed conditioning variables, any regression that accepts mixed covariates. When the type of a variable is unknown it must be declared or inferred, for instance from its number of distinct values; the score and the e-value are the same in all cases. Because $Z$ enters only through these regressions, the test never stratifies on $Z$: unlike $\chi^2$-type tests on contingency tables, it has no empty cells when the conditioning set is large or has many levels. The difficulty moves to the conditional models, which may assign probabilities close to zero to observed values; a floor on the fitted probabilities, as on the score in Step~3, keeps the transforms well defined, and the resulting calibration error is covered by Theorem~\ref{thm:dr}. In our experiments the variables are continuous, except for the Sachs data, where ties are broken at random (\S\ref{sec:sachs}); we have not evaluated discrete conditional models.

\subsection{What the test does not see}\label{sec:blind}

By the result of \citet{shah2020hardness} every test is blind to some alternatives. For e-Lancaster three are worth knowing. First, dependence that averages out over $Z$: if the effect of $X$ on $Y$ changes sign with $Z$, the conditional copula changes with $Z$ and its average over $Z$ can be the independence copula, so a score that ignores $z$ has no power; e-Lancaster-Z (\S\ref{sec:zlanc}) targets this case. Second, dependence that a short expansion cannot represent: Legendre polynomials of degree at most four miss high-frequency dependence such as that of $Y$ on $\sin4X$ (Supplementary Section~\ref{sec:kchoice}), which needs a larger $K$ or the learned basis of e-NCP. Third, dependence confined to the tails moves little probability mass on the copula scale and needs large samples (Supplementary Section~\ref{sec:moments}).

\subsection{Robustness to estimated conditionals}\label{sec:robust}

In practice the conditional laws are estimated on the training half, and model-X validity becomes approximate; in causal discovery they are never known, since a run needs the law of every variable given every tested set \citep[cf.][Sec.~3.4]{csillag2025ppe}. The two halves are independent and all statements are conditional on the training half; proofs and further results are in Supplementary Section~\ref{app:theory}. A worst-case bound in total variation, valid for any score, is given in \S\ref{sec:robustgraph}.

A much sharper statement holds for renormalised scores. We state it for scores normalised in $u$ only, the minimal requirement for validity when $U$ is exact, because this shows what the second normalisation adds. Let $g\ge0$ be any score fitted on the training data, with $G(v)=\int_0^1g(u,v)\,du\in(0,\infty)$, and let
\begin{equation}\label{eq:renscore}
h(u,v)=\frac{g(u,v)}{G(v)},\qquad e_t=1-\lambda+\lambda\,h(U_t,V_t),\qquad e=\prod_{t\le n_1}e_t ,
\end{equation}
so that $\int_0^1h(u,v)\,du=1$ for every $v$; the doubly normalised $H_K$ of \eqref{eq:condren} is the case $h=H_K$. We measure how far $h$ is from being normalised also in $v$ by the average over $v$, $\bar h(u)=\int_0^1h(u,v)\,dv$, which would be identically one for a doubly normalised score, and by the \emph{normalisation defect} $\kappa_h=\|\bar h-1\|_{L^2[0,1]}$. It depends on the fitted score only.

Let $U=\hat F_{X\mid Z}(X\mid Z)$ and $V=\hat F_{Y\mid Z}(Y\mid Z)$ be any transforms fitted on the training data, and assume that $U$ and $V$ have conditional densities given $Z$, written $1+a(u,Z)$ and $1+b(v,Z)$. The functions $a$ and $b$ are the \emph{calibration errors}: $a\equiv0$ if and only if $U\mid Z$ is uniform. Define
\[
\delta_U^2=\E\,\|a(\cdot,Z)\|_{L^2}^2,\qquad \delta_V^2=\E\,\|b(\cdot,Z)\|_{L^2}^2,\qquad \bar a(u)=\E\,a(u,Z),
\]
so that $1+\bar a$ is the marginal density of $U$ and $\|\bar a\|_{L^2}\le\delta_U$.

\begin{theorem}[Double robustness]\label{thm:dr}
Let $H_0:X\indep Y\mid Z$ hold and let $h$ be bounded. Conditionally on the training data, the e-value \eqref{eq:renscore} satisfies
\[
\E[e\mid\mathrm{train}]=(1+\lambda\beta)^{n_1},\qquad \beta=\beta_1+\beta_2,
\]
\[
\beta_1=\int_0^1\big(\bar h(u)-1\big)\,\bar a(u)\,du,\qquad \beta_2=\E\int_0^1\!\!\int_0^1\big(h(u,v)-1\big)\,a(u,Z)\,b(v,Z)\,du\,dv,
\]
with $|\beta_1|\le\kappa_h\,\delta_U$ and $|\beta_2|\le\|h-1\|_{L^2([0,1]^2)}\,\delta_U\,\delta_V$. If moreover $\int_0^1\bar h(u)\,du=1$, then also $|\beta_1|\le\|\bar h-1\|_\infty$, whatever $\delta_U$. In particular $\beta=0$ if $U\mid Z$ is uniform, for any score; and if $V\mid Z$ is uniform, $\beta=\beta_1$, which is zero for any score with $\bar h\equiv1$.
\end{theorem}
\noindent\emph{Proof:} Supplementary Section~\ref{app:robust}.

\noindent The two terms play different roles. $\beta_2$ is of second order, the product of the calibration errors of $U$ and $V$. $\beta_1$ is of first order in the error of $U$, but multiplied by $\kappa_h$, that is, by how far the score is from being normalised in $v$. The second normalisation therefore removes the first-order term. For the Sinkhorn output of Step~3 before the final division, the column means are one, so $\int_0^1\bar h=1$, and $\bar h-1$ is the row defect, so $|\beta_1|\le\mathrm{tol}$ whatever the calibration error of $U$; the final division only lowers the e-value, so every upper bound on its mean also holds after it. The bias is therefore of second order: it vanishes if either transform is exact and is small when both are estimated well. For a score normalised in $u$ alone, clipping makes $\kappa_h$ positive and $\beta_1$ of first order.

\begin{remark}[Scores constant on cells]\label{rem:cells}
Theorem~\ref{thm:dr} assumes that $U$ and $V$ have conditional densities, which fails for the step-function normal scores of Remark~\ref{rem:unknown}, whose transforms are discrete given the training half. For the scores of Step~3, which are constant on the cells $I_a\times I_b$ of the grid, densities are not needed. Let $a_B(u,z)=B\Pr(U\in I_{a(u)}\mid Z=z,\mathrm{train})-1$ and define $b_B$ from $V$ in the same way. Then $1+a_B(\cdot,z)$ and $1+b_B(\cdot,z)$ are piecewise-constant densities on $[0,1]$ for every law of $U$ and $V$, discrete laws included, with $-1\le a_B,b_B\le B-1$, and $\E[h(U,V)\mid Z]=\sum_{a,b}h_{ab}\Pr(U\in I_a\mid Z)\Pr(V\in I_b\mid Z)=\int\!\!\int h\,(1+a_B)(1+b_B)$ under $H_0$. The proof of Theorem~\ref{thm:dr} therefore applies verbatim with $a_B,b_B$ in place of $a,b$, and the identity and the bounds hold with the cell calibration errors $\delta_{U,B},\delta_{V,B}\le\sqrt{B-1}$, which are always finite and, when the densities exist, at most $\delta_U,\delta_V$ by Jensen's inequality.
\end{remark}

\subsection{Many tests, and the cost of one test}\label{sec:many}

When many CI hypotheses are tested on the same data, for instance one for each candidate variable in variable selection, e-BH and e-Bonferroni (\S\ref{sec:ebh}) apply directly to their e-values and control the FDR and the FWER under arbitrary dependence among the tests, since they need only that the e-value of each true null has mean at most one. With estimated conditionals the inflation is bounded by the largest factor $(1+\lambda|\beta_k|)^{n_1}$ over the true nulls, as in Theorem~\ref{cor:dr}, whose argument does not use a graph. Section~\ref{sec:causal} adds what is specific to graphs: the hypothesis that an edge is absent is a union over conditioning sets.

The cost of one test is small. Fitting each conditional model by least squares on $q$ features costs $O(n_0q^2)$, with $q$ of order $|S|^2$ for the quadratic features we use; the Lancaster coefficients cost $O(n_0K^2)$; the Sinkhorn scaling costs $O(B^2)$ per sweep, for a few tens of sweeps; and the e-value costs $O(n_1)$. For $n=1000$, $|S|\le3$, $K=4$ and $B=50$ this is about 0.01\,s on one CPU core.

\section{Application: error control in causal skeleton learning}\label{sec:causal}

Constraint-based causal discovery runs many CI tests on the same data, dependent and chosen adaptively, and its output is a graph whose errors matter beyond the single test (\S\ref{sec:intro}). This section recalls DAGs and the PC algorithm, defines edge e-values and the condition on the search under which they control the errors of the skeleton, bounds these errors when the conditional laws are estimated, and discusses the cost of the searches and the consistency of the skeleton.

\subsection{Causal DAGs and the skeleton}

Let $G$ be a DAG on the nodes $V=\{1,\dots,p\}$, with parent sets $\pa(i)$, and $X=(X_1,\dots,X_p)$ a random vector with law $P$. Two properties link $G$ and $P$, in opposite directions. The \emph{Markov property} says that the graph implies independences: every $X_i$ is independent of its non-descendants given its parents $X_{\pa(i)}$. \emph{Faithfulness} says the converse, that $P$ has no independences beyond those implied by the graph; we need it only in the weaker form of \emph{adjacency faithfulness}: if $i$ and $j$ are adjacent, $X_i\nindep X_j\mid X_S$ for every $S\subseteq V\setminus\{i,j\}$. Together they give
\[
i\text{ and }j\text{ are adjacent in }G\iff X_i\nindep X_j\mid X_S\ \text{ for every }S\subseteq V\setminus\{i,j\},
\]
so the skeleton, the set of adjacencies, can be identified from conditional independences. Learning it is a multiple-testing problem with $m=\binom p2$ hypotheses, one per pair of nodes: ``$i$ and $j$ are not adjacent''. A set $S$ with $X_i\indep X_j\mid X_S$ is a \emph{separating set} for $(i,j)$.

The two properties play different roles. Error control concerns the non-adjacent pairs, the only ones that can become false edges, and for each of them requires a separating set that the search tests. The Markov property provides one: by acyclicity one endpoint of the pair is not a descendant of the other, and the parents of the other endpoint separate them. The search does not know which endpoint is which, so it must test both parent sets. Faithfulness concerns the adjacent pairs, which must be found: if some set $S$ made the endpoints of a true edge independent, for instance because two paths between them cancel, no test could detect the edge. It therefore affects power and consistency, never the error rates, and validity in what follows uses only the Markov property.

\subsection{The PC algorithm and how its errors propagate}\label{sec:pcshort}\label{sec:propagation}

PC \citep{spirtes2000} works in two phases: it first estimates the skeleton, then orients edges. For the skeleton it starts from the complete undirected graph and proceeds in rounds $\ell=0,1,2,\dots$: round $\ell$ tests, for every pair $i-j$ still adjacent, conditioning sets $S$ of size $\ell$ drawn from the current neighbours of $i$ or $j$, and removes the edge as soon as a test of $X_i\indep X_j\mid X_S$ does not reject; the separating sets found are then used to orient the v-structures, and further orientation rules propagate them. In PC an edge removed during a round shrinks the neighbour sets of the pairs tested after it in the same round, so the output depends on the order of the variables. We use PC-stable \citep{colombo2014}, which freezes the neighbour sets at the start of each round: the output no longer depends on the order, and the tests of a round can be run in parallel (Supplementary Section~\ref{sec:pc}).

The neighbour restriction couples the tests \citep[Sec.~5.1]{strobl2019pcp}: whether a separating set is ever \emph{tested} depends on earlier decisions. If the true edges $k\to i$ and $k\to j$ are removed by mistake, for instance because a linear test misses nonlinear effects, $\{k\}$ is never tested for $(i,j)$ and the pair is kept as a \emph{false edge} (Supplementary Section~\ref{sec:pc}). No per-test correction prevents this, since the error lies in \emph{which} tests are performed, and missed and false edges come in clusters, so the FWER of PC-type methods far exceeds their FDR.

PC with a fixed $\alpha$ therefore controls neither the FDR nor the FWER of the skeleton; PC$_{\rm fdr}$ and PC-p correct for multiplicity with edge p-values, and our graph layer is their e-value counterpart (Remark~\ref{rem:edgeprior}).

\subsection{Edge e-values and error control on the skeleton}\label{sec:edge}

The next result assumes only the Markov property of \S\ref{sec:causal}: the data come from a DAG $G$, so that for every non-adjacent pair the parents of one endpoint make the two variables independent. It does not assume faithfulness, which would add that adjacent variables are never independent given any set; that is needed only to find the true edges (Theorem~\ref{thm:consistency}), not to avoid false ones.

\begin{proposition}[Edge e-values]\label{prop:edge}
Let $P$ be Markov with respect to $G$, and let $e_{ij\mid S}$ be valid e-values for $X_i\indep X_j\mid X_S$. For each pair $(i,j)$ let $\mathcal S_{ij}$ be the collection of conditioning sets tested by the search, possibly chosen from the data, and set $E_{ij}=\min_{S\in\mathcal S_{ij}}e_{ij\mid S}$ if the pair reaches the end of the search and $E_{ij}=0$ if the search removes it. Assume that, for every non-adjacent pair $(i,j)$, with probability one the pair is removed or $\mathcal S_{ij}$ contains both $\pa(i)$ and $\pa(j)$. Then $\E[E_{ij}]\le1$ for every non-adjacent pair. Consequently:
\begin{enumerate}
\item e-BH applied to $\{E_{ij}\}$ controls the FDR of the skeleton at level $q$;
\item e-Bonferroni ($E_{ij}\ge m/\alpha$) controls the FWER of the skeleton at level $\alpha$.
\end{enumerate}
Both statements hold under arbitrary dependence among the $E_{ij}$ and without faithfulness.
\end{proposition}
\begin{proof}
By acyclicity one of $i,j$ is a non-descendant of the other; call the other one the later endpoint and label it $i$, so that $j$ is a non-descendant of $i$. Then $X_i\indep X_j\mid X_{\pa(i)}$ by the local Markov property, with $\pa(i)\subseteq V\setminus\{i,j\}$ since the pair is not adjacent, so $\pa(i)$ is a fixed (non-random) separating set. Only the parent set of the later endpoint is a separating set in general: in the chain $j\to k\to i$, $\pa(i)=\{k\}$ separates the pair but $\pa(j)=\emptyset$ does not; since the search does not know which endpoint is later, the condition asks for both parent sets. If the pair is removed, $E_{ij}=0$; otherwise $\pa(i)\in\mathcal S_{ij}$ almost surely. Hence $E_{ij}\le e_{ij\mid\pa(i)}$ almost surely, whatever the other sets and however they were chosen, and $\E[E_{ij}]\le\E[e_{ij\mid\pa(i)}]\le1$. The two procedures need only $\E[E_{ij}]\le1$ for every non-edge (see above).
\end{proof}

\noindent Proposition~\ref{prop:edge} does not require the search to find the right conditioning set, only to include it among the tested sets, whatever the outcome of earlier tests.

\begin{remark}[Which search?]\label{rem:search}
Taking $\mathcal S_{ij}$ to be all subsets of $V\setminus\{i,j\}$ satisfies the condition, at a cost of $2^{p-2}$ tests per pair; we do this for $p=5$. PC-stable with $|S|\le d$ is much cheaper, but then the condition requires that $d$ is at least the largest in-degree and that no parent of $i$ or $j$ has been removed from their neighbour sets earlier in the search. This is exactly the propagation problem of \S\ref{sec:propagation}. When the condition fails, the edge e-value of a pair whose separating set was not tested need not be an e-value, and then \emph{neither} the FWER nor the FDR guarantee holds: arbitrary dependence among valid e-values is allowed by e-BH, invalid e-values are not. Our results under PC are therefore empirical; the guarantees apply to the exhaustive search. Choosing the candidate neighbour sets on an independent subsample, and then testing all small sets within them, would make an adaptive search valid up to the probability that this screening misses a separating set; we leave this to future work. Three further points. (a) The choice of the tested set must not depend on the e-values: a search that computed the e-values of two separating sets and kept the larger would report $\max(e_{ij\mid S_1},e_{ij\mid S_2})$, whose mean can exceed one. (b) The condition is needed only for pairs that reach the end of the search: a pair removed earlier has $E_{ij}=0$ and cannot become a false edge. Setting $E_{ij}=0$ is a filter, $E_{ij}\le\min_Se_{ij\mid S}$, and e-BH is then applied over all $m$ pairs; applying it only to the pairs that survive the filter, with family size their number, would be rule C of Table~\ref{tab:motivating}. PC-stable fails the condition exactly when a non-adjacent pair survives while a parent set of its later endpoint was never tested. (c) Faithfulness matters only for power: since $E_{ij}$ is a minimum, a true edge is found only if the pair shows dependence given every tested set.
\end{remark}

\begin{remark}[Relation to existing edge statistics]\label{rem:edgeprior}
\emph{Novelty of the edge e-value.} In the literature we know, e-values enter causal discovery only one CI test at a time; aggregating them into an edge-level e-value, and controlling the errors of the skeleton through it, is new. Among the works cited in \S\ref{sec:intro}, the closest construction is the edge p-value of PC$_{\rm fdr}$ \citep{li2009pcfdr} and PC-p \citep{strobl2019pcp}: the largest p-value over the conditioning sets tested for the pair, followed by BH or Benjamini--Yekutieli. $E_{ij}=\min_Se_{ij\mid S}$ is its e-value counterpart. The difference is in the multiplicity step: the edge p-values share data and conditioning sets, so their dependence is not known to be PRDS and BH has no guarantee, while Benjamini--Yekutieli pays a factor of about $\log m$; e-BH controls the FDR of the edge e-values under any dependence, with no correction. \citet{leiner2025scalable} also work with p-values, for bipartite subgraphs. The e-value works do not define an edge-level statistic. \citet{csillag2025ppe} use their e-values as the CI test inside PC, with PC's own decision for each test, and do not aggregate over conditioning sets or correct across edges. The model-X e-values of \citet{grunwald2024modelx} and \citet{shaer2023modelx}, and the predictor-based e-values, concern a single conditional-independence hypothesis, and the betting tests of \citet{podkopaev2023skit} concern unconditional independence. To our knowledge the edge e-value is therefore new, although its validity is elementary once a separating set is among the tested sets: declaring an edge rejects the union over $S$ of the CI hypotheses, an intersection--union test \citep{berger1982}, so no correction is needed across the conditioning sets of a pair; what Proposition~\ref{prop:edge} adds is the search condition under which this holds and the resulting control of the skeleton without assumptions on the dependence among tests.
\end{remark}

\subsection{Error control with estimated conditional laws}\label{sec:robustgraph}

With estimated conditional laws the separating e-values are no longer exact, and the error rates of the skeleton inflate by the factor of Theorem~\ref{thm:dr}.

\begin{theorem}[FDR and FWER with estimated conditional laws]\label{cor:dr}
Assume the search condition of Proposition~\ref{prop:edge}, and let the e-values be of the form \eqref{eq:renscore}. For each non-adjacent pair $k\in\mathcal N$, consider its separating test, the test of the pair given the parent set of its later endpoint, and write $h_k$ for the score of that test, $\kappa_k=\kappa_{h_k}$ for its normalisation defect, $\delta_{U,k},\delta_{V,k}$ for the calibration errors of its two transforms and $\beta_k$ for its bias, as in Theorem~\ref{thm:dr}. Then, conditionally on the training data,
\[
\mathrm{FDR}(\text{e-BH})\le q\tfrac{|\mathcal N|}m\max_{k\in\mathcal N}(1+\lambda|\beta_k|)^{n_1}\le q\tfrac{|\mathcal N|}m\exp\Big(\lambda\,n_1\max_{k\in\mathcal N}\big\{\kappa_k\,\delta_{U,k}+\|h_k-1\|_{L^2}\,\delta_{U,k}\,\delta_{V,k}\big\}\Big),
\]
and $\mathrm{FWER}(\text{e-Bonferroni})$ satisfies the same bounds with $\alpha$ in place of $q$. For the doubly normalised scores of Step~3, $|\beta_{1,k}|\le\mathrm{tol}$, so $\kappa_k\delta_{U,k}$ may be replaced by the Sinkhorn tolerance, and the densities may be replaced by their cell averages (Remark~\ref{rem:cells}). If one of the two conditional laws of every separating test is correct, the separating e-values have mean at most one (Proposition~\ref{prop:valid}) and the bounds reduce to $q\frac{|\mathcal N|}{m}$ and $\alpha\frac{|\mathcal N|}{m}$; otherwise $|\beta_k|\le\mathrm{tol}+\|h_k-1\|_{L^2}\,\delta_{U,k}\,\delta_{V,k}$, and the inflation is driven by the product of the two calibration errors. Unconditional bounds follow by taking expectations; in particular, if the exponent tends to zero in probability, bounded convergence gives $\limsup\mathrm{FDR}\le q$ and $\limsup\mathrm{FWER}\le\alpha$, and the same holds for the bounds $e^{\Delta_n}$ of Propositions~\ref{prop:rates} and~\ref{prop:zrates}.
The same bounds hold for averages of such e-values over $K$ (and over $\lambda$), with the maximum taken over the averaged components.
\end{theorem}
\noindent\emph{Proof:} Supplementary Section~\ref{app:robust}.

\noindent In causal terms, the inflation is small when, for each non-adjacent pair, the mechanism of one endpoint, its law given its parents, is estimated well; Proposition~\ref{prop:rates} gives rates.

The guarantees on the graph are of three kinds, which should be kept apart. (a) \emph{Exact validity}: if one of the two conditional laws of every separating test is known, the doubly normalised e-values have mean at most one at every sample size (Proposition~\ref{prop:valid}), and e-BH and e-Bonferroni control the FDR and the FWER exactly. (b) \emph{Finite-sample robustness}: with both laws estimated, the mean of each separating e-value is $(1+\lambda\beta)^{n_1}$ with $|\beta|\le\mathrm{tol}+\|h-1\|_{L^2}\delta_U\delta_V$ (Theorem~\ref{thm:dr}), and the error rates are inflated by at most the factor of Theorem~\ref{cor:dr}, a computable function of the calibration errors. (c) \emph{Asymptotic control}: the factor tends to one only if the exponent $\Delta_n$ of \S\ref{sec:consistency} tends to zero, for which Proposition~\ref{prop:rates} gives sufficient conditions. Consistency of both conditional models at the parametric rate with $n_1/n_0$ bounded is enough. One consistent and one misspecified model give $\Delta_n=O_P(n_1\log T_n/n_0)$, with $T_n$ the number of candidate tests: a factor that is bounded for a fixed graph and a balanced split but does not tend to one, and that tends to one only if $n_1\log T_n/n_0\to0$. With both models misspecified no guarantee remains.

\paragraph{A worst-case bound.} Theorem~\ref{cor:dr} uses the form of the score. A bound that holds for any score compares the law of the test sample with the law it would have if the estimated conditional law were correct. Fix a CI test $(i,j,S)$ and write $X=X_i$, $Y=X_j$, $Z=X_S$. The estimated conditional law $\hat P_{X\mid Z}$, with a continuous distribution function, and the score $g$ are computed from the training data. The e-value $e=e_{ij\mid S}$ is computed from $n_1$ i.i.d.\ test points $D=(X_t,Y_t,Z_t)_{t\le n_1}$, using $U_t=\hat F_{X\mid Z}(X_t\mid Z_t)$ in \eqref{eq:condren}. For a law $Q_{YZ}$ of $(Y,Z)$ and a conditional law (a Markov kernel) $\Pi_{X\mid Z}$ of $X$ given $Z$, we write $Q_{YZ}\otimes\Pi_{X\mid Z}$ for the joint law obtained by drawing $(Y,Z)\sim Q_{YZ}$ and then $X\sim\Pi_{X\mid Z}(\cdot\mid Z)$, ignoring $Y$; with densities, it has density $q(y,z)\,\pi(x\mid z)$. This is not the product of the marginals: $Y$ and $Z$ remain dependent, and so do $X$ and $Z$. Under $H_0:X\indep Y\mid Z$ the law of one test point is $P_{YZ}\otimes P_{X\mid Z}$. Indeed, conditional independence means $p(x\mid y,z)=p(x\mid z)$, so $p(x,y,z)=p(y,z)\,p(x\mid z)$. Define the \emph{estimated world} as the law $P_{YZ}\otimes\hat P_{X\mid Z}$: same $(Y,Z)$, but $X$ drawn from the estimated conditional, independently of $Y$. Let $P^D$ and $\hat P^D$ be the laws of the whole test sample in the two worlds, given the training data, and
\[
\tau=\TV\big(P^D,\hat P^D\big).
\]

\begin{proposition}[Worst-case bound in total variation]\label{thm:robust}
Assume the search condition of Proposition~\ref{prop:edge}. For every non-adjacent pair $k=(i,j)$, let $S_k$ be the parent set of the later endpoint of the pair, a separating set that the search condition guarantees to be tested, and let $\tau_k=\TV(P^D,\hat P^D)$ be the distance between the two worlds, defined in the set-up above, for the test $(i,j,S_k)$. Let $\mathcal N$ be the set of non-adjacent pairs, so that $|\mathcal N|/m\le1$ is the fraction of the $m=\binom p2$ pairs that are not edges. Then, conditionally on the training data,
\[
\mathrm{FDR}(\text{e-BH at level }q)\le q\,\frac{|\mathcal N|}{m}+\sum_{k\in\mathcal N}\tau_k ,\]
\[\mathrm{FWER}(\text{e-Bonferroni at level }\alpha)\le\alpha\,\frac{|\mathcal N|}{m}+\sum_{k\in\mathcal N}\tau_k .
\]
For the doubly normalised scores of Step~3 (and their averages over $K$), the same holds with $\tau_k$ replaced by $\min(\tau_k,\tau_k^Y)$, where $\tau_k^Y$ is defined like $\tau_k$ with the roles of $X$ and $Y$ exchanged (estimated world $P_{XZ}\otimes\hat P_{Y\mid Z}$, with $\hat F_{Y\mid Z}$ continuous).
\end{proposition}
\noindent\emph{Proof:} Supplementary Section~\ref{app:robust}.

\noindent The distance $\tau_k$ is controlled by the conditional laws of one observation: $\tau_k\le\min\{1,\,n_1\E_Z\TV(P_{X\mid Z},\hat P_{X\mid Z}),\,(\tfrac{n_1}2\E_Z\KL(P_{X\mid Z}\,\|\,\hat P_{X\mid Z}))^{1/2}\}$ for the separating test (Lemma~\ref{lem:tv}), and likewise for $\tau_k^Y$. The bound holds for any score but charges the full distance between the true and the estimated laws, summed over the non-edges; at realistic sample sizes it exceeds one (Remark~\ref{rem:tvvacuous}).

\subsection{Cost of the searches}\label{sec:cost}

The edge e-value adds no test to a search: $E_{ij}$ is the minimum over the sets that the search tests anyway, so the cost is the number of tests times the cost of one test (\S\ref{sec:many}). PC-stable with maximal depth $d$ tests $O(p^2\,q_{\max}^d)$ sets when the neighbour sets it visits have at most $q_{\max}$ nodes, against $O(p^{d+2})$ in the worst case: a few hundred tests for our twelve-node graphs and about 1\,200 for thirty nodes, a few seconds with e-Lancaster. The exhaustive search, which satisfies the condition of Proposition~\ref{prop:edge}, tests $\binom p2\sum_{k\le d}\binom{p-2}k$ sets, of order $p^{d+2}$: 11\,616 for $p=12$ and $d=3$, but about 1.6 million for $p=30$, about 4.5 hours on one core with e-Lancaster. The guarantee of Proposition~\ref{prop:edge} thus costs a polynomial factor in $p$ over PC.

\subsection{Consistency of the skeleton}\label{sec:consistency}

The previous results concern errors of the first kind. We now show that, with a non-adaptive search, the e-Lancaster skeleton is recovered exactly with probability tending to one. For the theory we average the e-value over a grid of mixing weights, $\lambda\in\Lambda=\{2^{-l}:l=1,\dots,L_\Lambda\}$ with $L_\Lambda\ge\log_2\{4K^2(K+2)^2\}$ for the largest $K$ averaged, in addition to the average over $K$, and we let the number of cells of Step~3 grow with $n$, $B=B_n$. This costs nothing in validity (an average of e-values is an e-value) and makes the growth rate adaptive; in our simulations it gives the same results as $\lambda=\frac12$ (\S\ref{sec:consistency-exp}).

Three quantities enter the conditions. $T_n$ is the number of triples $(i,j,S)$ in the candidate family, here all sets with $|S|\le d$. The fitted transforms $\hat F_{a\mid S}$ are compared with fixed limits $\bar F_{a\mid S}$, correct or not, through the \emph{calibration distance}
\[
\varepsilon_n=\max_{a,S}\max\Big\{\frac1{n_0}\sum_{t\in\mathrm{train}}\big|\hat F_{a\mid S}-\bar F_{a\mid S}\big|(X_{a,t}\mid X_{S,t}),\ \E\big[|\hat F_{a\mid S}-\bar F_{a\mid S}|(X_a\mid X_S)\,\big|\,\mathrm{train}\big]\Big\},
\]
an average over the data rather than a supremum over $z$. The \emph{inflation exponent} is $\Delta_n=\lambda n_1\max_{k\in\mathcal N}\{\mathrm{tol}+\|H_k-1\|_{L^2}\delta_{U,k}\delta_{V,k}\}$, so that Theorem~\ref{cor:dr} bounds the FDR by $q\frac{|\mathcal N|}me^{\Delta_n}$ and the FWER by $\alpha\frac{|\mathcal N|}me^{\Delta_n}$. Write $\bar U,\bar V$ for the limit transforms of a test $(i,j,S)$, $\bar P$ for their joint law under the data-generating distribution, $\theta=\big(\E_{\bar P}[\phi_j(\bar U)\phi_l(\bar V)]\big)_{1\le j,l\le K}$ for their Lancaster coefficients, and $r_\theta=\sum_{j,l}\theta_{jl}\phi_j\otimes\phi_l$.

\begin{theorem}[Consistency of the skeleton]\label{thm:consistency}
Let every node have at most $d$ parents, let the search examine all sets with $|S|\le d$, and select edges by e-Bonferroni at level $\alpha_n$, with e-Lancaster e-values computed on $B_n$ cells with Sinkhorn tolerance $\mathrm{tol}=\mathrm{tol}_n$ and averaged over $K$ and $\lambda\in\Lambda$. Assume:
\begin{enumerate}
\item[(C1)] \emph{(validity)} $\alpha_n\,e^{\Delta_n}\to0$ in probability;
\item[(C2)] \emph{(conditional models)} for fixed limits $\bar F_{a\mid S}$, the calibration distance $\varepsilon_n$ tends to zero in probability;
\item[(C3)] \emph{(detectable adjacencies)} for every adjacent pair $(i,j)$ and every tested $S$, some truncation $K$ gives limit coefficients with $\|\theta\|_F\ge\gamma_n>0$ and $1+r_\theta\ge m_0$ on $[0,1]^2$, for a constant $m_0\in[\epsilon,1]$;
\item[(C4)] \emph{(sample size)} $\varepsilon_n+\sqrt{\log T_n/n_0}=o(\gamma_n^2)$, $\;\log T_n=o(n_1\gamma_n^4)$, $\log(m/\alpha_n)=o(n_1\gamma_n^2)$ and $n_1\mathrm{tol}_n\to0$;
\item[(C5)] \emph{(cells)} $B_n\gamma_n\to\infty$.
\end{enumerate}
Then $\Pr(\hat E=E)\to1$.
\end{theorem}
\noindent\emph{Proof:} Supplementary Section~\ref{app:consistency}.

\noindent Double robustness enters through (C1): with both conditional models consistent at the parametric rate, $\Delta_n\to0$; with only one consistent the inflation stays bounded, which suffices because $\alpha_n\to0$; with both misspecified, false edges can appear (\S\ref{sec:consistency-exp}). Assumption (C3) is adjacency faithfulness in a detectable form; it excludes dependence that averages out over $Z$, which the conditioning-dependent score admits. Remark~\ref{rem:consistency} discusses the assumptions.

In simulations (Supplementary Section~\ref{sec:consistency-exp}) the probability of exact recovery rises to 0.98 at $n=8000$ with consistent spline conditionals and to 1.00 with a neural location model that is told nothing about the mechanisms, whereas with misspecified quadratic conditionals false edges appear as $n$ grows, as (C1) fails.

\label{sec:ztheory}The results extend to the score of \S\ref{sec:zlanc}. It has mean at most one if either conditional law is correct (Proposition~\ref{prop:zvalid}); it satisfies the double-robustness identity of Theorem~\ref{thm:dr} with $z$-dependent terms (Theorem~\ref{thm:drz}); and it recovers the skeleton consistently under (C3) or under a weaker condition (C3-Z) that admits effect modification (Theorem~\ref{thm:zconsistency}). Statements and proofs are in Supplementary Section~\ref{app:ztheory}.

\section{Experiments}\label{sec:exp}

\subsection{Set-up}

We measure an estimated skeleton $\hat E$ against the true one $E$ by the false discovery rate $\mathrm{FDR}=\E[|\hat E\setminus E|/\max(1,|\hat E|)]$, the family-wise error rate $\mathrm{FWER}=\Pr(|\hat E\setminus E|\ge1)$, the power $\E|\hat E\cap E|/|E|$ and the structural Hamming distance $\mathrm{SHD}=|\hat E\setminus E|+|E\setminus\hat E|$ (false plus missed edges).

\begin{figure}[htbp]\centering
\begin{tikzpicture}[v/.style={circle, draw=black!60, minimum size=7mm, font=\small}, e/.style={-{Stealth[length=2mm]}, thick, black!65}, q/.style={-{Stealth[length=2mm]}, very thick, draw={rgb,255:red,235;green,104;blue,52}}]
\node[v] (1) at (0,1.2) {$X_1$};
\node[v] (2) at (0,-0.2) {$X_2$};
\node[v] (3) at (1.8,0.5) {$X_3$};
\node[v] (4) at (3.6,0.5) {$X_4$};
\node[v] (5) at (5.4,-0.2) {$X_5$};
\draw[q] (1) -- (3); \draw[e] (2) -- (3); \draw[q] (3) -- (4);
\draw[e] (2) to[bend right=18] (5); \draw[e] (4) -- (5);
\node[font=\scriptsize, black!60, align=left, anchor=west] at (6.2,0.8) {orange: quadratic edges\\ in the quadratic scenario};
\end{tikzpicture}
\caption{The five-node DAG. It contains a v-structure ($X_1\to X_3\leftarrow X_2$), a chain, and a second path from $X_2$ to $X_5$.}\label{fig:dag}
\end{figure}
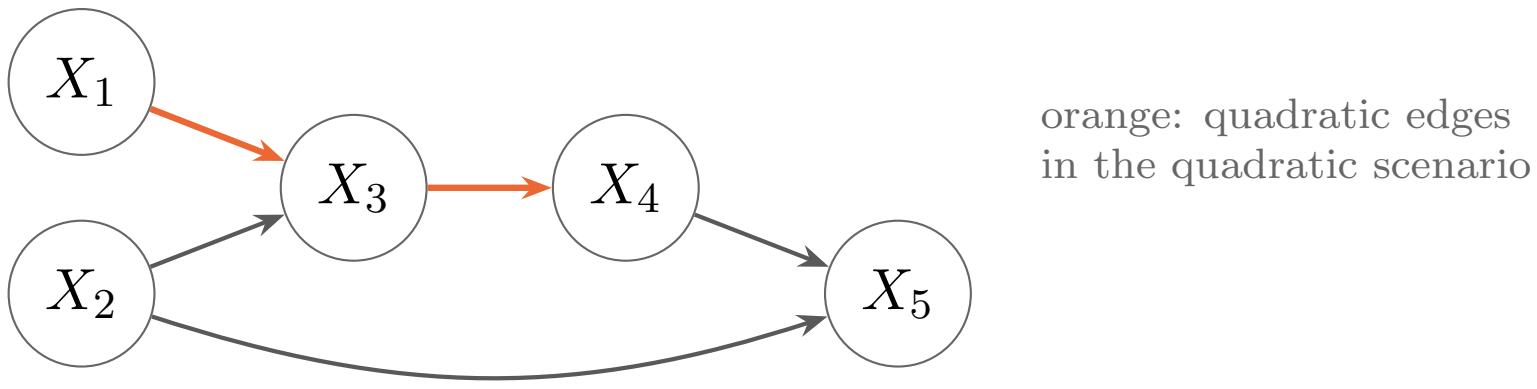

The first benchmark is a five-node DAG (Figure~\ref{fig:dag}). In the monotone scenario $X_k=h_k(W_k)$, where $W$ follows a linear Gaussian SEM and the $h_k$ are monotone maps (exp, cube, arctan). In the quadratic scenario two edges enter through $(x^2-1)/\sqrt2$. For each pair, all $2^3=8$ subsets of the other three nodes are tested as conditioning sets, so the search condition of Proposition~\ref{prop:edge} holds.

The second consists of random twelve-node DAGs, with a new graph in every run, about 14 edges and in-degree at most 3. Each edge function is drawn from $\{x,(x^2-1)/\sqrt2,\tanh2x,\sin2x\}$ (mixed nonlinear scenario) or is linear (control), with weights $\pm U(0.6,1)$ and Gaussian noise. Every node is standardised. These graphs are analysed both with PC-stable (\S\ref{sec:pcshort}) restricted to $|S|\le3$, the largest in-degree (\S\ref{sec:large12}), and with an exhaustive search over all $|S|\le3$ (\S\ref{sec:exhaustive}).
The sample sizes are $n\in\{500,1000\}$: $n=1000$ in the main tables, $n=500$ in Supplementary Section~\ref{app:n500}. We use 200 runs per configuration for the five-node graph and 100 for the twelve-node graphs.

\label{sec:sota}\label{sec:compared}Inside each search we use five CI tests: Fisher-$z$ (partial correlation), its nonparanormal version on normal scores \citep{harris2013npn}, the generalised covariance measure \citep[GCM;][]{shah2020hardness}, KCI \citep{zhang2011kci} and RCIT \citep{strobl2019rcit}. We add two model-X baselines that, like our proposal, use estimated conditional laws: the distilled conditional randomisation test \citep[dCRT;][]{niu2024reconciling}, a model-X p-value with the same estimated conditionals as our e-values (Supplementary Section~\ref{app:dcrt} compares the two), and the predictor-based model-X e-values of \citet{reyero2026sequential} (RL), with gradient boosting and the coin-betting rule. We also add the calibrated e-values of \citet{csillag2025ppe}, which calibrate batch Fisher-$z$ or GCM p-values and use no conditional law; they enter our edge rule exactly as our e-values do. Outside constraint-based search we include GES with the BIC score \citep{chickering2002} and the linear NOTEARS \citep{zheng2018notears}, as linear references; neither targets an error rate on the skeleton. All methods are run in every experiment, except KCI, run on the five-node graph only, and RCIT, omitted from the exhaustive twelve-node search, because of their cost. Table~\ref{tab:sota} in Supplementary Section~\ref{app:methods} summarises what each method detects and which error rate it controls, and the appendix describes each method.

All CI tests run inside the same search, either all conditioning sets or PC-stable. In PC-stable a pair is removed when $p>0.05$, or $e<20=1/0.05$; exhaustive searches remove nothing and compute every test. In the PC-p setting (\S\ref{sec:ssv}) the screening level is $0.01$, so $p>0.01$ or $e<100$. Since Markov's inequality makes $e\ge1/\alpha_{\rm s}$ a conservative test, the e-values reject less often at a given level, so they remove more pairs in the early rounds and PC-stable runs fewer tests with them; p-value and e-value methods therefore follow different search paths. The edge statistics are $\max_Sp$ or $\min_Se$ over the tested sets, and edges are selected by BH or e-BH at $q=0.1$ and by Bonferroni or e-Bonferroni at $\alpha=0.05$; the classical PC output at $\alpha=0.05$ with Fisher-$z$ is the uncorrected baseline. KCI, RCIT and GES come from \texttt{causal-learn}, and NOTEARS is the reference linear implementation ($\lambda_1=0.05$, threshold $0.3$); code reproducing all experiments is available from the authors. The GCM uses degree-3 polynomial regressions, one degree more than the conditional models of the e-values and of the dCRT; with odd mechanisms such as sine and $\tanh$ the cubic term improves its fit of the conditional means.

All tables report averages over a limited number of runs, and differences must be read against their Monte Carlo error. Recomputed from the per-run results, the standard errors of e-Lancaster + e-BH are at most 0.006 for the FDR, 0.02 for the power and 0.3 for the SHD in the exhaustive twelve-node benchmark (20 runs per scenario), and at most 0.004, 0.011 and 0.17 in the PC-stable twelve-node benchmark (100 runs); the five-node tables report them for every method. Differences in FDR of the order of 0.01, or in SHD below about 0.5, are within Monte Carlo error.

\subsection{Single tests: kinds of dependence and predictor-based e-values}\label{sec:reyero}

We compare with the predictor-based e-values of \citet{reyero2026sequential}, our most direct competitor, on single tests; they also enter every graph table, and \S\ref{sec:reyerograph} compares them with misspecified conditional models. In our implementation, within the same pipeline and on the same data, they are about 15--20 times slower than e-Lancaster: each test fits a gradient-boosting predictor and evaluates it on 20 resampled copies of $X$, in both directions, which takes about 0.19\,s per test at $n=1000$, against 0.01\,s for e-Lancaster. We use their antisymmetric (coin-betting) e-values, which they report to be more powerful in practice than their estimates of the optimal e-value. We compare them on a single test $X\indep Y\mid Z$, with $Z$ and $X$ independent standard normal and six relations: no dependence ($Y=0.5Z+\varepsilon$), and dependence that is linear ($Y=0.3X+0.5Z+\varepsilon$), sinusoidal ($0.6\sin2X$), quadratic ($0.5(X^2-1)/\sqrt2$), in the spread only ($Y=(0.4+0.6|X|)\varepsilon+0.5Z$), or modified by $Z$ ($Y=0.5ZX+0.5Z+\varepsilon$, an effect whose sign changes with $Z$). All e-values use the same split and the same estimated conditional laws; the dCRT is included as the mean-based p-value reference.

\begin{table}[htbp]\centering\footnotesize
\caption{Single CI test, rejection rate of $e\ge20$ (or $p\le0.05$ for the dCRT), 100 runs. e-Lancaster-Z: \S\ref{sec:zlanc}. RL: predictor-based e-values with sign and coin-betting bets.}\label{tab:reyero}
\begin{tabular}{lrccccc}\toprule
scenario & $n$ & \textbf{e-Lancaster} & \textbf{e-Lancaster-Z} & RL sign & RL coin-bet & dCRT\\\midrule
null & 500 & 0.00 & 0.00 & 0.00 & 0.02 & 0.03\\
 & 1000 & 0.00 & 0.00 & 0.01 & 0.01 & 0.04\\[2pt]
linear & 500 & 0.91 & 0.92 & 0.41 & 0.44 & 1.00\\
 & 1000 & 1.00 & 1.00 & 0.95 & 0.96 & 1.00\\[2pt]
sine & 500 & 0.99 & 0.99 & 0.68 & 0.71 & 0.93\\
 & 1000 & 1.00 & 1.00 & 1.00 & 1.00 & 1.00\\[2pt]
quadratic & 500 & 1.00 & 0.99 & 0.83 & 0.85 & 0.09\\
 & 1000 & 1.00 & 1.00 & 1.00 & 1.00 & 0.10\\[2pt]
variance only & 500 & 0.99 & 0.99 & 0.02 & 0.02 & 0.16\\
 & 1000 & 1.00 & 1.00 & 0.01 & 0.00 & 0.16\\[2pt]
effect modification & 500 & 0.09 & 1.00 & 0.86 & 0.87 & 0.08\\
 & 1000 & 0.27 & 1.00 & 1.00 & 1.00 & 0.05\\
\bottomrule\end{tabular}

\end{table}

Under the null all methods reject in at most 4\% of the runs.

For dependence in the mean, both kinds of e-values detect linear, sinusoidal and quadratic dependence at $n=1000$; at $n=500$ e-Lancaster is clearly more powerful (0.91--1.00 against 0.41--0.85). The predictor-based e-values bet on the sign or the size of a loss difference within batches of ten points, which uses less information than a likelihood ratio evaluated at every point. The dCRT is the most powerful test for linear dependence and nearly powerless for quadratic dependence.

Against dependence in the spread the predictor-based e-values have no power (0--2\%), because a squared-error loss detects only whether $X$ helps predict the mean of $Y$; e-Lancaster detects it in 99--100\% of the runs, since the expansion contains the terms $\phi_2(u)\phi_j(v)$ that describe a change of scale.

Under effect modification the gradient-boosting predictor learns the interaction $XZ$ and the predictor-based e-values are powerful (0.86 at $n=500$), whereas e-Lancaster is not (0.09--0.27): the dependence changes sign with $Z$ and averages out in the joint law of $(U,V)$. This is the blind spot of assumption (C3) noted after Theorem~\ref{thm:consistency}. e-Lancaster-Z (\S\ref{sec:zlanc}) removes it: it detects this dependence in all runs at both sample sizes, and it keeps the power of e-Lancaster in the other scenarios, so that it is at least as powerful as the predictor-based e-values in every row of Table~\ref{tab:reyero}.

Supplementary Section~\ref{sec:robustcheck} checks Theorem~\ref{thm:dr} on single tests with known conditional laws. With one correct conditional model the e-values of e-Lancaster, e-NCP and e-KDE have mean one even when the other model is misspecified; with both models wrong the bias does not vanish as $n_0$ grows and is amplified by the $n_1$ factors of the product, as the theorem predicts; the total-variation bound of Proposition~\ref{thm:robust} is valid but far from tight.

\subsection{Five-node DAG: all conditioning sets}

\begin{table}[htbp]\centering\footnotesize
\caption{Five-node DAG, $n=1000$, all conditioning sets, 200 runs per scenario. FDR target $q=0.1$ (BH, e-BH); FWER target $\alpha=0.05$ (Bonferroni, e-Bonferroni). FWER is the share of runs with at least one false edge. Monte Carlo standard errors of the FDR in brackets; those of power and SHD are at most 0.011 and 0.06. Where the FWER is 0.00, no run had a false edge, and with 95\% confidence the true FWER is below 0.015. Underlined: FDR above $q$. Time per run refers to the quadratic scenario.}\label{tab:g5}
\resizebox{\textwidth}{!}{\setlength{\tabcolsep}{3pt}
\begin{tabular}{lccccccccr}\toprule
& \multicolumn{4}{c}{monotone (Gaussian copula)} & \multicolumn{4}{c}{quadratic edges} & \\
\cmidrule(lr){2-5}\cmidrule(lr){6-9}
method & FDR (s.e.) & power & SHD & FWER & FDR (s.e.) & power & SHD & FWER & s/run\\\midrule
PC, Fisher-$z$, $\alpha=0.05$ (no correction) & \underline{0.149 (0.004)} & 1.00 & 0.91 & 0.86 & 0.071 (0.009) & 0.67 & 2.00 & 0.28 & 0.01\\
PC, Fisher-$z$ + BH & \underline{0.153 (0.004)} & 1.00 & 0.93 & 0.88 & 0.064 (0.008) & 0.66 & 1.99 & 0.24 & 0.01\\
PC, nonparanormal + BH & 0.017 (0.004) & 1.00 & 0.10 & 0.10 & 0.083 (0.009) & 0.66 & 2.06 & 0.32 & 0.01\\
PC, GCM + BH & 0.016 (0.004) & 1.00 & 0.10 & 0.10 & 0.004 (0.002) & 0.60 & 2.02 & 0.01 & 0.03\\
PC, dCRT + BH & 0.017 (0.004) & 1.00 & 0.10 & 0.10 & 0.005 (0.002) & 0.60 & 2.00 & 0.02 & 0.15\\
PC, dCRT + Bonferroni & 0.000 (0.000) & 1.00 & 0.01 & 0.00 & 0.000 (0.000) & 0.60 & 2.00 & 0.00 & 0.15\\[2pt]
PC, calibrated Fisher-$z$ e + e-BH & 0.034 (0.005) & 0.99 & 0.25 & 0.20 & 0.014 (0.004) & 0.66 & 1.74 & 0.06 & 0.19\\
PC, calibrated Fisher-$z$ e + e-Bonferroni & 0.013 (0.003) & 0.97 & 0.21 & 0.07 & 0.004 (0.002) & 0.63 & 1.85 & 0.02 & 0.19\\
PC, calibrated GCM e + e-BH & 0.000 (0.000) & 0.99 & 0.04 & 0.00 & 0.000 (0.000) & 0.60 & 2.00 & 0.00 & 0.31\\
PC, calibrated GCM e + e-Bonferroni & 0.000 (0.000) & 0.97 & 0.16 & 0.00 & 0.000 (0.000) & 0.60 & 2.00 & 0.00 & 0.31\\[2pt]
PC, RCIT + BH & 0.009 (0.003) & 0.96 & 0.26 & 0.05 & 0.010 (0.003) & 0.97 & 0.20 & 0.06 & 1.48\\
PC, KCI + BH & 0.025 (0.004) & 1.00 & 0.17 & 0.14 & 0.030 (0.005) & 1.00 & 0.18 & 0.17 & 73.59\\
PC, KCI + Bonferroni & 0.003 (0.001) & 0.98 & 0.14 & 0.01 & 0.003 (0.001) & 1.00 & 0.01 & 0.01 & 73.59\\[2pt]
GES (BIC score) & \underline{0.211 (0.006)} & 1.00 & 1.41 & 0.93 & 0.057 (0.007) & 0.81 & 1.23 & 0.27 & 0.01\\
NOTEARS (linear) & 0.000 (0.000) & 0.64 & 1.78 & 0.00 & \underline{0.201 (0.007)} & 0.60 & 2.79 & 0.81 & 0.10\\[2pt]
PC, RL coin-bet e + e-BH & 0.000 (0.000) & 0.86 & 0.69 & 0.00 & 0.000 (0.000) & 1.00 & 0.00 & 0.00 & 13.45\\
PC, RL coin-bet e + e-Bonferroni & 0.000 (0.000) & 0.82 & 0.91 & 0.00 & 0.000 (0.000) & 1.00 & 0.00 & 0.00 & 13.45\\[2pt]
\textbf{PC, e-Lancaster + e-BH} & 0.000 (0.000) & 0.99 & 0.04 & 0.00 & 0.000 (0.000) & 0.94 & 0.30 & 0.00 & 0.60\\
\textbf{PC, e-Lancaster + e-Bonferroni} & 0.000 (0.000) & 0.93 & 0.36 & 0.00 & 0.000 (0.000) & 0.90 & 0.52 & 0.00 & 0.60\\
\textbf{PC, e-NCP + e-BH} & 0.001 (0.001) & 0.97 & 0.14 & 0.01 & 0.000 (0.000) & 0.97 & 0.14 & 0.00 & 92.80\\
\textbf{PC, e-NCP + e-Bonferroni} & 0.000 (0.000) & 0.92 & 0.40 & 0.00 & 0.000 (0.000) & 0.92 & 0.42 & 0.00 & 92.80\\
\textbf{PC, e-KDE + e-BH} & 0.000 (0.000) & 0.95 & 0.27 & 0.00 & 0.000 (0.000) & 0.92 & 0.40 & 0.00 & 1.70\\
\textbf{PC, e-KDE + e-Bonferroni} & 0.000 (0.000) & 0.87 & 0.67 & 0.00 & 0.000 (0.000) & 0.85 & 0.72 & 0.00 & 1.70\\
\textbf{PC, e-mix + e-BH} & 0.000 (0.000) & 0.99 & 0.06 & 0.00 & 0.000 (0.000) & 0.96 & 0.18 & 0.00 & 93.90\\
\textbf{PC, e-mix + e-Bonferroni} & 0.000 (0.000) & 0.93 & 0.36 & 0.00 & 0.000 (0.000) & 0.91 & 0.43 & 0.00 & 93.90\\
\bottomrule\end{tabular}
}
\end{table}

The e-Lancaster method made no false discovery in any of the 200 runs of any of the four configurations (two scenarios, two sample sizes; Table~\ref{tab:g5} and Supplementary Section~\ref{app:n500}). At $n=1000$ its power is 0.99 in the monotone scenario and 0.94 in the quadratic one (0.90 and 0.84 at $n=500$). Here the search condition of Proposition~\ref{prop:edge} holds, and the guarantee is visible. The other proposed scores behave in the same way. Their e-Bonferroni procedures have no false edge in any run, and their e-BH procedures have FDR at most 0.001. Their power is close to that of e-Lancaster in all four configurations (0.83--0.99 with e-BH): e-NCP is slightly more powerful with quadratic edges (0.97 against 0.94 at $n=1000$), and e-KDE is the least powerful. e-NCP and e-mix take 80--95\,s per run, because they train two networks per test.

Raw Fisher-$z$ and GES exceed the FDR level under monotone transformations (0.15 and 0.21 at $n=1000$, with standard errors below 0.01), and NOTEARS exceeds it with quadratic edges (0.20). The rank-based nonparanormal and GCM tests are accurate in the monotone case but miss the quadratic edges (power 0.60--0.66). The dCRT and the calibrated e-values behave in the same way: they are accurate in the monotone case but find only 0.60--0.66 of the edges with quadratic links, because both detect only dependence in conditional means or partial correlations.

The predictor-based e-values (\S\ref{sec:reyero}), run in the same pipeline with the same split and conditional laws, also have no false edge at $n=1000$. They are less powerful than e-Lancaster with monotone links (0.86 against 0.99) and more powerful with quadratic edges (1.00 against 0.94), where gradient boosting captures the quadratic conditional mean; they take about 13\,s per run, against 0.6\,s for e-Lancaster.

KCI has the highest power with quadratic edges (1.00) and keeps the FDR below $q$ with BH (0.025--0.030), which is the criterion BH controls; its FWER under BH (0.14--0.17) is not a violation. With Bonferroni KCI keeps full power with quadratic edges and a FWER of 0.01, so on this small graph it is the strongest competitor. Its cost is 74\,s per run against 0.6\,s for e-Lancaster, which is why it is not run on the larger graphs, and its validity is asymptotic, whereas the e-value guarantee holds at every $n$ under the stated conditions. RCIT is close to e-Lancaster in power (0.96--0.97 at $n=1000$), with a few false edges (FDR 0.01).

\subsection{Random twelve-node DAGs: PC-stable search}\label{sec:large12}

\begin{table}[htbp]\centering\footnotesize
\caption{Random twelve-node DAGs, $n=1000$, PC-stable with $|S|\le3$, 100 runs. FDR target $q=0.1$ (BH, e-BH); FWER target $\alpha=0.05$ (Bonferroni, e-Bonferroni). Underlined: FDR above $q$, or FWER above $\alpha$ for a FWER procedure. Time per run refers to the linear scenario.}\label{tab:g12}
\setlength{\tabcolsep}{3pt}
\begin{tabular}{lccccccccr}\toprule
& \multicolumn{4}{c}{linear Gaussian (control)} & \multicolumn{4}{c}{mixed nonlinear edges} & \\
\cmidrule(lr){2-5}\cmidrule(lr){6-9}
method & FDR & power & SHD & FWER & FDR & power & SHD & FWER & s/run\\\midrule
PC, Fisher-$z$, $\alpha=0.05$ (no correction) & 0.036 & 0.92 & 1.63 & 0.37 & \underline{0.211} & 0.72 & 6.74 & 0.92 & 0.03\\
PC, Fisher-$z$ + BH & 0.022 & 0.91 & 1.53 & 0.24 & \underline{0.178} & 0.71 & 6.35 & 0.88 & 0.03\\
PC, Fisher-$z$ + Bonferroni & 0.011 & 0.89 & 1.70 & \underline{0.11} & \underline{0.131} & 0.66 & 6.21 & \underline{0.74} & 0.03\\[2pt]
PC, nonparanormal + BH & 0.022 & 0.91 & 1.53 & 0.24 & \underline{0.175} & 0.69 & 6.45 & 0.88 & 0.03\\
PC, nonparanormal + Bonferroni & 0.012 & 0.89 & 1.73 & \underline{0.11} & \underline{0.126} & 0.65 & 6.28 & \underline{0.72} & 0.03\\[2pt]
PC, GCM + BH & 0.022 & 0.91 & 1.52 & 0.22 & 0.089 & 0.68 & 5.49 & 0.59 & 0.10\\
PC, GCM + Bonferroni & 0.011 & 0.89 & 1.72 & \underline{0.11} & 0.055 & 0.63 & 5.67 & \underline{0.40} & 0.10\\[2pt]
PC, dCRT + BH & 0.022 & 0.91 & 1.53 & 0.24 & \underline{0.146} & 0.69 & 6.07 & 0.82 & 0.26\\
PC, dCRT + Bonferroni & 0.011 & 0.89 & 1.70 & \underline{0.11} & \underline{0.108} & 0.65 & 6.05 & \underline{0.66} & 0.26\\[2pt]
PC, calibrated Fisher-$z$ e + e-BH & 0.013 & 0.87 & 2.00 & 0.14 & \underline{0.108} & 0.61 & 6.53 & 0.64 & 0.44\\
PC, calibrated Fisher-$z$ e + e-Bonferroni & 0.008 & 0.84 & 2.33 & \underline{0.09} & 0.091 & 0.57 & 6.86 & \underline{0.57} & 0.44\\
PC, calibrated GCM e + e-BH & 0.011 & 0.87 & 1.95 & 0.13 & 0.050 & 0.59 & 6.18 & 0.36 & 0.74\\
PC, calibrated GCM e + e-Bonferroni & 0.007 & 0.84 & 2.38 & \underline{0.09} & 0.038 & 0.55 & 6.57 & \underline{0.28} & 0.74\\[2pt]
PC, RCIT + BH & 0.016 & 0.88 & 1.83 & 0.18 & 0.003 & 0.84 & 2.26 & 0.04 & 6.80\\
PC, RCIT + Bonferroni & 0.007 & 0.84 & 2.34 & \underline{0.09} & 0.001 & 0.74 & 3.71 & 0.01 & 6.80\\[2pt]
GES (BIC score) & \underline{0.127} & 0.97 & 2.70 & 0.73 & \underline{0.255} & 0.76 & 7.29 & 0.97 & 0.13\\
NOTEARS (linear) & \underline{0.156} & 0.89 & 3.90 & 0.95 & 0.088 & 0.49 & 7.91 & 0.47 & 0.55\\[2pt]
PC, RL coin-bet e + e-BH & 0.007 & 0.79 & 3.09 & 0.08 & 0.000 & 0.95 & 0.65 & 0.00 & 35.20\\
PC, RL coin-bet e + e-Bonferroni & 0.006 & 0.73 & 3.80 & \underline{0.06} & 0.000 & 0.91 & 1.26 & 0.00 & 35.20\\[2pt]
\textbf{PC, e-Lancaster + e-BH} & 0.012 & 0.86 & 2.16 & 0.13 & 0.023 & 0.89 & 1.88 & 0.26 & 2.32\\
\textbf{PC, e-Lancaster + e-Bonferroni} & 0.008 & 0.82 & 2.61 & \underline{0.09} & 0.014 & 0.81 & 2.89 & \underline{0.15} & 2.32\\
\textbf{PC, e-NCP + e-BH} & 0.011 & 0.85 & 2.22 & 0.12 & 0.024 & 0.90 & 1.69 & 0.29 & 279.70\\
\textbf{PC, e-NCP + e-Bonferroni} & 0.007 & 0.81 & 2.67 & \underline{0.08} & 0.014 & 0.83 & 2.56 & \underline{0.16} & 279.70\\
\textbf{PC, e-KDE + e-BH} & 0.009 & 0.83 & 2.47 & 0.11 & 0.019 & 0.86 & 2.20 & 0.23 & 5.20\\
\textbf{PC, e-KDE + e-Bonferroni} & 0.005 & 0.79 & 3.03 & \underline{0.06} & 0.006 & 0.77 & 3.27 & \underline{0.07} & 5.20\\
\textbf{PC, e-mix + e-BH} & 0.013 & 0.86 & 2.13 & 0.14 & 0.023 & 0.90 & 1.71 & 0.27 & 326.00\\
\textbf{PC, e-mix + e-Bonferroni} & 0.008 & 0.82 & 2.64 & \underline{0.09} & 0.014 & 0.83 & 2.61 & \underline{0.15} & 326.00\\
\bottomrule\end{tabular}

\end{table}

With linear Gaussian data (Table~\ref{tab:g12}, left) the correctly specified tests are best: Fisher-$z$ with BH reaches SHD 1.53 and power 0.91, and the dCRT matches it, while the calibrated e-values are close to e-Lancaster (SHD 1.95--2.00 against 2.16). e-Lancaster keeps a low FDR (0.012) but has lower power (0.86), the price of the sample split and of the e-value calibration when a simple parametric test is correct. GES and NOTEARS find many edges but include false ones in 73--95\% of runs.

With nonlinear edges (Table~\ref{tab:g12}, right; Figure~\ref{fig:graph}b in the Supplement) the linear methods break down: PC with Fisher-$z$ or nonparanormal tests, with or without BH, and GES have FDR 0.13--0.26, above $q$, and power 0.65--0.76, and NOTEARS finds less than half of the edges. The GCM keeps the FDR below $q$ but misses a third of the edges, because sine and tanh dependence is poorly captured by the conditional means of a polynomial regression. The dCRT exceeds the FDR level (0.146), and so do the calibrated Fisher-$z$ e-values (0.108), both with power 0.61--0.69; calibrated GCM e-values keep the FDR (0.050) but have power 0.59. The two nonparametric engines are far ahead. RCIT with BH has FDR 0.003, power 0.84 and SHD 2.26, and e-Lancaster with e-BH has power 0.89, SHD 1.88 and FDR 0.023, at less than half of RCIT's run time. The predictor-based e-values do better here: power 0.95, SHD 0.65 and no false edge in any run, even under PC-stable, at about fifteen times the cost of e-Lancaster. The other proposed scores give the same picture as e-Lancaster: e-NCP and e-mix are slightly more powerful with nonlinear edges (power 0.90, SHD 1.7) at about a hundred times its cost, and e-KDE is between the two in power (0.86) at about twice its cost; with linear data the four scores have power 0.83--0.86.

The FDR is below $q$ for every nonparametric method, and for the linear methods when they are correctly specified. The FWER is not controlled: under the PC-stable search no method stays below $\alpha=0.05$ in every scenario. Bonferroni on Fisher-$z$ gives 0.11 even with linear Gaussian data, where each test is exact; e-Bonferroni gives 0.09 with linear and 0.15 with nonlinear edges (0.06--0.16 with the other proposed scores); and RCIT with Bonferroni stays below the level only with nonlinear edges (0.01, against 0.09 in the linear case). If every edge statistic were valid, Bonferroni would give a FWER of at most $0.05\,|\mathcal N|/m\approx0.04$, so the excess comes from the search, not from the tests: some separating sets were never tested, because earlier type-II errors removed a parent from the neighbour sets (\S\ref{sec:propagation}). The FDR is less affected, since it tolerates a few false edges when they are few relative to the edges found. This agrees with the five-node results, where all conditioning sets are tested and the e-value method had no false edge in 800 runs; the estimated conditionals are a second, smaller source of error.

\subsection{Random twelve-node DAGs: exhaustive search}\label{sec:exhaustive}

The FWER failures of \S\ref{sec:propagation} come from the adaptive search. To confirm this, we repeated the twelve-node experiment with an \emph{exhaustive} search: for every pair, all conditioning sets with $|S|\le3$, which is 176 sets per pair and 11\,616 tests per run. Since every node has at most three parents, the tested sets always contain $\pa(i)$ and $\pa(j)$. The condition of Proposition~\ref{prop:edge} therefore holds by construction, and no test is skipped because of an earlier decision. We also add the two proposed scores and their mixture: e-Lancaster, e-NCP and e-mix. RCIT and KCI are omitted because 11\,616 tests per run are too expensive for them. We use $n=1000$ and 20 runs per scenario.

\begin{table}[htbp]\centering\footnotesize
\caption{Random twelve-node DAGs, $n=1000$, exhaustive search over all $|S|\le3$, 20 runs, centred e-NCP. FDR target $q=0.1$ (BH, e-BH); FWER target $\alpha=0.05$ (Bonferroni, e-Bonferroni). Underlined: FDR above $q$, or FWER above $\alpha$ for a FWER procedure.}\label{tab:exh}
\setlength{\tabcolsep}{3pt}
\begin{tabular}{lcccccccc}\toprule
& \multicolumn{4}{c}{linear Gaussian (control)} & \multicolumn{4}{c}{mixed nonlinear edges}\\
\cmidrule(lr){2-5}\cmidrule(lr){6-9}
method & FDR & power & SHD & FWER& FDR & power & SHD & FWER \\\midrule
Fisher-z + BH & 0.004 & 0.88 & 1.75 & 0.05& \underline{0.168} & 0.65 & 6.80 & 0.95 \\
Fisher-z + Bonferroni & 0.000 & 0.84 & 2.30 & 0.00& \underline{0.131} & 0.62 & 6.70 & \underline{0.80} \\
nonparanormal + BH & 0.004 & 0.88 & 1.75 & 0.05& \underline{0.171} & 0.64 & 7.05 & 0.90 \\
nonparanormal + Bonferroni & 0.000 & 0.84 & 2.25 & 0.00& \underline{0.135} & 0.59 & 7.10 & \underline{0.75} \\
GCM + BH & 0.004 & 0.88 & 1.75 & 0.05& 0.024 & 0.59 & 5.90 & 0.20 \\
GCM + Bonferroni & 0.000 & 0.83 & 2.35 & 0.00& 0.000 & 0.55 & 6.25 & 0.00 \\[2pt]
dCRT + BH & 0.004 & 0.88 & 1.70 & 0.05& 0.064 & 0.62 & 5.95 & 0.40 \\
dCRT + Bonferroni & 0.000 & 0.84 & 2.30 & 0.00& 0.042 & 0.58 & 6.25 & \underline{0.25} \\[2pt]
calibrated Fisher-$z$ e + e-BH & 0.000 & 0.80 & 2.80 & 0.00& 0.088 & 0.54 & 7.20 & 0.50 \\
calibrated Fisher-$z$ e + e-Bonferroni & 0.000 & 0.78 & 3.05 & 0.00& 0.071 & 0.50 & 7.50 & \underline{0.40} \\
calibrated GCM e + e-BH & 0.000 & 0.81 & 2.65 & 0.00& 0.000 & 0.49 & 7.20 & 0.00 \\
calibrated GCM e + e-Bonferroni & 0.000 & 0.78 & 3.10 & 0.00& 0.000 & 0.46 & 7.50 & 0.00 \\[2pt]
GES (BIC) & \underline{0.131} & 0.96 & 2.80 & 0.85& \underline{0.267} & 0.71 & 7.90 & 1.00 \\
NOTEARS (linear) & \underline{0.157} & 0.89 & 3.95 & 1.00& 0.100 & 0.44 & 8.65 & 0.45 \\[2pt]
RL coin-bet e + e-BH & 0.000 & 0.71 & 4.00 & 0.00& 0.000 & 0.96 & 0.50 & 0.00 \\
RL coin-bet e + e-Bonferroni & 0.000 & 0.66 & 4.75 & 0.00& 0.000 & 0.89 & 1.55 & 0.00 \\[2pt]
\textbf{e-Lancaster + e-BH} & 0.000 & 0.79 & 2.95 & 0.00& 0.008 & 0.81 & 2.75 & 0.10 \\
\textbf{e-Lancaster + e-Bonferroni} & 0.000 & 0.76 & 3.35 & 0.00& 0.000 & 0.75 & 3.55 & 0.00 \\
\textbf{e-NCP + e-BH} & 0.000 & 0.78 & 3.10 & 0.00& 0.004 & 0.85 & 2.20 & 0.05 \\
\textbf{e-NCP + e-Bonferroni} & 0.000 & 0.75 & 3.50 & 0.00& 0.000 & 0.77 & 3.25 & 0.00 \\
\textbf{e-KDE + e-BH} & 0.000 & 0.76 & 3.30 & 0.00& 0.000 & 0.77 & 3.20 & 0.00 \\
\textbf{e-KDE + e-Bonferroni} & 0.000 & 0.73 & 3.80 & 0.00& 0.000 & 0.69 & 4.35 & 0.00 \\
\textbf{e-mix + e-BH} & 0.000 & 0.79 & 3.00 & 0.00& 0.008 & 0.85 & 2.15 & 0.10 \\
\textbf{e-mix + e-Bonferroni} & 0.000 & 0.76 & 3.35 & 0.00& 0.000 & 0.77 & 3.25 & 0.00 \\
\bottomrule\end{tabular}

\end{table}

No false edge is observed with e-Bonferroni. With the exhaustive search every Bonferroni and e-Bonferroni procedure has FWER 0.00 in the linear scenario, including Fisher-$z$ + Bonferroni, which had 0.11 under PC-stable (Table~\ref{tab:g12}). All e-Bonferroni procedures have FWER 0.00 in \emph{both} scenarios; the e-BH procedures, which target the FDR, have FDR at most 0.008. With 20 runs per scenario, no observed false edge is compatible with a FWER up to $1-0.05^{1/20}\approx0.14$ (exact one-sided 95\% upper bound), and the exhaustive search also adds tests, which makes the minimum over sets more conservative. The comparison therefore supports, but does not prove, that the FWER failures of \S\ref{sec:propagation} come from the adaptive search rather than from the tests. In the nonlinear scenario the linear tests still fail (Fisher-$z$ + Bonferroni: FWER 0.80) because each of their tests is misspecified, which no search can fix.

Validity costs some power. Taking the minimum over 176 sets instead of the few sets visited by PC lowers the edge e-values of weak true edges: e-Lancaster + e-BH has power 0.81 with nonlinear edges, against 0.89 under PC-stable. With linear Gaussian data, the Fisher-$z$ tests, correctly specified there, are more powerful (0.88 against 0.78--0.79 for the e-value methods).

Among the proposed scores, the centred e-NCP is the strongest with nonlinear edges. It has power 0.85, SHD 2.20 and FDR 0.004, against SHD 2.75 for e-Lancaster and 5.9--8.7 for the classical tests, the calibrated e-values and the dCRT. The predictor-based e-values do better still: no false edge in any run, power 0.96 and SHD 0.50 with e-BH, with a gradient-boosting predictor that sees the nonlinear mechanisms directly; with linear Gaussian data they are the least powerful e-values (power 0.71, SHD 4.00). They take about 40--55 minutes per run, against about 6 for e-Lancaster. The mixture e-mix is best overall (power 0.85, SHD 2.15). With linear Gaussian data the three e-value methods are equivalent (power 0.78--0.79, no false edge in any run). The price is computational: e-NCP takes about 10 minutes per run (23\,232 networks), e-Lancaster about 6. e-KDE is the most conservative of the proposed scores: no false edge in any run in either scenario, with power 0.77 (nonlinear) and 0.76 (linear) and SHD 3.2--3.3, between the e-values and the other methods; it takes about 2 minutes per run.

The gain comes from the CI e-value, not from e-BH alone. The calibrated e-values go through exactly the same pipeline. With nonlinear edges, calibrated Fisher-$z$ e-values have FDR 0.088, power 0.54 and SHD 7.20, and their e-Bonferroni procedure has FWER 0.40, because every batch test is misspecified; calibrated GCM e-values stay valid but have power 0.49. With linear Gaussian data the calibrated e-values are as good as ours (power 0.80--0.81 against 0.78--0.79): calibrating a correct p-value costs little there, and the advantage of our e-values lies in the nonlinear case.

The dCRT behaves like the GCM. With linear data it matches Fisher-$z$ (power 0.88, SHD 1.70). With nonlinear edges it has power 0.62 and SHD 5.95, since its statistic only sees dependence in the conditional means; and because both quadratic regressions are misspecified for sine and tanh edges, the double-robustness condition fails and Bonferroni no longer controls the FWER (0.25). Our e-Bonferroni procedures have FWER 0.00, and e-BH gains about 0.23 in power and 3.7 in SHD.

To evaluate e-Lancaster-Z on graphs, we repeat this experiment in two scenarios: the mixed scenario above, with the same seeds, and an effect-modification scenario (Table~\ref{tab:graphz}) in which every node with at least two parents also receives the product term $0.8\,\mathrm{Pa}_1\mathrm{Pa}_2$ of its first two parents, so that the effect of one parent depends on another. e-Lancaster-Z has the highest power and the smallest SHD in both scenarios (0.91 and 0.88, SHD 1.30 and 1.75), with FDR at most 0.008, and with e-Bonferroni it has no false edge in any run. Its gain over e-Lancaster is largest in the mixed scenario (power 0.88 against 0.81), where no interaction was added: with nonlinear mechanisms and several parents, the dependence between a node and one parent given the others already changes with the conditioning variables. Fisher-$z$ exceeds the FDR level (0.13--0.26) and the dCRT has power of about 0.6. e-Lancaster-Z, which doubly normalises a score for every test point, takes about five times the computing time of e-Lancaster (about 0.04 against 0.01 seconds per test).

\begin{table}[htbp]\centering\footnotesize
\caption{Twelve-node DAGs with nonlinear edges, exhaustive search over $|S|\le3$, $n=1000$, 20 runs; $q=0.1$, $\alpha=0.05$. Effect modification: as the mixed scenario, plus a product of the first two parents for every node with at least two parents. Underlined: FDR above $q$.}\label{tab:graphz}
\begin{tabular}{llcccc}\toprule
scenario & method & FDR & power & SHD & FWER\\\midrule
effect modification & \textbf{e-Lancaster-Z} + e-BH & 0.004 & \textbf{0.91} & \textbf{1.30} & 0.05\\
 & \textbf{e-Lancaster-Z} + e-Bonf & 0.000 & 0.85 & 2.15 & 0.00\\
 & \textbf{e-Lancaster} + e-BH & 0.000 & 0.87 & 1.85 & 0.00\\
 & \textbf{e-Lancaster} + e-Bonf & 0.000 & 0.78 & 3.15 & 0.00\\
 & Fisher-$z$ + BH & \underline{0.263} & 0.63 & 8.50 & 0.95\\
 & Fisher-$z$ + Bonferroni & \underline{0.215} & 0.58 & 8.25 & 0.85\\
 & dCRT + BH & 0.065 & 0.58 & 6.50 & 0.50\\
 & dCRT + Bonferroni & 0.027 & 0.54 & 6.75 & 0.20\\[2pt]
mixed & \textbf{e-Lancaster-Z} + e-BH & 0.008 & \textbf{0.88} & \textbf{1.75} & 0.10\\
 & \textbf{e-Lancaster-Z} + e-Bonf & 0.000 & 0.79 & 3.00 & 0.00\\
 & \textbf{e-Lancaster} + e-BH & 0.008 & 0.81 & 2.75 & 0.10\\
 & \textbf{e-Lancaster} + e-Bonf & 0.000 & 0.75 & 3.55 & 0.00\\
 & Fisher-$z$ + BH & \underline{0.168} & 0.65 & 6.80 & 0.95\\
 & Fisher-$z$ + Bonferroni & \underline{0.131} & 0.62 & 6.70 & 0.80\\
 & dCRT + BH & 0.064 & 0.62 & 5.95 & 0.40\\
 & dCRT + Bonferroni & 0.042 & 0.58 & 6.25 & 0.25\\
\bottomrule\end{tabular}

\end{table}

In the low-dimensional setting of PC-p \citep{strobl2019pcp}, with $p=20$ and PC-stable at level 0.01 (Supplementary Section~\ref{sec:ssv}), the conclusions are the same. With linear Gaussian data the correctly specified Fisher-$z$ test is the most powerful. With nonlinear edges PC-p with Fisher-$z$ exceeds the FDR level (0.14), the e-values keep it below $q$ (0.053--0.062) with the SHD of PC-p with RCIT at about 1/50 of its cost, the predictor-based e-values are the most powerful (0.75), and e-Bonferroni does not control the FWER under the adaptive search (0.40--0.47).

\subsection{Predictor-based e-values on graphs}\label{sec:reyerograph}

We plug the predictor-based e-values into our edge rule ($\min_S e$, e-BH or e-Bonferroni) on the eight-node graphs of \S\ref{sec:consistency-exp} (eight nonlinear edges, in-degree at most two, all $|S|\le2$, 20 runs), with the same split and, for the resampling of $X$, the same estimated conditional law as our e-values. Table~\ref{tab:reyerograph} shows three findings. (i) With the default quadratic conditional models, which are misspecified for the sine and tanh edges, the predictor-based e-values have no false edge, whereas ours lose error control as $n$ grows: the FWER of e-Bonferroni rises from 0.05 at $n=1000$ to 0.35--0.50 at $n=2000$, and the FDR of e-BH approaches the nominal level (0.096--0.097). This is what Theorem~\ref{thm:dr} predicts: with both conditional models wrong, the product of the calibration errors does not vanish, and its effect on the mean of the e-value grows like $(1+\lambda\beta)^{n_1}$ with the size of the test half. For the predictor-based e-values, the second factor of the product is the dependence of the fitted predictor on $X$ under the null, which a flexible gradient-boosting predictor keeps small even when the law of $X$ given $Z$ is misspecified. (ii) With the additive spline conditionals of \S\ref{sec:consistency-exp}, which are consistent here, our e-values have no false edge in any run at either sample size, and e-Lancaster-Z has power 0.94 and 0.99, close to that of the predictor-based e-values with the same spline resampling (0.96 and 0.99, also with no false edge). Together with Table~\ref{tab:reyero}, this delimits the comparison: with consistent conditional models the two constructions have the same accuracy and nearly the same power on these graphs, whose dependence a squared-error loss can see, and the predictor-based e-values are more forgiving of a misspecified conditional model. Exactness requires one correct conditional law per separating test, and with estimated laws one consistent model keeps the inflation bounded; but with the quadratic model both endpoint models of the separating tests are misspecified for the sine and $\tanh$ mechanisms, whereas the predictor-based e-values pair the quadratic model of $X$ given $Z$ with a flexible gradient-boosting predictor of $Y$. In exchange ours detect dependence in the spread of $Y$, to which a loss-based statistic is blind, and are more powerful at small $n$. (iii) With both conditional laws estimated by the gradient-boosting regression used by the predictor-based e-values (location model with out-of-fold residuals), e-Lancaster recovers error control without any knowledge of the mechanisms: no false edge with e-Bonferroni at either sample size, and FDR 0.006 with e-BH at $n=2000$. The price is power at the smaller sample size (0.83 against 0.90 with the quadratic model at $n=1000$; 0.96 at $n=2000$), because a noisy estimate of the conditional mean dilutes the dependence of both transforms, whereas the predictor-based e-values use the flexible fit only to predict $Y$. The cost per run, about 40--50\,s, is a third of that of the predictor-based e-values. The same pattern holds in the other benchmarks with nonlinear edges (runs not reported in the tables): flexible conditionals restore the FWER of e-Bonferroni (from 0.15--0.40 to 0.00 under PC-stable and in the PC-p setting) and lose 1--10 points of power, and the predictor-based e-values remain more powerful when the dependence is in the conditional mean. Supplementary Section~\ref{sec:robustgraphexp} shows the same mechanism on eight-node graphs with Gaussian linear conditionals: no false edge when the models are correct, and FDR above $q$ (0.14--0.15) when both are wrong, an excess that grows with $n_1$.

\begin{table}[htbp]\centering\footnotesize
\caption{Eight-node DAGs with nonlinear edges, exhaustive search over $|S|\le2$, 20 runs; $q=0.1$, $\alpha=0.05$. RL: predictor-based e-values, plugged into the same edge rule. Conditional model: quadratic (default), additive cubic splines or gradient boosting for both conditional laws; RL resamples $X$ from the same model, with its gradient-boosting predictor of $Y$ in both cases. Underlined: FWER above $\alpha$ for e-Bonferroni.}\label{tab:reyerograph}
\begin{tabular}{lllcccc}\toprule
$n$ & method & conditional model & FDR & power & SHD & FWER\\\midrule
1000 & \textbf{e-Lancaster} + e-BH & quadratic & 0.020 & 0.90 & 0.95 & 0.15\\
 & \textbf{e-Lancaster-Z} + e-BH & quadratic & 0.020 & 0.96 & 0.50 & 0.15\\
 & \textbf{e-Lancaster} + e-BH & splines & 0.000 & 0.88 & 0.95 & 0.00\\
 & \textbf{e-Lancaster-Z} + e-BH & splines & 0.000 & 0.94 & 0.45 & 0.00\\
 & \textbf{e-Lancaster} + e-BH & gradient boosting & 0.000 & 0.83 & 1.35 & 0.00\\
 & RL sign + e-BH & quadratic & 0.000 & 0.96 & 0.30 & 0.00\\
 & RL coin-bet + e-BH & quadratic & 0.000 & 0.97 & 0.25 & 0.00\\
 & RL sign + e-BH & splines & 0.000 & 0.96 & 0.35 & 0.00\\
 & RL coin-bet + e-BH & splines & 0.000 & 0.96 & 0.35 & 0.00\\[2pt]
 & \textbf{e-Lancaster} + e-Bonf & quadratic & 0.008 & 0.83 & 1.40 & 0.05\\
 & \textbf{e-Lancaster-Z} + e-Bonf & quadratic & 0.007 & 0.93 & 0.65 & 0.05\\
 & \textbf{e-Lancaster} + e-Bonf & splines & 0.000 & 0.82 & 1.40 & 0.00\\
 & \textbf{e-Lancaster-Z} + e-Bonf & splines & 0.000 & 0.91 & 0.70 & 0.00\\
 & \textbf{e-Lancaster} + e-Bonf & gradient boosting & 0.000 & 0.74 & 2.10 & 0.00\\
 & RL sign + e-Bonf & quadratic & 0.000 & 0.94 & 0.50 & 0.00\\
 & RL coin-bet + e-Bonf & quadratic & 0.000 & 0.94 & 0.50 & 0.00\\
 & RL sign + e-Bonf & splines & 0.000 & 0.94 & 0.50 & 0.00\\
 & RL coin-bet + e-Bonf & splines & 0.000 & 0.93 & 0.55 & 0.00\\\midrule
2000 & \textbf{e-Lancaster} + e-BH & quadratic & 0.096 & 0.98 & 1.05 & 0.65\\
 & \textbf{e-Lancaster-Z} + e-BH & quadratic & 0.097 & 0.98 & 1.05 & 0.65\\
 & \textbf{e-Lancaster} + e-BH & splines & 0.000 & 0.97 & 0.25 & 0.00\\
 & \textbf{e-Lancaster-Z} + e-BH & splines & 0.000 & 0.99 & 0.10 & 0.00\\
 & \textbf{e-Lancaster} + e-BH & gradient boosting & 0.006 & 0.96 & 0.40 & 0.05\\
 & RL sign + e-BH & quadratic & 0.000 & 0.99 & 0.05 & 0.00\\
 & RL coin-bet + e-BH & quadratic & 0.000 & 0.99 & 0.05 & 0.00\\
 & RL sign + e-BH & splines & 0.000 & 0.99 & 0.05 & 0.00\\
 & RL coin-bet + e-BH & splines & 0.000 & 0.99 & 0.05 & 0.00\\[2pt]
 & \textbf{e-Lancaster} + e-Bonf & quadratic & 0.045 & 0.97 & 0.65 & \underline{0.35}\\
 & \textbf{e-Lancaster-Z} + e-Bonf & quadratic & 0.067 & 0.98 & 0.75 & \underline{0.50}\\
 & \textbf{e-Lancaster} + e-Bonf & splines & 0.000 & 0.94 & 0.45 & 0.00\\
 & \textbf{e-Lancaster-Z} + e-Bonf & splines & 0.000 & 0.97 & 0.20 & 0.00\\
 & \textbf{e-Lancaster} + e-Bonf & gradient boosting & 0.000 & 0.92 & 0.65 & 0.00\\
 & RL sign + e-Bonf & quadratic & 0.000 & 0.99 & 0.10 & 0.00\\
 & RL coin-bet + e-Bonf & quadratic & 0.000 & 0.99 & 0.10 & 0.00\\
 & RL sign + e-Bonf & splines & 0.000 & 0.99 & 0.10 & 0.00\\
 & RL coin-bet + e-Bonf & splines & 0.000 & 0.99 & 0.10 & 0.00\\
\bottomrule\end{tabular}

\end{table}

\subsection{Real data: the Sachs protein-signalling network}\label{sec:sachs}

\citet{sachs2005} measured 11 phosphorylated proteins and phospholipids in single human T cells by flow cytometry, under several stimulatory and inhibitory conditions. It is the most widely used real data set in causal discovery, because a reference network is available. We use only the observational CD3/CD28 condition ($n=853$; the first block of the data distributed with the Causal Discovery Toolbox, \citealp{kalainathan2020cdt}), so that all cells share one distribution. As reference we use the consensus network distributed with the same toolbox, with 18 directed edges. The recorded intensities have many ties: each variable takes between 249 and 367 distinct values among the 853 cells. Normal scores would give tied values the same transform, so that the transforms would have atoms and the continuity required by Propositions~\ref{prop:valid} and~\ref{prop:zvalid} would fail. For the e-values we therefore break ties at random before computing the normal scores, by adding to each value uniform noise smaller than a quarter of the smallest gap between distinct values; this keeps the order of distinct values, orders tied values at random, and is the randomised transform of Step~1 on the rank scale. A different tie-breaking is drawn for each of the five splits, and the predictor-based e-values use the same five splits and tie-breakings. The p-value methods, GES and NOTEARS use the original data. The selected edges are the same as without tie-breaking.

The reference is \emph{not} a ground truth. It is compiled from the biological literature, it is surely incomplete, it contains a feedback cycle (Plc$\gamma\to$PIP2$\to$PIP3$\to$Plc$\gamma$) that no DAG can represent, and the system has unmeasured regulators. Agreement with it is therefore informative but not a measure of error rates. All methods use the exhaustive search with $|S|\le3$, the largest in-degree of the consensus graph. The e-values are averaged over five random sample splits for each test and then minimised over the tested sets, $E_{ij}=\min_S\frac15\sum_{s=1}^5e^{(s)}_{ij\mid S}$; an average of e-values is again an e-value, and averaging removes most of the dependence on a particular split. e-NCP uses the centred network score.

\begin{table}[htbp]\centering\footnotesize
\caption{Sachs et al.\ (2005), CD3/CD28 condition ($n=853$, $p=11$). Skeleton found by each method, compared with the 18-edge consensus network. $q=0.1$ for BH/e-BH, $\alpha=0.05$ for Bonferroni/e-Bonferroni.}\label{tab:sachs}
\begin{tabular}{lcccc}\toprule
method & edges & in consensus & not in consensus & SHD to consensus\\\midrule
Fisher-$z$ + BH & 8 & 7 & 1 & 12\\
Fisher-$z$ + Bonferroni & 7 & 6 & 1 & 13\\
nonparanormal + BH & 6 & 5 & 1 & 14\\
nonparanormal + Bonferroni & 5 & 4 & 1 & 15\\
GCM + BH & 6 & 5 & 1 & 14\\
GCM + Bonferroni & 5 & 4 & 1 & 15\\
RCIT + BH & 2 & 2 & 0 & 16\\
RCIT + Bonferroni & 2 & 2 & 0 & 16\\
calibrated Fisher-$z$ e + e-BH & 8 & 7 & 1 & 12\\
calibrated Fisher-$z$ e + e-Bonferroni & 8 & 7 & 1 & 12\\
calibrated GCM e + e-BH & 5 & 4 & 1 & 15\\
calibrated GCM e + e-Bonferroni & 5 & 4 & 1 & 15\\
dCRT + BH & 7 & 6 & 1 & 13\\
dCRT + Bonferroni & 6 & 5 & 1 & 14\\
RL coin-bet e + e-BH & 8 & 6 & 2 & 14\\
RL coin-bet e + e-Bonferroni & 8 & 6 & 2 & 14\\[2pt]
\textbf{e-Lancaster + e-BH} & 10 & 8 & 2 & 12\\
\textbf{e-Lancaster + e-Bonferroni} & 9 & 7 & 2 & 13\\
\textbf{e-NCP + e-BH} & 10 & 8 & 2 & 12\\
\textbf{e-NCP + e-Bonferroni} & 9 & 7 & 2 & 13\\
\textbf{e-KDE + e-BH} & 9 & 7 & 2 & 13\\
\textbf{e-KDE + e-Bonferroni} & 9 & 7 & 2 & 13\\
\textbf{e-mix + e-BH} & 10 & 8 & 2 & 12\\
\textbf{e-mix + e-Bonferroni} & 9 & 7 & 2 & 13\\
PC-stable, Fisher-$z$, $\alpha=0.05$ & 8 & 7 & 1 & 12\\
GES (BIC) & 8 & 7 & 1 & 12\\
NOTEARS (linear) & 4 & 3 & 1 & 16\\
\bottomrule\end{tabular}

\end{table}

The three e-value methods recover more consensus edges than any other method: e-Lancaster, e-NCP and e-mix all find 8 of 18 with e-BH, and 7 with e-Bonferroni. They also select two edges outside the consensus instead of one, so that their structural Hamming distance to the consensus, 12, equals that of Fisher-$z$ with BH, PC-stable and GES: the gain is in consensus edges, not in overall distance. The other methods find 7 (PC-stable, GES, Fisher-$z$, and the calibrated Fisher-$z$ e-values of \citealp{csillag2025ppe}), 6 (dCRT, with one edge outside the consensus, and the predictor-based e-values, with the same two edges outside the consensus as ours), 5 (nonparanormal, GCM), 4 (calibrated GCM e-values), 3 (NOTEARS) and 2 (RCIT). With the same pipeline and e-BH, the calibrated Fisher-$z$ e-values find the same edges as our e-values except Plc$\gamma$--PIP2 and P38--Jnk, which suggests that the strongest dependences in these data are largely linear. The edges found are Raf--Mek, Plc$\gamma$--PIP2, Plc$\gamma$--PIP3, PIP2--PIP3, PKC--P38, PKC--Jnk, PKA--Erk and PKA--Akt. The kernel e-value e-KDE finds 7 of them (all but Plc$\gamma$--PIP3) and the same two edges outside the consensus.

Both edges outside the consensus are plausible. The strongest edge of all, Erk--Akt ($\log_{10}E=75$), is exactly the novel influence that \citet{sachs2005} predicted from these data and \emph{validated experimentally}: inhibiting Erk1 reduced phosphorylated Akt. The second, P38--Jnk, links two kinases with common upstream regulators (PKC, PKA) and probably reflects a shared unmeasured input.

Several consensus edges are found by no method, for example Mek--Erk and the PKA/PKC edges into Raf and Mek. With observational data alone these dependences may be too weak to detect; interventional conditions would be needed to recover them.

RCIT is very conservative here: 2 edges with our seed, and between 1 and 3 with others, since its random features vary between runs. A possible reason is that its random-feature approximation loses power with skewed, heavy-tailed cytometry data and conditioning sets of size up to 3.

\section{Concluding remarks}\label{sec:disc}

On the scale of the conditional probability integral transforms, the optimal model-X e-value becomes a density on the unit square whose null value is known. This is what makes it estimable without a model for $Y$ given $(X,Z)$, by sample moments of a Legendre expansion, and safe to bet with once it is doubly normalised: the e-value stays exact if either conditional law is correct, and its bias is a product of two calibration errors when both are estimated. On the graph, error control then becomes a property of the search rather than of the tests. If a separating set of every non-adjacent pair is always tested, the edge e-values control the FDR and the FWER under any dependence among the tests; under the adaptive PC search this can fail, and in our experiments it does for the FWER of every method.

The guarantees have limits. Exactness needs one known conditional law per separating test. With both estimated, a consistent model for one of them keeps the inflation bounded whatever the other, but the inflation tends to one only when both are consistent; with both wrong the bias accumulates over the test half, so that error control degrades as $n$ grows (Table~\ref{tab:reyerograph}). Predictor-based e-values are more forgiving in this respect, and the choice of the conditional models matters more for our e-values than for loss-based ones; consistent models, such as the additive splines or the neural location model of \S\ref{sec:consistency-exp}, remove the problem in our experiments, and so do gradient-boosting conditionals, which need no knowledge of the mechanisms but cost some power at moderate $n$ (\S\ref{sec:reyerograph}). The graph benchmarks use a homoscedastic location model for every conditional law, for speed, although a conditional law given a set that is not the parent set can be heteroscedastic even under additive noise; location-scale transforms (Supplementary Section~\ref{sec:residual}) would address this at a higher cost. Under PC-restricted searches the separating set can be lost, so the FWER is not controlled in practice, while the exhaustive search that restores it costs $O(p^{d+2})$ tests and needs a bound $d$ on the in-degree. The sample split costs power when a parametric test is correct, and for a single test the e-value calibration is conservative: the same score calibrated as a conditional randomisation p-value is more powerful (Supplementary Section~\ref{sec:samescore}), although it exceeds its level with estimated conditionals; on graphs, with procedures valid under arbitrary dependence, the two calibrations have the same power, and the e-values add guarantees without resampling rather than power. Finally, e-Lancaster-Z does not remove the dimension of $Z$: its $K^2(L+1)$ coefficients make a rich basis affordable only for small conditioning sets, and the linear basis we use captures effect modification that is monotone in each conditioning variable, not interactions among them.

Several extensions are natural. A search that preserves separating sets at a lower cost than the exhaustive one, for instance all small subsets of neighbour sets screened on an independent subsample, would extend the guarantee to adaptive searches. NCP scores could handle multivariate pairs and high-dimensional conditioning sets, where the Lancaster expansion does not apply directly. The sequential advantages of e-values are not exercised here: a fixed-sample e-value does not authorise optional stopping, and a sequential version, collecting new data only for undecided edges, would need factors that are conditionally valid with respect to a filtration. The benchmark also does not yet include nonlinear continuous-optimisation methods such as NOTEARS-MLP or DAGMA, and the Sachs reference network is only a literature consensus.

\clearpage
\setcounter{section}{0}
\renewcommand{\thesection}{\Alph{section}}\renewcommand{\theHsection}{supp.\Alph{section}}
\begin{center}\Large\bfseries Supplementary Material\end{center}

\section{Proofs and further theory}\label{app:theory}

This section first collects the standard results used in the proofs (\S\ref{app:tools}), then gives the proofs of the results stated in \S\S\ref{sec:robust}--\ref{sec:ztheory}, the lemmas they use, and further results: score-aware bounds, rates for the inflation, numerical exactness of the Sinkhorn scaling, the relation to the GCM and the dCRT, and the full theory for the conditioning-dependent score.

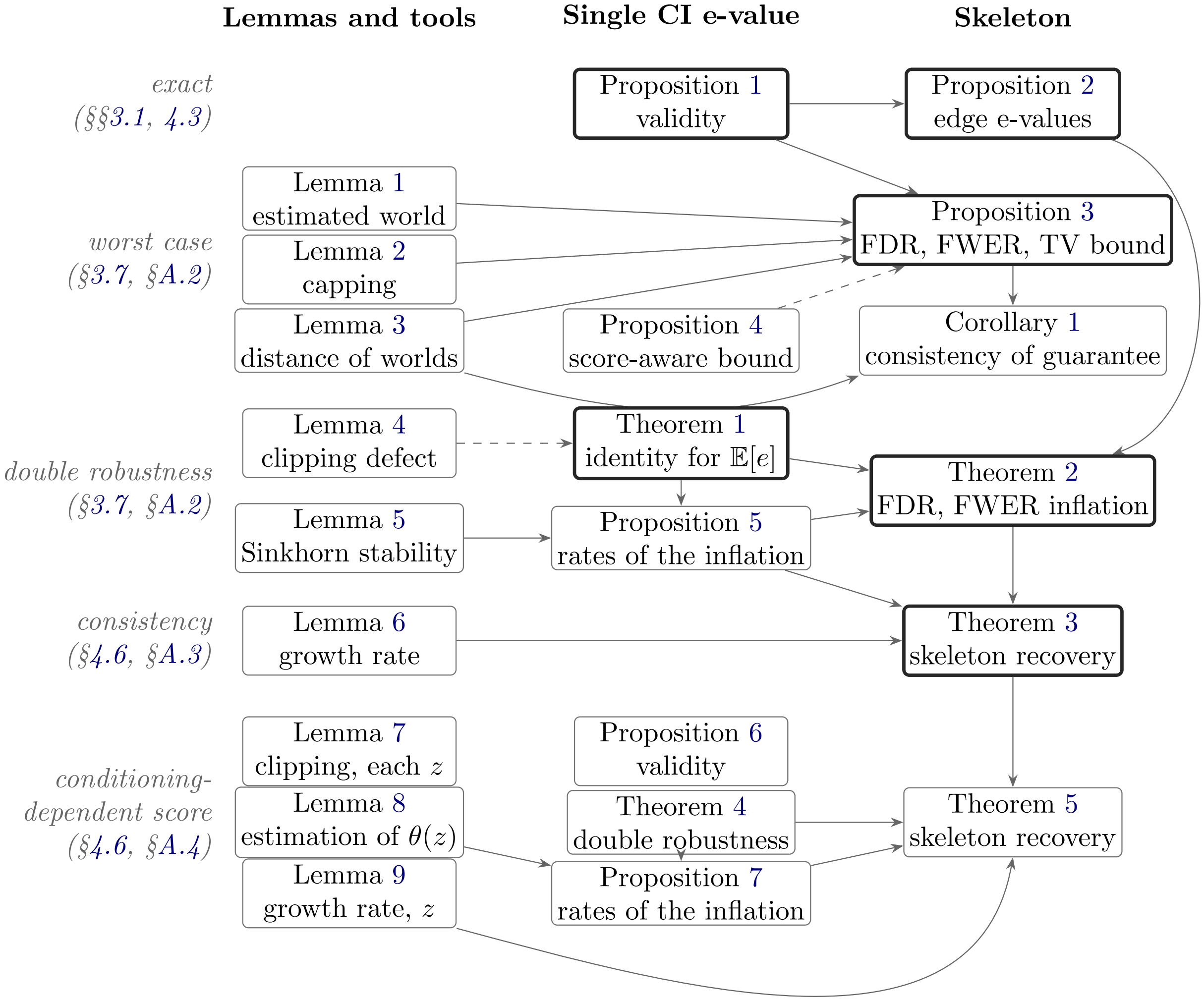
\begin{figure}[htbp]\centering
\resizebox{\textwidth}{!}{%
\begin{tikzpicture}[
  r/.style={draw=black!55, rounded corners=2pt, align=center, font=\footnotesize, minimum width=27mm, minimum height=8mm, inner sep=2pt, fill=white},
  m/.style={r, very thick, draw=black!85},
  a/.style={-{Stealth[length=1.6mm]}, black!60},
  d/.style={a, dashed},
  band/.style={font=\footnotesize\itshape, black!60, anchor=east, align=right}]
\node[font=\footnotesize\bfseries] at (0,1.1) {Lemmas and tools};
\node[font=\footnotesize\bfseries] at (4.2,1.1) {Single CI e-value};
\node[font=\footnotesize\bfseries] at (8.4,1.1) {Skeleton};
\node[band] at (-1.6,0) {exact\\ (\S\S\ref{sec:lancaster}, \ref{sec:edge})};
\node[m] (p1) at (4.2,0) {Proposition~\ref{prop:valid}\\ validity};
\node[m] (p2) at (8.4,0) {Proposition~\ref{prop:edge}\\ edge e-values};
\draw[a] (p1) -- (p2);
\node[band] at (-1.6,-2.0) {worst case\\ (\S\ref{sec:robust}, \S\ref{app:robust})};
\node[r] (l1) at (0,-1.2) {Lemma~\ref{lem:world}\\ estimated world};
\node[r] (l2) at (0,-2.1) {Lemma~\ref{lem:cap}\\ capping};
\node[r] (l3) at (0,-3.0) {Lemma~\ref{lem:tv}\\ distance of worlds};
\node[r] (p3) at (4.2,-3.0) {Proposition~\ref{prop:scoreaware}\\ score-aware bound};
\node[m] (t1) at (8.4,-1.6) {Proposition~\ref{thm:robust}\\ FDR, FWER, TV bound};
\node[r] (c2) at (8.4,-3.0) {Corollary~\ref{cor:rate}\\ consistency of guarantee};
\draw[a] (l1) -- (t1); \draw[a] (l2) -- (t1); \draw[a] (l3) -- (t1);
\draw[a] (p1) -- (t1); \draw[a] (t1) -- (c2); \draw[a] (l3.south east) to[out=-15,in=-160] (c2.south west);
\draw[d] (p3) -- (t1);
\node[band] at (-1.6,-4.9) {double robustness\\ (\S\ref{sec:robust}, \S\ref{app:robust})};
\node[r] (l4) at (0,-4.3) {Lemma~\ref{lem:clipdefect}\\ clipping defect};
\node[r] (l5) at (0,-5.5) {Lemma~\ref{lem:sinkhorn}\\ Sinkhorn stability};
\node[m] (t2) at (4.2,-4.3) {Theorem~\ref{thm:dr}\\ identity for $\E[e]$};
\node[r] (p4) at (4.2,-5.5) {Proposition~\ref{prop:rates}\\ rates of the inflation};
\node[m] (c1) at (8.4,-4.9) {Theorem~\ref{cor:dr}\\ FDR, FWER inflation};
\draw[d] (l4) -- (t2); \draw[a] (t2) -- (p4); \draw[a] (l5) -- (p4);
\draw[a] (t2) -- (c1); \draw[a] (p4) -- (c1);
\draw[a] (p2) to[out=-20,in=20] (c1);
\node[band] at (-1.6,-6.8) {consistency\\ (\S\ref{sec:consistency}, \S\ref{app:consistency})};
\node[r] (l6) at (0,-6.8) {Lemma~\ref{lem:growth}\\ growth rate};
\node[m] (t3) at (8.4,-6.8) {Theorem~\ref{thm:consistency}\\ skeleton recovery};
\draw[a] (l6) -- (t3); \draw[a] (p4) -- (t3); \draw[a] (c1) -- (t3);
\node[band] at (-1.6,-9.0) {conditioning-\\dependent score\\ (\S\ref{sec:ztheory}, \S\ref{app:ztheory})};
\node[r] (l7) at (0,-8.2) {Lemma~\ref{lem:zclip}\\ clipping, each $z$};
\node[r] (l8) at (0,-9.1) {Lemma~\ref{lem:zest}\\ estimation of $\theta(z)$};
\node[r] (l9) at (0,-10.0) {Lemma~\ref{lem:zgrowth}\\ growth rate, $z$};
\node[r] (p5) at (4.2,-8.2) {Proposition~\ref{prop:zvalid}\\ validity};
\node[r] (t4) at (4.2,-9.1) {Theorem~\ref{thm:drz}\\ double robustness};
\node[r] (p6) at (4.2,-10.0) {Proposition~\ref{prop:zrates}\\ rates of the inflation};
\node[r] (t5) at (8.4,-9.1) {Theorem~\ref{thm:zconsistency}\\ skeleton recovery};
\draw[a] (t4) -- (p6); \draw[a] (l8) -- (p6);
\draw[a] (p6) -- (t5); \draw[a] (l9.south east) to[out=-15,in=-100] (t5.south); \draw[a] (t4) -- (t5);
\draw[a] (t3) -- (t5);
\end{tikzpicture}}
\caption{How the results depend on one another. Thick frames: results stated in the main text; thin frames: results in this appendix. Solid arrow: the second result uses the first; dashed arrow: a refinement or a bound on a quantity of the second. The conditioning-dependent results (bottom) repeat the structure of those above them, and each uses its counterpart: Lemma~\ref{lem:zclip} uses Lemma~\ref{lem:clipdefect}, Theorem~\ref{thm:drz} uses Theorem~\ref{thm:dr}, Lemma~\ref{lem:zgrowth} uses Lemma~\ref{lem:growth} and Theorem~\ref{thm:zconsistency} uses Theorem~\ref{thm:consistency}.}\label{fig:workflow}
\end{figure}

Figure~\ref{fig:workflow} shows how the results depend on one another; results stated in the main text have a thick frame, and an arrow from one result to another means that the second uses the first.

\subsection{Standard tools}\label{app:tools}

The proofs below combine a few standard results. We collect them here, with short proofs or references, and say where each is used. Throughout, statements about the e-values hold conditionally on the training data, with $\E[\cdot\mid\mathrm{train}]$ in place of $\E$; all the results below hold conditionally on any $\sigma$-field in the same way.

\begin{tool}[Markov's inequality and the union bound]\label{tool:markov}
(a) If $E\ge0$ and $c>0$, then $\Pr(E\ge c)\le\E[E]/c$; in particular, if $\E[E]\le1$ the test that rejects when $E\ge1/\alpha$ has level $\alpha$. (b) For any events $A_1,\dots,A_m$, $\Pr(\bigcup_kA_k)\le\sum_k\Pr(A_k)$.
\end{tool}
\begin{proof}
(a) $\mathbf 1\{E\ge c\}\le E/c$ pointwise; take expectations. (b) $\mathbf 1\{\bigcup_kA_k\}\le\sum_k\mathbf 1\{A_k\}$ pointwise; take expectations.
\end{proof}
\noindent Used in \S\ref{sec:background}, for e-Bonferroni (Lemma~\ref{tool:multiple}), and in the proofs of Proposition~\ref{thm:robust} and Theorem~\ref{thm:consistency} (union bounds over tests and coefficients).

\begin{tool}[e-Bonferroni and e-BH for arbitrary nonnegative statistics]\label{tool:multiple}
Let $E_1,\dots,E_m\ge0$ be random variables with arbitrary dependence, and $\mathcal N\subseteq\{1,\dots,m\}$. Then
\[
\Pr\big(\exists k\in\mathcal N:\ E_k\ge m/\alpha\big)\le\frac\alpha m\sum_{k\in\mathcal N}\E[E_k],\qquad
\E\sum_{k\in\mathcal N}\frac{\mathbf 1\{k\text{ rejected by e-BH}\}}{\max(R,1)}\le\frac qm\sum_{k\in\mathcal N}\E[E_k],
\]
where $R$ is the number of rejections of e-BH at level $q$. If $\E[E_k]\le1$ for $k\in\mathcal N$, the right-hand sides are at most $\alpha|\mathcal N|/m$ and $q|\mathcal N|/m$.
\end{tool}
\begin{proof}
The first bound is Lemma~\ref{tool:markov}(a) for each $k$ with $c=m/\alpha$, summed by Lemma~\ref{tool:markov}(b). For the second, every $k$ rejected by e-BH has $E_k\ge m/(qR)$, so $\mathbf 1\{k\text{ rejected}\}/\max(R,1)\le qE_k/m$ for every $k$ (both sides are zero or the left side is $1/R\le qE_k/m$); sum over $k\in\mathcal N$ and take expectations.
\end{proof}
\noindent The lemma does not require the $E_k$ to be e-values: it bounds the error rates by their means. This is what allows Proposition~\ref{thm:robust} and Theorem~\ref{cor:dr} to bound the FDR and the FWER when the means exceed one.

\begin{tool}[Averages and minima of e-values]\label{tool:average}
(a) If $e^{(1)},\dots,e^{(L)}$ are e-values for the same hypothesis, so is $\sum_lw_le^{(l)}$ for any weights $w_l\ge0$ with $\sum_lw_l=1$, under any dependence among them. (b) If $\mathcal S$ is a random collection of sets that contains a fixed set $S_0$ with probability one, then $\min_{S\in\mathcal S}e_S\le e_{S_0}$, so $\E[\min_{S\in\mathcal S}e_S]\le\E[e_{S_0}]$.
\end{tool}
\begin{proof}
(a) Linearity of expectation. (b) The minimum over a set that contains $S_0$ is at most the value at $S_0$.
\end{proof}
\noindent Part (a) is used for the mixtures over $K$ and $\lambda$, for the average of the two orderings of a pair and for the average over sample splits in \S\ref{sec:sachs}; part (b) is the core of Proposition~\ref{prop:edge}.

\begin{tool}[Products of conditionally independent factors]\label{tool:product}
If, given a $\sigma$-field $\mathcal G$, the random variables $W_1,\dots,W_n\ge0$ are independent with $\E[W_t\mid\mathcal G]=\mu$, then $\E[\prod_tW_t\mid\mathcal G]=\mu^n$. Moreover $1+x\le e^x$ for all real $x$, so $(1+\lambda\beta)^n\le\exp(\lambda n|\beta|)$.
\end{tool}
\begin{proof}
The first claim is the product rule for the expectation of independent variables, applied given $\mathcal G$. The second follows from the convexity of $e^x$, whose tangent at zero is $1+x$.
\end{proof}
\noindent Used with $\mathcal G$ the training data and $W_t=1-\lambda+\lambda h(U_t,V_t)$, the factors of the e-value, which are independent given the training data because the test points are i.i.d.\ and the score is fitted on the training half (Proposition~\ref{prop:valid}, Theorem~\ref{thm:dr}, Theorem~\ref{cor:dr}).

\begin{tool}[Probability integral transform]\label{tool:pit}
(a) If $X$ has a continuous distribution function $F$, then $F(X)\sim U(0,1)$. (b) For any $F$, if $W\sim U(0,1)$ is independent of $X$, then $F(X^-)+W\{F(X)-F(X^-)\}\sim U(0,1)$. (c) If the conditional distribution function $F_{X\mid Z}(\cdot\mid z)$ is continuous for almost every $z$, then $U=F_{X\mid Z}(X\mid Z)$ is $U(0,1)$ and independent of $Z$; if moreover $X\indep Y\mid Z$, then $U$ is independent of $(Y,Z)$. The same holds for the randomised transform of (b).
\end{tool}
\begin{proof}
(a) and (b) are classical: for continuous $F$, $\Pr\{F(X)\le u\}=u$ for every $u\in[0,1]$, and the randomisation in (b) spreads each atom of $X$ uniformly over the jump of $F$. (c) Given $Z=z$, $X$ has distribution function $F_{X\mid Z}(\cdot\mid z)$, so by (a) $U$ is uniform given $Z=z$ for almost every $z$; its conditional law does not depend on $z$, so $U\indep Z$. Under $X\indep Y\mid Z$ the law of $X$ given $(Y,Z)=(y,z)$ is still $F_{X\mid Z}(\cdot\mid z)$, and the same argument gives $U\indep(Y,Z)$.
\end{proof}
\noindent This is Step~1 of the construction (\S\ref{sec:lancaster}), and it underlies Proposition~\ref{prop:valid} and Lemma~\ref{lem:world}.

\begin{tool}[Total variation and Kullback--Leibler divergence]\label{tool:tv}
Let $\TV(P,Q)=\sup_A|P(A)-Q(A)|=\frac12\int|p-q|$. (a) If $0\le f\le M$, then $|\E_Pf-\E_Qf|\le M\,\TV(P,Q)$. (b) (Pinsker's inequality) $\TV(P,Q)\le\sqrt{\KL(P\,\|\,Q)/2}$. (c) For product measures, $\TV(P^{\otimes n},Q^{\otimes n})\le n\,\TV(P,Q)$ and $\KL(P^{\otimes n}\,\|\,Q^{\otimes n})=n\,\KL(P\,\|\,Q)$.
\end{tool}
\begin{proof}
(a) Write $f=\int_0^M\mathbf 1\{f>s\}\,ds$, so $\E_Pf-\E_Qf=\int_0^M\{P(f>s)-Q(f>s)\}\,ds$, and each integrand is at most $\TV(P,Q)$ in absolute value. (b) See \citet[Lemma~2.5]{tsybakov2009}. (c) The first bound follows by changing one coordinate at a time and the triangle inequality; the second because the log-likelihood ratio of a product is the sum of the coordinate log-likelihood ratios.
\end{proof}
\noindent Used in Lemma~\ref{lem:tv} and Proposition~\ref{thm:robust}.

\begin{tool}[Hoeffding's inequality]\label{tool:hoeffding}
If $X_1,\dots,X_n$ are independent with values in $[a,b]$ and $\bar X$ is their mean, then $\Pr(|\bar X-\E\bar X|\ge t)\le2\exp\{-2nt^2/(b-a)^2\}$. Combined with the union bound, the maximum deviation over $T$ such averages is at most $(b-a)\sqrt{\log(2T/\delta)/(2n)}$ with probability at least $1-\delta$.
\end{tool}
\noindent See \citet{hoeffding1963}. Used for the estimated Lancaster coefficients and for the log-factors of the e-values, uniformly over the tests (Proposition~\ref{prop:rates}, Theorem~\ref{thm:consistency}, Lemma~\ref{lem:zest}).

\begin{tool}[Cauchy--Schwarz and Jensen in $L^2$]\label{tool:cs}
(a) $|\int fg|\le\|f\|_{L^2}\|g\|_{L^2}$, and $|\E[XY]|\le(\E X^2)^{1/2}(\E Y^2)^{1/2}$. (b) For a random function $a(\cdot,Z)$, $\|\E\,a(\cdot,Z)\|_{L^2}^2\le\E\|a(\cdot,Z)\|_{L^2}^2$.
\end{tool}
\begin{proof}
(a) is standard. (b) follows from Jensen's inequality $\{\E a(u,Z)\}^2\le\E\{a(u,Z)^2\}$ for each $u$, integrated over $u$.
\end{proof}
\noindent Used for the bounds on $\beta_1$ and $\beta_2$ in Theorems~\ref{thm:dr} and~\ref{thm:drz}.

\begin{tool}[Bounded convergence in probability]\label{tool:bounded}
If $0\le X_n\le C$ and $\Pr(X_n>c+\varepsilon)\to0$ for every $\varepsilon>0$, then $\limsup_n\E X_n\le c$.
\end{tool}
\begin{proof}
$\E X_n\le c+\varepsilon+C\Pr(X_n>c+\varepsilon)$; let $n\to\infty$, then $\varepsilon\to0$.
\end{proof}
\noindent Used to pass from bounds conditional on the training data to unconditional limits (Theorem~\ref{cor:dr}, Corollary~\ref{cor:rate}).

\begin{tool}[Weyl's inequality]\label{tool:weyl}
For symmetric matrices $A,B$, $|\lambda_{\min}(A)-\lambda_{\min}(B)|\le\|A-B\|_{\mathrm{op}}\le\|A-B\|_F$.
\end{tool}
\noindent See \citet[Theorem~4.3.1]{horn2013}. Used in Lemma~\ref{lem:zest} to keep the ridge design matrix of e-Lancaster-Z well conditioned.

\begin{tool}[Separating set from the Markov property]\label{tool:markovgraph}
If $P$ is Markov with respect to the DAG $G$ and $i,j$ are not adjacent, with $j$ not a descendant of $i$, then $X_i\indep X_j\mid X_{\pa(i)}$.
\end{tool}
\begin{proof}
Since $i$ and $j$ are not adjacent, $j\notin\pa(i)$, so $j$ is a non-descendant of $i$ outside $\pa(i)$. The Markov property gives $X_i\indep X_{\mathrm{nd}(i)}\mid X_{\pa(i)}$, where $\mathrm{nd}(i)$ is the set of non-descendants of $i$, and the decomposition property of conditional independence restricts it to $X_j$.
\end{proof}
\noindent By acyclicity one endpoint of a non-adjacent pair is a non-descendant of the other; used in Proposition~\ref{prop:edge}.

\begin{tool}[Shifted Legendre polynomials]\label{tool:legendre}
The shifted Legendre polynomials $\phi_j(u)=\sqrt{2j+1}\,P_j(2u-1)$, $j\ge0$, satisfy $\phi_0\equiv1$, $\int_0^1\phi_j\phi_k\,du=\mathbf 1\{j=k\}$, $|\phi_j|\le\sqrt{2j+1}$ and $|\phi_j(u)-\phi_j(u')|\le\sqrt{2j+1}\,j(j+1)\,|u-u'|$ on $[0,1]$. Consequently $\sum_{j=1}^K\phi_j(u)^2\le\sum_{j=1}^K(2j+1)=K(K+2)$, and by the Cauchy--Schwarz inequality $|\sum_{j,l\le K}\theta_{jl}\phi_j(u)\phi_l(v)|\le K(K+2)\|\theta\|_F$.
\end{tool}
\begin{proof}
Orthonormality and $|P_j|\le1$ on $[-1,1]$ are classical; the Lipschitz bound follows from $|P_j'|\le P_j'(1)=j(j+1)/2$ on $[-1,1]$ and the factor 2 of the change of variable.
\end{proof}
\noindent Used in Step~2 (\S\ref{sec:lancaster}), in Proposition~\ref{prop:rates} and in the proofs of consistency.

\begin{tool}[Sinkhorn scaling]\label{tool:sinkhorn}
A matrix with positive entries can be scaled by positive diagonal matrices to have all row and column means equal to one; the scaling is unique up to a constant factor, and alternately normalising rows and columns converges to it \citep{sinkhorn1967}.
\end{tool}
\noindent Used in Step~3 (\S\ref{sec:lancaster}) and in Lemma~\ref{lem:sinkhorn}.

\subsection{Robustness to estimated conditionals}\label{app:robust}

We use the set-up and notation of \S\ref{sec:robust}. The argument follows the robustness analysis of the conditional randomisation test by \citet{berrett2020crt}, adapted to e-values and to the graph.

\begin{lemma}[Exactness in the estimated world]\label{lem:world}
Under $\hat P^D$, $\E[e\mid\mathrm{train}]=1$.
\end{lemma}
\begin{proof}
Under $\hat P^D$, given $(Y_t,Z_t)$, $X_t\sim\hat P_{X\mid Z_t}$, so $U_t=\hat F_{X\mid Z}(X_t\mid Z_t)$ is uniform and independent of $(Y_t,Z_t)$. The proof of Proposition~\ref{prop:valid} applies verbatim.
\end{proof}

\begin{lemma}[Capping does not change e-BH or e-Bonferroni]\label{lem:cap}
Let $\tilde m=m/q$ for e-BH and $\tilde m=m/\alpha$ for e-Bonferroni. Replacing every e-value $e_k$ by $\bar e_k=\min(e_k,\tilde m)$ leaves the selected set unchanged.
\end{lemma}
\begin{proof}
The e-BH thresholds $m/(qk)$ are at most $m/q=\tilde m$. An e-value at or above $\tilde m$ clears every threshold before and after capping, and smaller e-values are unchanged, so $k^*$ in \eqref{eq:ebh} and the selected set are the same. For e-Bonferroni the threshold is $\tilde m$ itself.
\end{proof}

Proposition~\ref{thm:robust} below does not need Lemma~\ref{lem:tv}: its proof uses only the definition of $\tau$ and Lemmas~\ref{lem:world} and~\ref{lem:cap}. Lemma~\ref{lem:tv} translates $\tau$, a distance between the laws of the whole test sample, which cannot be computed, into distances between the true and estimated conditional laws of $X$ given $Z$ for one observation. It is what shows that only the conditional laws of the separating tests enter the bound, and how the bound grows with the size of the test half (Remark~\ref{rem:tvvacuous}).

\begin{lemma}[Distance between the two worlds]\label{lem:tv}
\[
\tau\le\min\Big\{1,\;n_1\,\E_Z\big[\TV(P_{X\mid Z},\hat P_{X\mid Z})\big],\;\sqrt{\tfrac{n_1}{2}\,\E_Z\big[\KL(P_{X\mid Z}\,\|\,\hat P_{X\mid Z})\big]}\Big\}.
\]
\end{lemma}
\begin{proof}
Write $p$ and $\hat p$ for the conditional densities of $P_{X\mid Z}$ and $\hat P_{X\mid Z}$ with respect to a common dominating measure, and $P_1=P_{YZ}\otimes P_{X\mid Z}$, $\hat P_1=P_{YZ}\otimes\hat P_{X\mid Z}$ for the laws of one test point in the two worlds. Since the estimate is computed from the training data only, the test points are i.i.d.\ given the training data in both worlds, so $P^D=P_1^{\otimes n_1}$ and $\hat P^D=\hat P_1^{\otimes n_1}$.

For one test point, the two densities share the factor $p(y,z)$, so
\[
\TV(P_1,\hat P_1)=\tfrac12\int\!\!\int p(y,z)\Big\{\int|p(x\mid z)-\hat p(x\mid z)|\,dx\Big\}\,dy\,dz=\E_Z\big[\TV(P_{X\mid Z},\hat P_{X\mid Z})\big],
\]
where the last step integrates out $y$, which the inner integral does not depend on.

Likewise, the factor $p(y,z)$ cancels in the likelihood ratio, $dP_1/d\hat P_1=p(X\mid Z)/\hat p(X\mid Z)$, so
\[
\KL(P_1\,\|\,\hat P_1)=\int\!\!\int p(y,z)\Big\{\int p(x\mid z)\log\frac{p(x\mid z)}{\hat p(x\mid z)}\,dx\Big\}\,dy\,dz=\E_Z\big[\KL(P_{X\mid Z}\,\|\,\hat P_{X\mid Z})\big].
\]

For $n_1$ points, total variation is subadditive on product measures: by the triangle inequality through the hybrid law $\hat P_1\otimes P_1^{\otimes(n_1-1)}$, and since $\TV(A\otimes C,B\otimes C)=\TV(A,B)$,
\[
\TV\big(P_1^{\otimes n_1},\hat P_1^{\otimes n_1}\big)\le\TV(P_1,\hat P_1)+\TV\big(P_1^{\otimes(n_1-1)},\hat P_1^{\otimes(n_1-1)}\big)\le\dots\le n_1\,\TV(P_1,\hat P_1).
\]
Kullback--Leibler divergence is additive on product measures, because the log-likelihood ratio of the sample is the sum of those of the points: $\KL(P^D\,\|\,\hat P^D)=n_1\,\KL(P_1\,\|\,\hat P_1)$.

Finally, Pinsker's inequality $\TV\le\sqrt{\KL/2}$ applied to $(P^D,\hat P^D)$ gives
\[
\tau\le\sqrt{\tfrac{n_1}{2}\,\E_Z\KL(P_{X\mid Z}\|\hat P_{X\mid Z})}\,;
\] the subadditivity gives $\tau\le n_1\E_Z\TV(P_{X\mid Z},\hat P_{X\mid Z})$; and $\tau\le1$ for any two laws. The minimum of the three bounds is the claim. The first bound is the sharper one when the per-point error is small, since it grows like $\sqrt{n_1}$ rather than $n_1$.
\end{proof}

\begin{proof}[Proof of Proposition~\ref{thm:robust}]
By Lemma~\ref{lem:cap} we may work with the capped edge e-values $\bar E_k=\min(E_k,\tilde m)$. For $k\in\mathcal N$, $\bar E_k\le\bar e_k:=\min(e_{ij\mid S_k},\tilde m)\in[0,\tilde m]$. For a function with values in $[0,\tilde m]$, the expectations under two laws differ by at most $\tilde m$ times their total-variation distance. With Lemma~\ref{lem:world}, $\E_P[\bar e_k]\le\E_{\hat P}[\bar e_k]+\tilde m\tau_k\le1+\tilde m\tau_k$. For the doubly normalised scores, in the world $P_{XZ}\otimes\hat P_{Y\mid Z}$ the transforms $V_t$ are uniform and independent of $(X_t,Z_t)$, so, as in the second part of Proposition~\ref{prop:valid}, the e-value has mean at most one there, and the same argument gives $\E_P[\bar e_k]\le1+\tilde m\min(\tau_k,\tau_k^Y)$. Averages over $K$ have these means in each world, so the argument applies to them directly.

For e-BH, the one-line proof of \S\ref{sec:ebh} gives $\mathrm{FDR}\le\frac qm\sum_{k\in\mathcal N}\E[\bar E_k]$, because it only uses that each rejected $k$ has $\bar E_k\ge m/(qR)$, which holds after capping. Hence $\mathrm{FDR}\le\frac qm\sum_{k\in\mathcal N}(1+\tilde m\tau_k)=q|\mathcal N|/m+\sum_k\tau_k$, since $q\tilde m/m=1$. For e-Bonferroni, $\Pr(\bar E_k\ge\tilde m)\le\E[\bar E_k]/\tilde m\le\alpha/m+\tau_k$, and the union bound over $\mathcal N$ concludes.
\end{proof}

\begin{proposition}[Score-aware robustness]\label{prop:scoreaware}
Fix a CI test $(i,j,S)$ under $H_0$, a score $g\ge0$ fitted on the training data with $G(v)=\int_0^1g(u,v)\,du\in(0,\infty)$, and the renormalised score $h(u,v)=g(u,v)/G(v)$, so that the e-value \eqref{eq:condren} is $e=\prod_{t\le n_1}\{1-\lambda+\lambda h(U_t,V_t)\}$, with $U_t=\hat F_{X\mid Z}(X_t\mid Z_t)$ and $\hat F_{X\mid Z}$ continuous. If $h$ is bounded, then, conditionally on the training data,
\[
\E[e]=(1+\lambda\beta)^{n_1},\qquad |\beta|\le2\,\|h-1\|_\infty\,\E_Z\big[\TV(P_{X\mid Z},\hat P_{X\mid Z})\big].
\]
Consequently, under the search condition of Proposition~\ref{prop:edge} and conditionally on the training data, with $\beta_k$ the quantity above for the separating test of the non-adjacent pair $k$,
\[
\mathrm{FDR}(\text{e-BH})\le q\,\frac{|\mathcal N|}{m}\max_{k\in\mathcal N}(1+\lambda|\beta_k|)^{n_1},\qquad \mathrm{FWER}(\text{e-Bonferroni})\le\alpha\,\frac{|\mathcal N|}{m}\max_{k\in\mathcal N}(1+\lambda|\beta_k|)^{n_1}.
\]
If $h$ is doubly normalised, with row means within $\mathrm{tol}$ of one, and $\hat F_{Y\mid Z}$ is continuous, then also $|\beta|\le\mathrm{tol}+2\|h-1\|_\infty\E_Z[\TV(P_{Y\mid Z},\hat P_{Y\mid Z})]$, so the smaller of the two bounds may be used; for averages over $K$, the largest of the bounds of the components applies.
\end{proposition}
\begin{proof}[Proof of Proposition~\ref{prop:scoreaware}]
Given the training data, the test points are i.i.d., so $\E[e]=\{1+\lambda(\E[h(U,V)]-1)\}^{n_1}$ and $\beta=\E[h(U,V)]-1$. Under $H_0$, $U$ is a function of $(X,Z)$ and $V$ of $(Y,Z)$, so $U\indep V\mid Z$; write $\mu_z$ and $\nu_z$ for the conditional laws of $U$ and $V$ given $Z=z$, and $\mathrm{Leb}$ for the uniform law on $[0,1]$. No density is needed. Since $\int_0^1h(u,v)\,du=1$ for every $v$, $\int\!\!\int h(u,v)\,\mathrm{Leb}(du)\,\nu_Z(dv)=1$, and since the signed measure $\mu_Z-\mathrm{Leb}$ has total mass zero,
\[
\beta=\E_Z\int\Big\{\int\{h(u,v)-1\}\,(\mu_Z-\mathrm{Leb})(du)\Big\}\,\nu_Z(dv) .
\]
The inner integral of a function bounded by $\|h-1\|_\infty$ against a signed measure of total variation norm $2\,\TV(\mu_Z,\mathrm{Leb})$ is at most $2\|h-1\|_\infty\TV(\mu_Z,\mathrm{Leb})$. Finally, $\mu_z$ is the image of $P_{X\mid Z=z}$ under $x\mapsto\hat F_{X\mid Z}(x\mid z)$, and $\mathrm{Leb}$ is the image of $\hat P_{X\mid Z=z}$ under the same map, because $\hat F_{X\mid Z}(\cdot\mid z)$ is continuous; a measurable map does not increase total variation, so $\TV(\mu_z,\mathrm{Leb})\le\TV(P_{X\mid Z=z},\hat P_{X\mid Z=z})$. For a doubly normalised $h$ with row defect $\omega(u)=\int_0^1h(u,v)\,dv-1$, exchanging the roles gives $\beta=\E_Z\int\omega\,d\mu_Z+\E_Z\int\{\int(h-1)\,d(\nu_Z-\mathrm{Leb})\}\,d\mu_Z$, and the same argument gives the second bound. For the error rates, the edge e-value of a non-adjacent pair is at most the e-value of its separating test, so the one-line e-BH argument of \S\ref{sec:ebh} gives $\mathrm{FDR}\le\frac qm\sum_{k\in\mathcal N}\E[e_{ij\mid S_k}]$, and Markov's inequality with the union bound gives the FWER statement.
\end{proof}

\begin{remark}[The total-variation bound is worst-case and vacuous at realistic sample sizes]\label{rem:tvvacuous}
The worst-case bound of Proposition~\ref{thm:robust} holds for every score, and this is also its weakness: it charges the full distance between the true and the estimated conditional laws, as if the e-value could exploit every difference between them, and it adds these distances over all non-edges. Numerically it is uninformative. With $n=1000$ split evenly ($n_0=n_1=500$), $|S|=3$ and our quadratic Gaussian model ($\mathrm{dim}\approx11$ parameters), a \emph{correctly specified} model estimated at the parametric rate has $\E_Z\KL\approx\mathrm{dim}/(2n_0)=0.011$, so Lemma~\ref{lem:tv} gives $\sqrt{n_1\cdot0.011/2}\approx1.7$, that is, only $\tau\le1$, already for a single test; summed over the 50 or so non-edges of a twelve-node graph, the bound on the FDR exceeds one many times over. With a misspecified model $\E_Z\KL$ does not vanish and the bound worsens as $n_1$ grows. It becomes informative only when the test half is a vanishing fraction of the data. In our robustness check (\S\ref{sec:robustcheck}) the bound ranges from 4.6 to 28.1 while no false edge is selected. What the theorem does establish is structural: only the separating tests enter the error term. The quantitative guarantee we rely on is the doubly robust identity of Theorem~\ref{thm:dr}, which is of second order in the calibration errors and stays small at realistic sample sizes when the conditional models are consistent. Proposition~\ref{prop:scoreaware} uses the shape of the score: the worst-case cap is replaced by $\|h-1\|_\infty$, which measures how hard the e-value bets and is small under the null, where the score is fitted to noise; the inflation multiplies $q$ instead of being added; and it involves a maximum over the non-edges instead of a sum. It is still of first order in the calibration error, and in the example above its exponent $2\lambda n_1\|h-1\|_\infty\E_Z\TV$ is about 5, so that it remains loose at $n=1000$, although it does not grow with $n$ when $n_1/n_0$ is fixed. For centred scores without clipping, Theorem~\ref{thm:dr} gives $|\beta|\le\|h-1\|_{L^2}\delta_U\delta_V$, a product of three quantities of order $n_0^{-1/2}$, and the bound becomes informative. In the same example, with $\delta_U\approx\delta_V\approx0.15$ (from $\chi^2\approx2\,\KL\approx0.022$) and $\|h-1\|_{L^2}=\|\hat\theta\|_F\approx K/\sqrt{n_0}$, the exponent $\lambda n_1|\beta|$ is about 0.25 for $K=1$ and 1.0 for $K=4$, so that $\mathrm{FDR}\le1.3\,q$ and $\mathrm{FDR}\le2.7\,q$ respectively. These are order-of-magnitude calculations rather than exact constants:
\begin{center}\footnotesize
\resizebox{\linewidth}{!}{\begin{tabular}{lll}\toprule
bound & per test & FDR bound, $q=0.1$\\\midrule
Proposition~\ref{thm:robust} (worst case) & $\tau\le1$ only & $>1$, vacuous since FDR $\le1$ (sum over $\approx50$ non-edges)\\
Proposition~\ref{prop:scoreaware} (first order) & exponent $\approx5$ & $\approx150\,q$\\
Theorem~\ref{thm:dr}, $K=1$, no clipping & exponent $\approx0.25$ & $\approx1.3\,q$\\
Theorem~\ref{thm:dr}, $K=4$, no clipping & exponent $\approx1.0$ & $\approx2.7\,q$\\
\bottomrule\end{tabular}}
\end{center}

\end{remark}

\begin{remark}
\begin{itemize}
\item \emph{The error term involves only the separating tests.} The only conditionals that matter are those used by the separating tests: for a separating set $\pa(i)$, the laws of $X_i$ and of $X_j$ given $X_{\pa(i)}$, the first of which is the causal mechanism of $X_i$. Conditionals used in the many other tests do not enter the bound.
\item \emph{The price of estimation grows with the test size.} If the conditionals are estimated at a parametric rate, $\E_Z\KL\approx\mathrm{dim}_k/(2n_0)$ with $n_0$ training points and $\mathrm{dim}_k$ parameters, so $\tau_k\lesssim\sqrt{n_1\mathrm{dim}_k/(4n_0)}$. The bound is small only if $n_1\ll n_0$, or if the conditionals are learned from additional (for example, unlabelled or historical) data. This is the same phenomenon as in model-X robustness for p-values \citep{berrett2020crt,niu2024reconciling}. It reflects that an e-value multiplies $n_1$ factors, each with a small bias.
\item \emph{Misspecification is not forgiven.} If the conditional model is misspecified, for example Gaussian residuals for a skewed mechanism, $\E_Z\KL$ does not vanish and the bound becomes vacuous as $n_1$ grows. Flexible conditional-density estimators are then needed; neural conditional estimators such as NCP \citep{kostic2024ncp} are natural candidates.
\item \emph{A design consequence.} The split between training and test data trades power (more test points, larger e-values) against robustness (more training points, smaller $\tau_k$). When conditionals are hard to estimate, a smaller test fraction should be used.
\end{itemize}
\end{remark}

\begin{corollary}[Consistency of the guarantee]\label{cor:rate}
If the training size grows faster than the test size, $n_1/n_0\to0$, and the conditional laws of the separating tests are estimated by correctly specified parametric models at the parametric rate, so that $\E_Z\KL(P_{X\mid Z}\,\|\,\hat P_{X\mid Z})=O_P(1/n_0)$ for each of them, then $\sum_{k\in\mathcal N}\tau_k\to0$ in probability for a fixed graph. Hence $\limsup\mathrm{FDR}\le q$ and $\limsup\mathrm{FWER}\le\alpha$.
\end{corollary}
\begin{proof}
By Lemma~\ref{lem:tv}, $\tau_k\le\{n_1O_P(1/n_0)/2\}^{1/2}\to0$ in probability for each of the finitely many $k$. By Proposition~\ref{thm:robust} the FDR given the training data is at most $\min\{1,q|\mathcal N|/m+\sum_k\tau_k\}$, which is bounded and converges in probability to a limit at most $q|\mathcal N|/m\le q$; dominated convergence gives the bound for the FDR, and likewise for the FWER. Under misspecification $\E_Z\KL$ tends to a positive constant and the bound is vacuous.
\end{proof}

\begin{proof}[Proof of Theorem~\ref{thm:dr}]
Condition on the training data throughout, so that $h$, $\hat F_{X\mid Z}$ and $\hat F_{Y\mid Z}$ are fixed functions, and recall that $\int_0^1h(u,v)\,du=1$ for every $v$, and $\int_0^1a(u,z)\,du=\int_0^1b(v,z)\,dv=0$ for every $z$, since $1+a(\cdot,z)$ and $1+b(\cdot,z)$ are densities on $[0,1]$.

$U$ is a function of $(X,Z)$ and $V$ of $(Y,Z)$, so $H_0$ implies $U\indep V\mid Z$, and the conditional density of $(U,V)$ given $Z$ is $\{1+a(u,Z)\}\{1+b(v,Z)\}$. Hence
\[
\E[h(U,V)\mid Z]=\int_0^1\!\!\int_0^1h(u,v)\{1+a(u,Z)\}\{1+b(v,Z)\}\,du\,dv=T_0+T_a+T_b+T_{ab},
\]
where the four terms correspond to $1$, $a$, $b$ and $ab$ in the expansion of the product.

Integrating first in $u$ and using the normalisation of $h$,
\[
T_0=\int_0^1\Big(\int_0^1h(u,v)\,du\Big)dv=1,\]
\[T_b=\int_0^1b(v,Z)\Big(\int_0^1h(u,v)\,du\Big)dv=\int_0^1b(v,Z)\,dv=0 .
\]
Integrating first in $v$, and subtracting $\int_0^1a(u,Z)\,du=0$,
\[
T_a=\int_0^1a(u,Z)\,\bar h(u)\,du=\int_0^1\{\bar h(u)-1\}\,a(u,Z)\,du .
\]
Writing $h=(h-1)+1$ and using $\int\!\!\int a(u,Z)b(v,Z)\,du\,dv=\int_0^1a(u,Z)\,du\int_0^1b(v,Z)\,dv=0$,
\[
T_{ab}=\int_0^1\!\!\int_0^1\{h(u,v)-1\}\,a(u,Z)\,b(v,Z)\,du\,dv .
\]

Since $\bar h$ does not depend on $Z$, $\E[T_a]=\int_0^1\{\bar h(u)-1\}\,\bar a(u)\,du=\beta_1$, and $\E[T_{ab}]=\beta_2$ by definition. Hence $\E[h(U,V)]=1+\beta_1+\beta_2=1+\beta$, and each factor has mean $\E[e_t\mid\mathrm{train}]=1-\lambda+\lambda(1+\beta)=1+\lambda\beta$.

The test points are i.i.d.\ and independent of the training data, so the factors are independent given the training data and $\E[e\mid\mathrm{train}]=\prod_{t\le n_1}\E[e_t\mid\mathrm{train}]=(1+\lambda\beta)^{n_1}$.

If $\int_0^1\bar h=1$, then $\int_0^1(\bar h-1)=0$, so $\beta_1=\int_0^1(\bar h-1)(1+\bar a)$, and $1+\bar a$ is a probability density, whence $|\beta_1|\le\|\bar h-1\|_\infty$. By the Cauchy--Schwarz inequality in $L^2[0,1]$, $|\beta_1|\le\|\bar h-1\|_{L^2}\|\bar a\|_{L^2}=\kappa_h\|\bar a\|_{L^2}$, and $\|\bar a\|_{L^2}^2=\int_0^1\{\E a(u,Z)\}^2du\le\E\int_0^1a(u,Z)^2du=\delta_U^2$ by Jensen's inequality. For $\beta_2$, fix $Z$: the function $(u,v)\mapsto a(u,Z)b(v,Z)$ has $L^2([0,1]^2)$ norm $\|a(\cdot,Z)\|_{L^2}\|b(\cdot,Z)\|_{L^2}$, so Cauchy--Schwarz in $L^2([0,1]^2)$ gives $|T_{ab}|\le\|h-1\|_{L^2}\|a(\cdot,Z)\|_{L^2}\|b(\cdot,Z)\|_{L^2}$; taking expectations and applying Cauchy--Schwarz again, $|\beta_2|\le\|h-1\|_{L^2}\,(\E\|a(\cdot,Z)\|_{L^2}^2)^{1/2}(\E\|b(\cdot,Z)\|_{L^2}^2)^{1/2}=\|h-1\|_{L^2}\,\delta_U\delta_V$.

If $U\mid Z$ is uniform, $a\equiv0$, so $\bar a\equiv0$ and $T_{ab}\equiv0$, and $\beta=0$ whatever the score. If $V\mid Z$ is uniform, $b\equiv0$ and $\beta_2=0$, so $\beta=\beta_1$, which vanishes when $\bar h\equiv1$. Boundedness of $h$ makes all the integrals finite and justifies the exchanges of integrals and expectations.
\end{proof}

The first term is of first order in the calibration error of $U$, but it is multiplied by the normalisation defect of the score. For the Sinkhorn output of Step~3 before the final division, $\bar h-1=\omega$ is the row defect, with $|\omega|\le\mathrm{tol}$ and $\int_0^1\omega=\int\!\!\int H_K-1=0$ because the column means are exactly one; hence $|\beta_1|\le\mathrm{tol}$ whatever the calibration error of $U$ (Remark~\ref{rem:numexact}). The bias is therefore of second order up to the tolerance, and after the final division the e-value has mean at most one if either transform is calibrated. For a score normalised in $u$ only, as in the earlier version of the method, the defect is caused by clipping:

\begin{lemma}[Clipping defect of centred scores]\label{lem:clipdefect}
Let $g=(1+\hat r)_+$ with $\hat r$ bounded and $\int_0^1\hat r(u,v)\,du=\int_0^1\hat r(u,v)\,dv=0$ for all $u,v$, as for the Lancaster score and the centred NCP score. Let $\varpi=(1+\hat r)_-$ be the clipped mass. Then
\[
\kappa_h\le\|h-1-\hat r\|_{L^2}\le(2+\|\hat r\|_\infty)\,\|\varpi\|_{L^2},\qquad \|h-1\|_{L^2}\le\|\hat r\|_{L^2}+(2+\|\hat r\|_\infty)\,\|\varpi\|_{L^2}.
\]
In particular, if $1+\hat r\ge0$ on $[0,1]^2$ (clipping inactive), then $h=1+\hat r$, $\kappa_h=0$ and $|\beta|\le\|\hat r\|_{L^2}\delta_U\delta_V$; for the Lancaster score $\|\hat r\|_{L^2}=\|\hat\theta\|_F$.
\end{lemma}
\begin{proof}
Write $g=1+\hat r+\varpi$ and $\nu(v)=\int_0^1\varpi(u,v)du$. Since $\int\hat r\,du=0$, $G=1+\nu$ and $h-1-\hat r=\{\varpi-\nu(1+\hat r)\}/(1+\nu)$, so $\|h-1-\hat r\|_{L^2}\le\|\varpi\|_{L^2}+(1+\|\hat r\|_\infty)\|\nu\|_{L^2}\le(2+\|\hat r\|_\infty)\|\varpi\|_{L^2}$, using $\|\nu\|_{L^2}\le\|\varpi\|_{L^2}$ (Jensen). Since $\int\hat r\,dv=0$, $\bar h-1=\int_0^1(h-1-\hat r)\,dv$, and Jensen's inequality gives the bound on $\kappa_h$. The bound on $\|h-1\|_{L^2}$ is the triangle inequality. For the Lancaster score the $\phi_j\otimes\phi_k$ are orthonormal.
\end{proof}

\begin{proof}[Proof of Theorem~\ref{cor:dr}]
Condition on the training data. For every non-adjacent pair $k\in\mathcal N$ let $S_k$ be the parent set of its later endpoint, which the search condition guarantees to be tested unless the pair is removed; then $E_k\le e_{k}:=e_{ij\mid S_k}$ almost surely, as in the proof of Proposition~\ref{prop:edge}, and by Theorem~\ref{thm:dr}
\[
\E[e_k\mid\mathrm{train}]=(1+\lambda\beta_k)^{n_1}\le(1+\lambda|\beta_k|)^{n_1}.
\]

For the FDR, let $R$ be the number of edges selected by e-BH. Every selected pair has $E_k\ge m/(qR)$, so $\mathbf 1\{k\text{ selected}\}/\max(R,1)\le q\,E_k/m$ for every $k$. Summing over the non-edges and taking expectations,
\[
\begin{aligned}
\mathrm{FDR}&=\E\Big[\sum_{k\in\mathcal N}\frac{\mathbf 1\{k\text{ selected}\}}{\max(R,1)}\,\Big|\,\mathrm{train}\Big]\le\frac qm\sum_{k\in\mathcal N}\E[E_k\mid\mathrm{train}]\\
&\le\frac qm\sum_{k\in\mathcal N}\E[e_k\mid\mathrm{train}]\le q\,\frac{|\mathcal N|}{m}\max_{k\in\mathcal N}(1+\lambda|\beta_k|)^{n_1}.
\end{aligned}
\]
This argument uses only the means of the $E_k$, so it holds whatever their dependence.

For the FWER, by the union bound and Markov's inequality,
\[
\Pr\big(\exists k\in\mathcal N:E_k\ge m/\alpha\mid\mathrm{train}\big)\le\sum_{k\in\mathcal N}\frac\alpha m\,\E[E_k\mid\mathrm{train}]\le\alpha\,\frac{|\mathcal N|}{m}\max_{k\in\mathcal N}(1+\lambda|\beta_k|)^{n_1}.
\]

Since $1+x\le e^x$, $(1+\lambda|\beta_k|)^{n_1}\le\exp(\lambda n_1|\beta_k|)$, and Theorem~\ref{thm:dr} gives $|\beta_k|\le|\beta_{1,k}|+|\beta_{2,k}|\le\kappa_k\delta_{U,k}+\|h_k-1\|_{L^2}\delta_{U,k}\delta_{V,k}$. For the doubly normalised scores $|\beta_{1,k}|\le\mathrm{tol}$ (Remark~\ref{rem:numexact}), which replaces $\kappa_k\delta_{U,k}$.

If $e_k$ is an average of e-values $e_k^{(1)},\dots,e_k^{(J)}$ over $K$ or $\lambda$, its mean is the average of their means, hence at most the largest; the bounds hold with the maximum over the components.

Finally, the FDR and the FWER are at most one, so, writing $D$ for the right-hand side of either bound, the unconditional error rate is at most $\E[\min(1,D)]$. If the exponent $\lambda n_1\max_k\{\cdots\}$ tends to zero in probability, $\min(1,D)$ converges in probability to at most $q$ (or $\alpha$) and is bounded, so bounded convergence gives $\limsup\mathrm{FDR}\le q$ and $\limsup\mathrm{FWER}\le\alpha$. The same argument applies to the bounds $e^{\Delta_n}$ of Propositions~\ref{prop:rates} and~\ref{prop:zrates}.
\end{proof}

The next result makes the rates uniform over the separating tests of a graph. We state it for the doubly normalised Lancaster score $H_K$ of Step~3 with a fixed truncation $K$ and any number of cells $B$. We write $T_n\ge2$ for the number of triples $(i,j,S)$ in a candidate family fixed before seeing the test data, for instance all sets with $|S|\le d$ in the exhaustive search (for an adaptive search, the union bounds below run over the candidate family, not over the tests actually visited), and we compare the fitted transforms with fixed (non-random) limits $\bar F_{a\mid S}$, which may or may not be the true conditional distribution functions, through the calibration distance $\varepsilon_n$ of \S\ref{sec:consistency}, an average over the data rather than a supremum over $z$. For a separating test $k$, $(\bar U_k,\bar V_k)$ denotes the pair of limit transforms and $\bar\theta_k$ its Lancaster coefficients, $\bar\theta_{k,jl}=\E[\phi_j(\bar U_k)\phi_l(\bar V_k)]$. Under the null hypothesis $\bar U_k$ and $\bar V_k$ are conditionally independent given $Z$, so $\bar\theta_{k,jl}=\E[\mu^U_j(Z)\mu^V_l(Z)]$ with $\mu^U_j(z)=\E[\phi_j(\bar U_k)\mid Z=z]$ and $\mu^V_l(z)=\E[\phi_l(\bar V_k)\mid Z=z]$, a product of calibration errors of the limits; $\bar\theta_k=0$ as soon as one of the two limits is the true conditional distribution function, since then $\mu^U\equiv0$ or $\mu^V\equiv0$. The cell scores are compared with constant or smooth matrices through the following lemma, whose part~(a) has constant $16$ (numerically the ratio $\|H-1\|_\infty/\|M-1\|_\infty$ is much smaller).

\begin{lemma}[Stability of Sinkhorn scaling]\label{lem:sinkhorn}
Let $\mathsf F$ be a $B\times B$ matrix with unit row and column means and entries in $[1/\mathsf R,\mathsf R]$, $\mathsf R\ge1$. Let $N_{ab}=d_a\mathsf F_{ab}(1+\Delta_{ab})d'_b$ with $d,d'>0$ and $|\Delta_{ab}|\le\rho<1$, and let $H_{ab}=x_aN_{ab}y_b$, with $x,y>0$, have unit column means and row means in $[1-t,1+t]$, $t<1$; for instance, $H$ is the limit ($t=0$), or the output on exit, of the Sinkhorn scaling of $N$. Let $\rho'=(\rho+t)/(1-t)$.
\begin{enumerate}
\item[(a)] If $\mathsf F\equiv1$ and $\rho'<1$, then $\max_{a,b}|H_{ab}-1|\le4\rho'/(1-\rho')^2$, which is at most $16\rho'$ when $\rho'\le\frac12$.
\item[(b)] If $\rho'\le1/(4\mathsf R)$, then $\max_{a,b}|H_{ab}/\mathsf F_{ab}-1|\le8\mathsf R\rho'$.
\end{enumerate}
\end{lemma}
\begin{proof}[Proof of Lemma~\ref{lem:sinkhorn}]
Absorb $d$ and $d'$ into $x$ and $y$, so that $H_{ab}=x_a\mathsf F_{ab}(1+\Delta_{ab})y_b$, and let $\varsigma=(1+\rho')/(1-\rho')$. With $\mathsf w_{ab}=\mathsf F_{ab}/B$ and $s_a\in[1-t,1+t]$ the row means of $H$, the column and row equations read
\[
\frac1{y_b}=\sum_a\mathsf w_{ab}(1+\Delta_{ab})\,x_a,\qquad\frac1{x_a}=\sum_b\mathsf w_{ab}\,s_a^{-1}(1+\Delta_{ab})\,y_b ,
\]
where $(\mathsf w_{ab})_a$ and $(\mathsf w_{ab})_b$ are probability vectors, because $\mathsf F$ has unit means, and the factors $1+\Delta_{ab}$ and $s_a^{-1}(1+\Delta_{ab})$ lie in $[1-\rho',1+\rho']$, since $(1-\rho)/(1+t)\ge(1-\rho-t)/(1-t)=1-\rho'$ and $(1+\rho)/(1-t)\le1+\rho'$. Write $x_\pm$, $y_\pm$ for the largest and smallest coordinates, $\bar y$ for the mean of $y$, and $o_x=\log(x_+/x_-)$, $o_y=\log(y_+/y_-)$. Since $\mathsf w_{ab}\ge1/(\mathsf RB)$, $(\mathsf w_{ab})_b=\mathsf R^{-1}(1/B,\dots,1/B)+(1-\mathsf R^{-1})p_a$ for a probability vector $p_a$, so $\sum_b\mathsf w_{ab}y_b$ lies between $\bar y/\mathsf R+(1-\mathsf R^{-1})y_-$ and $\bar y/\mathsf R+(1-\mathsf R^{-1})y_+$. The ratio of these two values decreases in $\bar y\ge y_-$, so the row equations give $e^{o_x}\le \varsigma\{\mathsf R^{-1}+(1-\mathsf R^{-1})e^{o_y}\}$, and the column equations give the same bound with $x$ and $y$ exchanged. With $\Xi_x=e^{o_x}-1$, $\Xi_y=e^{o_y}-1$ and $\varkappa=\varsigma(1-\mathsf R^{-1})$, this is $\Xi_x\le \varsigma-1+\varkappa \Xi_y$ and $\Xi_y\le \varsigma-1+\varkappa \Xi_x$, so $\Xi_x\le(\varsigma-1)/(1-\varkappa)$ when $\varkappa<1$. The column equations also give $1/y_b\in[(1-\rho')x_-,(1+\rho')x_+]$, hence $H_{ab}/\mathsf F_{ab}=x_ay_b(1+\Delta_{ab})\in[1/\{\varsigma(1+\Xi_x)\},\varsigma(1+\Xi_x)]$ and
\[
|H_{ab}/\mathsf F_{ab}-1|\le \varsigma(1+\Xi_x)-1\le(\varsigma-1)\Big(1+\frac \varsigma{1-\varkappa}\Big),
\]
where the first inequality uses $1-1/w\le w-1$ for $w=\varsigma(1+\Xi_x)\ge1$.
(a) Here $\mathsf R=1$ and $\varkappa=0$, and the bound is $\varsigma^2-1=4\rho'/(1-\rho')^2$. (b) If $\rho'\le1/(4\mathsf R)$, then $\varsigma-1=2\rho'/(1-\rho')\le8\rho'/3$, $\varsigma\le(4\mathsf R+1)/(4\mathsf R-1)$ and $1-\varkappa\ge(2\mathsf R+1)/\{\mathsf R(4\mathsf R-1)\}$, so $\varsigma/(1-\varkappa)\le \mathsf R(4\mathsf R+1)/(2\mathsf R+1)\le2\mathsf R$, and the bound is at most $\frac83\rho'(1+2\mathsf R)\le8\mathsf R\rho'$.
\end{proof}

\begin{proposition}[Uniform control of the inflation]\label{prop:rates}
Let the separating tests use the doubly normalised Lancaster scores $H_k$ of Step~3, with tolerance $\mathrm{tol}\le\frac16$, let $\varepsilon_n$ be the calibration distance defined in Section~\ref{sec:robust},
\[
\eta_n=\max_{k\in\mathcal N}\|\bar\theta_k\|_F+\sqrt{\log T_n/n_0}+\varepsilon_n,\qquad \Delta_n:=\lambda\,n_1\max_{k\in\mathcal N}\big\{\mathrm{tol}+\|H_k-1\|_{L^2}\delta_{U,k}\delta_{V,k}\big\}.
\]
Conditionally on the training data, $\mathrm{FDR}(\text{e-BH})\le q\,\frac{|\mathcal N|}m\,e^{\Delta_n}$ and $\mathrm{FWER}(\text{e-Bonferroni})\le\alpha\,\frac{|\mathcal N|}m\,e^{\Delta_n}$. If $\eta_n\to0$ in probability, then with probability tending to one the floor and the clipping are inactive in every separating test and
\[
\Delta_n\le\lambda n_1\mathrm{tol}+16\,\lambda n_1\,\frac{K(K+2)\max_k\|\hat\theta_k\|_F+\mathrm{tol}}{1-\mathrm{tol}}\,\max_{k\in\mathcal N}\delta_{U,k}\delta_{V,k},\qquad \max_{k\in\mathcal N}\|\hat\theta_k\|_F=O_P(\eta_n),
\]
so that $\Delta_n=\lambda n_1\mathrm{tol}+O_P\{\lambda n_1(\eta_n+\mathrm{tol})\max_k\delta_{U,k}\delta_{V,k}\}$. If the conditionals are estimated at the parametric rate, uniformly up to logarithmic factors ($\varepsilon_n$ and $\delta$ of order $\sqrt{\log T_n/n_0}$, and $\bar\theta_k=0$, that is, one limit of each separating test is the true conditional distribution function), and $n_1\mathrm{tol}\to0$, then $\Delta_n=O_P\{n_1(\log T_n/n_0)^{3/2}\}+o(1)$, which tends to zero for a balanced split whenever $\log T_n=o(n^{1/3})$. For e-values averaged over $K$ (and over $\lambda$), $\Delta_n$ is the largest exponent over the averaged components.
\end{proposition}
\noindent If the conditional densities of Theorem~\ref{thm:dr} do not exist, as for the step-function normal scores, $\delta_{U,k}$ and $\delta_{V,k}$ are replaced by their cell versions of Remark~\ref{rem:cells}, which are always finite. ``Inactive with probability tending to one'' is an asymptotic statement: in the fits of \S\ref{sec:robustcheck}, with $K=4$ the floor is active in almost every fit at $n_0=100$ and in 5--25\% of the fits at $n_0=1000$; the error bounds in terms of $\Delta_n$ hold regardless.
\begin{proof}
Since $|\phi_j|\le\sqrt{2K+1}$ and $\phi_j$ is Lipschitz with constant $\sqrt{2j+1}\,j(j+1)$, each product $\phi_j(u)\phi_l(v)$ is bounded by $2K+1$ and satisfies $|\phi_j(u)\phi_l(v)-\phi_j(u')\phi_l(v')|\le(2K+1)K(K+1)(|u-u'|+|v-v'|)$. Write $\tilde\theta_k=n_0^{-1}\sum_{t\in\mathrm{train}}\phi(\bar U_{k,t})\phi(\bar V_{k,t})^\top$ for the coefficients computed from the limit transforms, so that $\|\hat\theta_k-\bar\theta_k\|_F\le\|\hat\theta_k-\tilde\theta_k\|_F+\|\tilde\theta_k-\bar\theta_k\|_F$. The first term is at most $L_K\varepsilon_n$, deterministically, with $L_K=2K(2K+1)K(K+1)$, because $\varepsilon_n$ bounds the average transform error over the training points: $(2K+1)K(K+1)$ is the Lipschitz constant of one product for $|u-u'|+|v-v'|$, the factor $2$ bounds the average of $|\hat U_t-\bar U_t|+|\hat V_t-\bar V_t|$ by $2\varepsilon_n$, one $\varepsilon_n$ per marginal, and the factor $K$ comes from the Frobenius norm over $K^2$ entries. The entries of $\tilde\theta_k$ are averages of $n_0$ independent bounded terms with mean $\bar\theta_k$, so by Hoeffding's inequality and a union bound over the $K^2$ entries and the $T_n$ tests, $\max_k\|\hat\theta_k-\bar\theta_k\|_F\le L_K\varepsilon_n+K(2K+1)\{2\log(2K^2T_n/\zeta)/n_0\}^{1/2}$ with probability at least $1-\zeta$. Thus $\max_k\|\hat\theta_k\|_F=O_P(\eta_n)$, and the event $\max_kK(K+2)\|\hat\theta_k\|_F\le\frac14$ has probability tending to one. On that event, since $\|\hat r_k\|_\infty\le K(K+2)\|\hat\theta_k\|_F$, the clipped score is at least $\frac34$, above the floor, so the cell matrix is $M_{ab}=1+\hat r_k(\xi_a,\xi_b)$ with $|M_{ab}-1|\le\rho=K(K+2)\|\hat\theta_k\|_F$, and Lemma~\ref{lem:sinkhorn}(a), with $t=\mathrm{tol}$ and $\rho'=(\rho+\mathrm{tol})/(1-\mathrm{tol})\le\frac12$, gives $\|H_k-1\|_{L^2}\le\|H_k-1\|_\infty\le16\rho'$, which is the bound on $\Delta_n$. The error bounds hold for every training sample: by Theorem~\ref{thm:dr} and Remark~\ref{rem:numexact}, $|\beta_k|\le\mathrm{tol}+\|H_k-1\|_{L^2}\delta_{U,k}\delta_{V,k}$, and Theorem~\ref{cor:dr} applies. Under parametric rates $n_1\eta_n\delta^2=O_P\{n_1(\log T_n/n_0)^{3/2}\}$.
\end{proof}

\begin{remark}[Numerical exactness]\label{rem:numexact}
Let $\omega(u)=\int_0^1H(u,v)\,dv-1$ be the row defect of the Sinkhorn output $H$ before the final division. The last sweep normalises the columns, so $\int_0^1H\,du=1$ holds to rounding error, and hence $\int_0^1\omega=\int\!\!\int H-1=0$; the row means are checked after this sweep, the loop stops when $|\omega|\le\mathrm{tol}=10^{-10}$, and the implementation warns if it does not. In Theorem~\ref{thm:dr}, $\beta_1=\int\omega\,\bar a=\int\omega\,(1+\bar a)$, and $1+\bar a$ is a probability density, so $|\beta_1|\le\mathrm{tol}$ without any condition on $\delta_U$. The final division by $c=\max\{1,1+\max\omega\}\le1+\mathrm{tol}$ gives $H_K=H/c$, whose column means $1/c$ and row means $(1+\omega)/c$ are at most one; each factor of the e-value decreases, by a relative amount at most $\lambda\,\mathrm{tol}$, so the e-value has mean at most one if either law is correct, and its logarithm changes by at most $\lambda n_1\mathrm{tol}$, below $10^{-6}$ for $n_1\le10^4$. No other numerical approximation is involved: the integrals of a piecewise-constant function are finite sums.
\end{remark}

\begin{remark}[Relation to the GCM and the dCRT]\label{rem:gcm}
The double robustness parallels that of the generalised covariance measure \citep{shah2020hardness}, whose bias is a product of two regression errors, and that of the distilled conditional randomisation test with the law of $X\mid Z$ learned in sample, which \citet{niu2024reconciling} show to be doubly robust and asymptotically equivalent to the GCM test. Their analysis and ours differ in three respects. (i) They obtain asymptotic type-I error control of a single p-value-based test under the rate condition $\mathcal E_{x}\mathcal E_{y}=o(n^{-1/2})$ on the errors of the two conditional \emph{means}; Theorem~\ref{thm:dr} is an exact, non-asymptotic identity for the mean of an e-value given the training data, and the errors are those of the whole conditional \emph{densities} of the transforms, so the guarantee covers dependence beyond the conditional means. (ii) The rate requirement is the same: since $\|h-1\|_{L^2}=O_P(n_0^{-1/2})$ under the null when one limit of each separating test is correct ($\bar\theta=0$) and clipping is inactive, the exponent in Theorem~\ref{cor:dr} vanishes when $\delta_U\delta_V=o(n_0^{1/2}/n_1)$, that is $o(n^{-1/2})$ for a balanced split. (iii) Because the bound is on $\E[e]$, it transfers directly to the FDR of e-BH over all edges under arbitrary dependence (Theorem~\ref{cor:dr}); no such transfer is available for asymptotically valid p-values. Their counterexample, in which a poorly estimated $\E[Y\mid Z]$ inflates the type-I error even though $X\mid Z$ is estimated at a parametric rate, is the analogue of our scenario with both conditionals misspecified (Table~\ref{tab:robA}). Theorem~\ref{thm:dr} explains why the e-Lancaster and e-NCP tests keep the FDR below $q$ in our experiments when at least one conditional model of each separating test is (nearly) correct, even with a balanced split, whereas Proposition~\ref{thm:robust} is vacuous there; with both models wrong it predicts an inflation, which Table~\ref{tab:robB} shows. 

Concurrently, \citet[Thm.~4.2]{reyero2026sequential} obtain a finite-sample bound of the same multiplicative form for their coin-betting e-values with a fixed betting fraction, $\E[E_t\mathbf 1_{A_t}\mid\mathcal F_{t-1}]\le1+\lambda a_tb_t$ on an event $A_t$ of high probability, where $a_t$ is a distance (Wasserstein, total variation or $\chi^2$) between the estimated and true laws of $X$ given $Z$ and $b_t$ bounds the excess risk of the fitted predictor of $Y$ over the Bayes predictor, which under the null does not depend on $X$.

  The two results are complementary. Theirs concerns statistics built from a predictor's loss and resampled copies of $X$, and treats $X$ and $Y$ asymmetrically: a model of $X$ given $Z$ and a predictor of $Y$. Ours concerns density-ratio scores on the scale of the conditional probability integral transforms, without resampling; it is an exact identity rather than an upper bound, symmetric in the calibration errors of the two conditional laws, it isolates the normalisation defect created by clipping, and it is carried to the FDR and the FWER of a whole graph (Theorem~\ref{cor:dr}, Proposition~\ref{prop:rates}) and to consistency (Theorem~\ref{thm:consistency}). Lemma~\ref{lem:clipdefect} also explains why, for a score normalised in $u$ only, the NCP score must be centred during training: without centring, $\int_0^1\hat r\,dv\ne0$, so $\bar h\ne1$ even when clipping is inactive, and a miscalibrated $U$ biases the e-value at first order even when $V$ is perfectly calibrated.
\end{remark}

\begin{tcolorbox}[algo, title={Algorithm: e-value skeleton with e-BH (e-Lancaster, e-Lancaster-Z, e-NCP, e-KDE)}]
\textbf{Input:} data $X\in\mathbb R^{n\times p}$; FDR level $q$ (or FWER level $\alpha$); search mode (all sets, or PC-stable with $|S|\le d$ and screening level $\alpha_{\rm s}=0.05$).
\begin{enumerate}\itemsep1pt
\item Split the rows into a training and a test half; compute normal scores from the training half.
\item For each pair $(i,j)$ and each set $S$ to be tested (all sets; or PC-stable, removing $i-j$ as soon as $e_{ij\mid S}<1/\alpha_{\rm s}$):
  \begin{enumerate}
  \item estimate $F_{X_i\mid X_S}$ and $F_{X_j\mid X_S}$ on the training half, and compute $U$ and $V$;
  \item fit the score on the training half: Lancaster coefficients $\hat\theta$ for $K=1$ and $K=4$, the ridge coefficients $\hat\Gamma$ (e-Lancaster-Z), the NCP networks $f,k$ (all tests in one batch), or the smoothed histograms (e-KDE); clip the score and scale it by Sinkhorn on a grid of cells (Step~3);
  \item compute $e_{ij\mid S}$ by \eqref{eq:condren} (or \eqref{eq:condrenz}) on the test half, and average over $K$ (Lancaster), over $K$ and the two parts (e-Lancaster-Z), over the two network fits, one per ordering of the pair (NCP), or over bandwidths and orderings (KDE); for e-mix, average the e-Lancaster and e-NCP e-values.
  \end{enumerate}
\item Set $E_{ij}=\min_Se_{ij\mid S}$ over the tested sets ($E_{ij}=0$ if the pair was removed).
\item Keep the edges selected by e-BH at level $q$ (rule \eqref{eq:ebh} applied to the $E_{ij}$), or those with $E_{ij}\ge m/\alpha$ for FWER control.
\end{enumerate}
\end{tcolorbox}

\subsection{Consistency of the skeleton}\label{app:consistency}

We use the notation of \S\ref{sec:consistency}.

\begin{lemma}[Growth rate]\label{lem:growth}
If $1+r_\theta\ge0$ on $[0,1]^2$ and $L_\Lambda\ge\log_2\{4K^2(K+2)^2\}$, then
\[
\max_{\lambda\in\Lambda}\E_{\bar P}\log\big\{1-\lambda+\lambda\,(1+r_\theta(\bar U,\bar V))\big\}\ \ge\ c_K\,\|\theta\|_F^2,\qquad c_K=\frac1{8K^2(K+2)^2}.
\]
\end{lemma}
\begin{proof}
Let $a=\E_{\bar P}[r_\theta]=\sum_{jl}\theta_{jl}^2=\|\theta\|_F^2$ and $b=\E_{\bar P}[r_\theta^2]\le\|r_\theta\|_\infty^2\le K^2(K+2)^2a$. Since $\log(1+x)\ge x-x^2/\{2(1-\lambda)\}$ for $x\ge-\lambda$, the growth rate at $\lambda\le\frac12$ is at least $\lambda a-\lambda^2b$. If $a\ge b$, take $\lambda=\frac12$: the bound is at least $a/4$. Otherwise the interval $[a/(4b),a/(2b)]\subset(0,\frac12)$ contains a dyadic $2^{-l}$, which belongs to $\Lambda$ because $a/(4b)\ge1/\{4K^2(K+2)^2\}\ge2^{-L_\Lambda}$, and there $\lambda a-\lambda^2b\ge\lambda a/2\ge a^2/(8b)\ge c_Ka$.
\end{proof}

\begin{proof}[Proof of Theorem~\ref{thm:consistency}]
We first show that no false edge is selected. For every non-adjacent pair the parent set of its later endpoint is tested and separates the pair, so $E_{ij}$ is at most the e-value of that test. By Markov's inequality given the training data and Theorem~\ref{cor:dr}, $\Pr(\hat E\not\subseteq E\mid\mathrm{train})\le\sum_{k\in\mathcal N}(\alpha_n/m)\,\E[e_k\mid\mathrm{train}]\le\alpha_ne^{\Delta_n}$, and the right-hand side tends to zero in probability by (C1); bounded convergence gives $\Pr(\hat E\not\subseteq E)\to0$.

We next show that no true edge is missed. Fix an adjacent pair, a tested $S$ and the truncation $K$ given by (C3), and write $f=1+r_\theta$, $\bar m_K=1+K^2(K+2)^2$ and $\mathsf R=\bar m_K/m_0$. Since $|\theta_{jl}|\le\sqrt{(2j+1)(2l+1)}$, $\|\theta\|_F\le K(K+2)$ and $m_0\le f\le\bar m_K$; by the Lipschitz bound in the proof of Proposition~\ref{prop:rates} and the Cauchy--Schwarz inequality, $|f(u,v)-f(u',v')|\le\ell_K\|\theta\|_F(|u-u'|+|v-v'|)$ with $\ell_K=K^2(K+1)(2K+1)$. As in that proof, $\mathsf D=K(K+2)\|\hat\theta-\theta\|_F=O_P(\varepsilon_n+\sqrt{\log T_n/n_0})$ uniformly over the tests, the limits being non-random.

Consider first the cell score. Let $\mathsf F_{ab}=B^2\int\!\!\int_{\mathrm{cell}\,ab}f$ be the cell averages of $f$. Because $\int_0^1f\,du=\int_0^1f\,dv=1$, $\mathsf F$ has unit row and column means, and its entries lie in $[m_0,\bar m_K]\subseteq[1/\mathsf R,\mathsf R]$. The fitted cell matrix $\hat M_{ab}=\max\{(1+\hat r(\xi_a,\xi_b))_+,\epsilon\}$ satisfies $|\hat M_{ab}-\mathsf F_{ab}|\le|\hat M_{ab}-f(\xi_a,\xi_b)|+|f(\xi_a,\xi_b)-\mathsf F_{ab}|\le \mathsf D+\ell_K\|\theta\|_F/B$, because $x\mapsto\max(x_+,\epsilon)$ is $1$-Lipschitz and fixes $f(\xi_a,\xi_b)\ge m_0\ge\epsilon$. Hence $\hat M=\mathsf F\circ(1+\Delta)$ with $|\Delta_{ab}|\le\rho=(\mathsf D+\ell_K\|\theta\|_F/B)/m_0$, and Lemma~\ref{lem:sinkhorn}(b), with $t=\mathrm{tol}$, gives $|\hat H_{ab}/\mathsf F_{ab}-1|\le8\mathsf R\rho'$ on the event $\rho'=(\rho+\mathrm{tol})/(1-\mathrm{tol})\le1/(8\mathsf R)$, whose probability tends to one uniformly over the tests by (C4) and (C5). On that event $\hat H\le2\bar m_K$ and, since $|\mathsf F_{ab}-f(u,v)|\le2\ell_K\|\theta\|_F/B$ for $(u,v)$ in cell $ab$, pivoting through $f(u',v')$ in the cell $a(u')b(v')$ that contains $(u',v')$, $|\hat H(u',v')-f(u,v)|\le|\hat H_{a(u')b(v')}-\mathsf F_{a(u')b(v')}|+|\mathsf F_{a(u')b(v')}-f(u',v')|+|f(u',v')-f(u,v)|$, so that
\[
|\hat H(u',v')-f(u,v)|\le8\mathsf R\bar m_K\rho'+2\ell_K\|\theta\|_F/B+\ell_K\|\theta\|_F(|u-u'|+|v-v'|).
\]

The map $x\mapsto\log(1-\lambda+\lambda x)$ is $1$-Lipschitz on $x\ge0$ for $\lambda\le\frac12$, and $\E[|\hat U-\bar U|+|\hat V-\bar V|\mid\mathrm{train}]\le2\varepsilon_n$ for a test point by (C2). By Lemma~\ref{lem:growth}, for the best $\lambda\in\Lambda$ the expected log-factor of a test point is at least
\[
c_K\|\theta\|_F^2-8\mathsf R\bar m_K\rho'-2\ell_K\|\theta\|_F(B^{-1}+\varepsilon_n).
\]
Divided by $\|\theta\|_F^2\ge\gamma_n\|\theta\|_F\ge\gamma_n^2$, the last two terms are at most $C_{K,m_0}\{(\mathsf D+\mathrm{tol})/\gamma_n^2+1/(B_n\gamma_n)+\varepsilon_n/\gamma_n\}$, which tends to zero in probability uniformly over the tests by (C4) and (C5); note that $\mathrm{tol}_n=o(\gamma_n^2)$, because $n_1\mathrm{tol}_n\to0$ and $n_1\gamma_n^2\ge(n_1\cdot n_1\gamma_n^4)^{1/2}\to\infty$. Hence, with probability tending to one, the expected log-factor is at least $c_K\gamma_n^2/2$ for all tests.

Let $\mathcal E_{\rm train}$ be the event of the training data on which the bounds above hold for all adjacent pairs and tested sets; its probability tends to one. On $\mathcal E_{\rm train}$ the log-factors are independent given the training data and lie in $[-\log2,A_K]$, $A_K=\log(2\bar m_K)$, with $K$ the largest truncation averaged, a constant, so Hoeffding's inequality given the training data and a union bound over at most $T_n$ tests give $\log e_{ij\mid S}\ge n_1c_K\gamma_n^2/4-\log|\mathcal C|$ for all of them with probability at least $1-T_n\exp\{-n_1c_K^2\gamma_n^4/(8(A_K+\log2)^2)\}\to1$, where $|\mathcal C|$ is the number of averaged components, a constant. By (C4) this exceeds $\log(m/\alpha_n)$, so every edge is selected with conditional probability tending to one on $\mathcal E_{\rm train}$; since $\Pr(\mathcal E_{\rm train}^c)\to0$, the same holds unconditionally.
\end{proof}

\begin{remark}\label{rem:consistency}
(i) Assumption (C1) is where double robustness enters. With conditional models estimated at the parametric rate, Proposition~\ref{prop:rates} gives $\Delta_n=\lambda n_1\mathrm{tol}+O_P\{n_1(\eta_n+\mathrm{tol})\max_k\delta_{U,k}\delta_{V,k}\}$. If both models of every separating test are consistent, $\eta_n$, $\delta_U$ and $\delta_V$ are $O_P(n_0^{-1/2})$ and $\Delta_n=O_P(n_1n_0^{-3/2})+o(1)\to0$ when $n_1\mathrm{tol}\to0$. If only one is consistent, $\bar\theta_k=0$ but the calibration error of the other does not vanish, so $\Delta_n=O_P(n_1\log T_n/n_0)$: with a balanced split it stays bounded for a fixed graph, and grows like $\log T_n=O(d\log p)$ if $p$ grows, unless $n_1/n_0=O(1/\log T_n)$. The inflation factor $e^{\Delta_n}$ then does not tend to one, which is enough for (C1) when $\alpha_ne^{\Delta_n}\to0$, but not for asymptotically nominal error control at a fixed level. If both are misspecified, the bound $\Delta_n$ grows linearly in $n_1$; by Theorem~\ref{thm:dr} the mean of the e-value then grows geometrically when $\beta_k>0$, and false edges appear in our experiments (\S\ref{sec:consistency-exp}, which shows both cases), although we do not prove that they must. Power, by contrast, only needs the limits of (C2) to preserve the dependence, not to be correct.
(ii) Assumption (C3) is adjacency faithfulness in a detectable form. It excludes conditional dependence that leaves $(\bar U,\bar V)$ marginally independent, for example dependence whose sign changes with $Z$: a score $g(U,V)$ that ignores $Z$ has no power there. The conditioning-dependent score of \S\ref{sec:zlanc} removes this restriction: Theorem~\ref{thm:zconsistency} holds under (C3) or under (C3-Z), which admits it. The condition $1+r_\theta\ge m_0>0$ holds under weak dependence, $K(K+2)\|\theta\|_F\le1-m_0$, and excludes limit scores that the clipping would modify.
(iii) With $d$ fixed, $\log T_n=O(\log p)$, so $p$ may grow polynomially, or faster if $\gamma_n$ is bounded below.
(iv) The same argument applies to e-NCP if the trained score converges uniformly to a limit with a positive growth rate; this is an assumption on the training, not a result.
(v) The calibration distance $\varepsilon_n$ of (C2) is an average over the data, not a supremum over $z$: the proofs use it only through averages of Lipschitz functions of the transforms. A supremum would exclude the models of our experiments, since for a correctly specified Gaussian model with estimated mean $\hat\vartheta z$ and unbounded $Z$, $\sup_{x,z}|\hat F-F|$ does not tend to zero, whereas $\varepsilon_n=O_P(|\hat\vartheta-\vartheta|\,\E|Z|+|\hat\sigma-\sigma|)=O_P(n_0^{-1/2})$. The quantities $\delta_U,\delta_V$ of Theorem~\ref{thm:dr} are $L^2$ distances between densities, which are more sensitive to the tails than $\varepsilon_n$; Proposition~\ref{prop:rates} requires their product to be small, which (C2) alone does not imply.
(vi) The theorem concerns the computed cell score, on $B_n$ cells. Our proof bounds the cell error in sup norm, where it is $O(\|\theta\|_F/B_n)$, of first order in $\|\theta\|_F$, whereas the growth rate is of second order, $c_K\|\theta\|_F^2$; this is why the proof needs (C5). It does not show that a fixed number of cells is insufficient. When the limit transforms are correct, the first-order cell error has mean zero, because the computed score and the cell averages of $1+r_\theta$ are both doubly normalised, and in a numerical check with $(\bar U,\bar V)$ distributed as $1+r_\theta$ the growth rate of the cell score at $B=20$ and $B=50$ stays at about $0.34$--$0.37\,\|\theta\|_F^2$ as $\theta\to0$; the fixed-$B$ implementation thus plausibly behaves as the theory predicts, although we do not prove it. With misspecified limits the cancellation is only partial. If $\gamma_n\ge\gamma>0$, the same proof shows that a fixed $B\ge B_0(K,m_0,\gamma)$ suffices; the constants of Lemma~\ref{lem:sinkhorn}(b) are very conservative, so we do not claim that $B=50$ exceeds $B_0$ for the alternatives of our experiments. The implementation also uses $\lambda=\frac12$ rather than the grid $\Lambda$. The grid is a convenience: since $b\le K^2(K+2)^2a$ in the proof of Lemma~\ref{lem:growth}, the single value $\lambda_K=1/\{4K^2(K+2)^2\}$ gives a growth rate of at least $\frac34\lambda_Ka$, of the same order as $c_Ka$. When the limit law of $(\bar U,\bar V)$ has a density bounded by $M_0<2$, as for weak dependence with calibrated limits, $b\le M_0a$ and $\lambda=\frac12$ itself gives a growth rate of at least $(\frac12-\frac{M_0}4)a$, which may explain why $\lambda=\frac12$ and the grid give the same results in our simulations.
\end{remark}

\subsection{Theory for the conditioning-dependent score}\label{app:ztheory}

We now state the results of \S\ref{sec:robust}--\S\ref{sec:consistency} for scores that depend on the conditioning variables. A \emph{conditioning-dependent score} is a measurable $g(u,v,z)\ge0$, fitted on the training data, with $G(v,z)=\int_0^1g(u,v,z)\,du\in(0,\infty)$; we write $h=g/G$, so that $\int_0^1h(u,v,z)\,du=1$ for every $(v,z)$, and
\begin{equation}\label{eq:zscore}
e_t=1-\lambda+\lambda\,h(U_t,V_t,Z_t),\qquad e=\prod_{t\le n_1}e_t .
\end{equation}
The score of \S\ref{sec:zlanc} is $g=(1+\hat r)_+$ with $\hat r(u,v,z)=\sum_{j,k\le K}\hat\theta_{jk}(z)\phi_j(u)\phi_k(v)$ and $\hat\theta(z)=\hat\Gamma^\top\psi(z)$. Scores that do not depend on $z$ are the special case of \S\ref{sec:robust}. We keep the notation of Theorem~\ref{thm:dr}: $1+a(u,Z)$ and $1+b(v,Z)$ are the conditional densities of $U$ and $V$ given $Z$, $\delta_U^2=\E\|a(\cdot,Z)\|_{L^2}^2$ and $\delta_V^2=\E\|b(\cdot,Z)\|_{L^2}^2$. In addition, $\bar h(u,z)=\int_0^1h(u,v,z)\,dv$,
\[
\kappa_h^2=\E\,\|\bar h(\cdot,Z)-1\|_{L^2}^2,\qquad \|h-1\|_{\infty,2}=\operatorname*{ess\,sup}_z\|h(\cdot,\cdot,z)-1\|_{L^2([0,1]^2)} ,
\]

\begin{proposition}[Validity, conditioning-dependent score]\label{prop:zvalid}
If $F_{X\mid Z}$ is known and continuous and $X\indep Y\mid Z$, then $\E[e_t\mid\mathrm{train},V_t,Z_t]=1$ for every test point, and $\E[e\mid\mathrm{train}]=1$. If instead $F_{Y\mid Z}$ is known and continuous, and $\int_0^1h(u,v,z)\,dv\le1$ for all $u$ and $P_Z$-almost every $z$, as for the per-point Sinkhorn scaling of \S\ref{sec:zlanc} followed by the final division of Step~3, then $\E[e\mid\mathrm{train}]\le1$.
\end{proposition}
\begin{proof}
Given the training data, $h$ is fixed. Under the null and model-X, $U_t$ is uniform and independent of $(V_t,Z_t)$, so $\E[h(U_t,V_t,Z_t)\mid V_t,Z_t]=\int_0^1h(u,V_t,Z_t)\,du=1$. (The implementation checks the tolerance at the realised $Z_t$, which certifies exactly the factors that enter the product.) In the second case $V_t$ is uniform and independent of $(U_t,Z_t)$, so $\E[h(U_t,V_t,Z_t)\mid U_t,Z_t]=\int_0^1h(U_t,v,Z_t)\,dv\le1$. (After the final division the column means are $1/c\le1$ and the first case gives $\E[e\mid\mathrm{train}]\le1$ as well.) The test points are independent given the training data.
\end{proof}

\begin{theorem}[Double robustness, conditioning-dependent scores]\label{thm:drz}
Let $H_0:X\indep Y\mid Z$ hold and let $h$ be bounded (as is the per-point Sinkhorn output, $0<h\le B$). Conditionally on the training data, the e-value \eqref{eq:zscore} satisfies $\E[e\mid\mathrm{train}]=(1+\lambda\beta)^{n_1}$ with $\beta=\beta_1+\beta_2$,
\[
\beta_1=\E\int_0^1\{\bar h(u,Z)-1\}\,a(u,Z)\,du,\qquad \beta_2=\E\int_0^1\!\!\int_0^1\{h(u,v,Z)-1\}\,a(u,Z)\,b(v,Z)\,du\,dv,
\]
and $|\beta_1|\le\kappa_h\delta_U$, $|\beta_2|\le\|h-1\|_{\infty,2}\,\delta_U\delta_V$ and $|\beta_2|\le\{\E(\|h(\cdot,\cdot,Z)-1\|_{L^2}^2\|a(\cdot,Z)\|_{L^2}^2)\}^{1/2}\delta_V$, the essential supremum being under the law of $Z$. In particular $\beta=0$ if $U\mid Z$ is uniform, for any score, and $\beta=\beta_1$ if $V\mid Z$ is uniform. Theorem~\ref{thm:dr} is the special case of a score that does not depend on $z$.
\end{theorem}
\begin{proof}
Under $H_0$, $U$ and $V$ are conditionally independent given $Z$, so
\[
\E[h(U,V,Z)\mid Z]=\int\!\!\int h(u,v,Z)\{1+a(u,Z)\}\{1+b(v,Z)\}\,du\,dv .
\]
Since $\int h(u,v,Z)\,du=1$ and $\int b(v,Z)\,dv=0$, the term without $a$ equals one. Since $\int a(u,Z)\,du=0$, the term in $a$ alone equals $\int\{\bar h(u,Z)-1\}a(u,Z)\,du$ and the term in $ab$ equals $\int\!\!\int\{h(u,v,Z)-1\}a(u,Z)b(v,Z)\,du\,dv$. Taking expectations over $Z$ gives $\E[e_t\mid\mathrm{train}]=1+\lambda\beta$, and the test points are independent given the training data. By the Cauchy--Schwarz inequality, for each $z$, $|\int(\bar h-1)a|\le\|\bar h(\cdot,z)-1\|\,\|a(\cdot,z)\|$ and $|\int\!\!\int(h-1)ab|\le\|h(\cdot,\cdot,z)-1\|\,\|a(\cdot,z)\|\,\|b(\cdot,z)\|$; a second application of Cauchy--Schwarz in expectation over $Z$ gives the bounds, with $\|h(\cdot,\cdot,Z)-1\|\le\|h-1\|_{\infty,2}$ almost surely for the first bound on $\beta_2$ and kept inside the expectation for the second. For a score that does not depend on $z$, $\beta_1=\int(\bar h-1)\bar a$, as in Theorem~\ref{thm:dr}.
\end{proof}

\begin{lemma}[Clipping defect, for each $z$]\label{lem:zclip}
Let $g=(1+\hat r)_+$ with $\hat r$ bounded and $\int_0^1\hat r(u,v,z)\,du=\int_0^1\hat r(u,v,z)\,dv=0$ for all $u,v,z$, and let $\varpi=(1+\hat r)_-$. Then, for every $z$,
\begin{align*}
\|\bar h(\cdot,z)-1\|_{L^2}&\le(2+\|\hat r\|_\infty)\|\varpi(\cdot,\cdot,z)\|_{L^2},\\
\|h(\cdot,\cdot,z)-1\|_{L^2}&\le\|\hat r(\cdot,\cdot,z)\|_{L^2}+(2+\|\hat r\|_\infty)\|\varpi(\cdot,\cdot,z)\|_{L^2}.
\end{align*}
If $1+\hat r\ge0$ everywhere, then $h=1+\hat r$ and $\kappa_h=0$. For the score of \S\ref{sec:zlanc}, $\|\hat r(\cdot,\cdot,z)\|_{L^2}=\|\hat\theta(z)\|_F$ and $\|\hat r\|_\infty\le K(K+2)\sup_z\|\hat\theta(z)\|_F$.
\end{lemma}
\begin{proof}
Apply Lemma~\ref{lem:clipdefect} to $\hat r(\cdot,\cdot,z)$ for each fixed $z$. The last statement follows from the orthonormality of the $\phi_j\otimes\phi_k$ and $|\phi_j|\le\sqrt{2j+1}$.
\end{proof}

\paragraph{Estimation of the coefficient functions.} For a test with limit transforms $(\bar U,\bar V)$ (as in Proposition~\ref{prop:rates}), let $\theta_{jk}(z)=\E[\phi_j(\bar U)\phi_k(\bar V)\mid Z=z]$ be the conditional Lancaster coefficients and $\theta_\psi(z)=\bar\Gamma^\top\psi(z)$ their $L^2(P_Z)$-projection on the span of the basis $\psi=(\psi_0\equiv1,\psi_1,\dots,\psi_L)$, with $\bar\Gamma=\Sigma_\psi^{-1}\E[\psi(Z)\,\phi(\bar U)^\top\otimes\phi(\bar V)^\top]$ and $\Sigma_\psi=\E[\psi(Z)\psi(Z)^\top]$. Under the null, $\theta_{jk}(z)=\mu^U_j(z)\mu^V_k(z)$, with $\mu^U_j(z)=\E[\phi_j(\bar U)\mid Z=z]$ and $\mu^V_k(z)=\E[\phi_k(\bar V)\mid Z=z]$, is a product of calibration errors of the limits, so $\theta_\psi\equiv0$ as soon as one limit is the true conditional distribution function. We assume:
\begin{enumerate}
\item[(B)] for every tested set, $\psi$ is fixed in advance (non-random), $\sup_z\|\psi(z)\|\le\Psi$ and the smallest eigenvalue of $\Sigma_\psi$ is at least $c_\psi>0$.
\end{enumerate}
Bounded bases are obtained, for instance, by truncating at a fixed level normal scores computed from a separate sample. The implementation uses untruncated normal scores computed from the training half, which satisfy neither requirement, so the asymptotic results below cover a bounded basis fixed in advance, not the implemented one.

\begin{lemma}[Uniform estimation]\label{lem:zest}
Under (B), with $\varepsilon_n$ as in (C2) (an average over the training points and a conditional expectation for a test point, not a supremum over $z$) and $\log T_n/n_0\to0$, the ridge estimates with a fixed penalty satisfy
\[
\max_{\text{tests}}\ \sup_z\|\hat\theta(z)-\theta_\psi(z)\|_F=O_P\big(\varepsilon_n+\sqrt{\log T_n/n_0}\big),
\]
with constants depending on $K$, $L$, $\Psi$, $c_\psi$ and the penalty only.
\end{lemma}
\begin{proof}
Write $\hat\Gamma=(\hat\Sigma+\Omega/n_0)^{-1}\hat C$, with $\hat\Sigma=n_0^{-1}\sum_{t\in\mathrm{train}}\psi(Z_t)\psi(Z_t)^\top$, $\hat C=n_0^{-1}\sum_{t\in\mathrm{train}}\psi(Z_t)\hat P_t^\top$, $\hat P_t$ the vector of products $\phi_j(\hat U_t)\phi_k(\hat V_t)$, and $\Omega$ the fixed, positive semi-definite penalty matrix. As in the proof of Proposition~\ref{prop:rates}, replacing the fitted by the limit transforms changes the average over the training points of $\|\hat P_t-P^\circ_t\|$, where $P^\circ_t$ is computed with the limit transforms, by at most $L_K\varepsilon_n$, deterministically (only the average is controlled by $\varepsilon_n$), so $\hat C$ changes by at most $\Psi L_K\varepsilon_n$. With the limit transforms, the entries of $\hat\Sigma$ and $\hat C$ are averages of $n_0$ independent terms bounded by $\Psi^2$ and $\Psi(2K+1)$, because $\psi$ is non-random; by Hoeffding's inequality and a union bound over the entries and the $T_n$ tests, they are within $O(\sqrt{\log T_n/n_0})$ of $\Sigma_\psi$ and $C=\E[\psi(Z)P^{\circ\top}]$, uniformly, with probability tending to one. On that event the smallest eigenvalue of $\hat\Sigma$ is at least $c_\psi/2$ for large $n$ (Weyl's inequality), so $\|\hat\Sigma_\Omega^{-1}\|\le2/c_\psi$ for $\hat\Sigma_\Omega=\hat\Sigma+\Omega/n_0$, and the exact identity $\hat\Gamma-\bar\Gamma=\hat\Sigma_\Omega^{-1}(\hat C-C)+\hat\Sigma_\Omega^{-1}(\Sigma_\psi-\hat\Sigma_\Omega)\Sigma_\psi^{-1}C$ gives $\|\hat\Gamma-\bar\Gamma\|=O(\varepsilon_n+\sqrt{\log T_n/n_0})$; the penalty contributes $O(1/n_0)$. Finally $\sup_z\|\hat\theta(z)-\theta_\psi(z)\|_F\le\Psi\|\hat\Gamma-\bar\Gamma\|$.
\end{proof}

\begin{proposition}[Uniform control of the inflation, conditioning-dependent score]\label{prop:zrates}
Under the assumptions of Lemma~\ref{lem:zest}, let the separating tests use the per-point doubly normalised scores $h_k$ of \S\ref{sec:zlanc}, with tolerance $\mathrm{tol}\le\frac16$, and let
\[
\eta_n=\max_{k\in\mathcal N}\sup_z\|\theta_{\psi,k}(z)\|_F+\varepsilon_n+\sqrt{\log T_n/n_0},\qquad \Delta_n:=\lambda n_1\max_{k\in\mathcal N}\big\{\mathrm{tol}+\|h_k-1\|_{\infty,2}\,\delta_{U,k}\delta_{V,k}\big\}.
\]
Conditionally on the training data, $\mathrm{FDR}(\text{e-BH})\le q\frac{|\mathcal N|}m e^{\Delta_n}$ and $\mathrm{FWER}(\text{e-Bonferroni})\le\alpha\frac{|\mathcal N|}m e^{\Delta_n}$. If $\eta_n\to0$ in probability, then with probability tending to one the floor and the clipping are inactive in every separating test and
\[
\Delta_n\le\lambda n_1\mathrm{tol}+16\,\lambda n_1\,\frac{K(K+2)\max_k\sup_z\|\hat\theta_k(z)\|_F+\mathrm{tol}}{1-\mathrm{tol}}\max_{k\in\mathcal N}\delta_{U,k}\delta_{V,k},
\]
where $\max_k\sup_z\|\hat\theta_k(z)\|_F=O_P(\eta_n)$. For e-values averaged over $K$, $\lambda$ and the marginal and conditioning-dependent components, as e-Lancaster-Z, $\Delta_n$ is the largest exponent over the averaged components.
With the implemented basis, bounded only by $O(\sqrt{\log n_0})$ and estimated on the training half, (B) fails, so the proposition does not cover the implementation.
\end{proposition}
\begin{proof}
For the per-point doubly normalised scores, $\bar h(u,z)-1=\omega(u,z)$ is the row defect, with $|\omega|\le\mathrm{tol}$ and $\int_0^1\omega(u,z)\,du=0$ for every $z$, because the column means are one; hence $\beta_1=\E\int_0^1\omega(u,Z)\{1+a(u,Z)\}\,du$ and $|\beta_1|\le\mathrm{tol}$. With Theorem~\ref{thm:drz}, $|\beta_k|\le\mathrm{tol}+\|h_k-1\|_{\infty,2}\delta_{U,k}\delta_{V,k}$, and the argument of Theorem~\ref{cor:dr} gives the error bounds. By Lemma~\ref{lem:zest}, $\max_k\sup_z\|\hat\theta_k(z)\|_F=O_P(\eta_n)$, so the event $\max_kK(K+2)\sup_z\|\hat\theta_k(z)\|_F\le\frac14$ has probability tending to one. On it, for every $z$, the cell matrix is $1+\hat r_k(\xi_a,\xi_b,z)$, within $\rho=K(K+2)\sup_z\|\hat\theta_k(z)\|_F$ of one, and Lemma~\ref{lem:sinkhorn}(a) gives $\|h_k(\cdot,\cdot,z)-1\|_{L^2}\le16(\rho+\mathrm{tol})/(1-\mathrm{tol})$, which is the bound.
\end{proof}

\begin{lemma}[Growth rate, conditioning-dependent score]\label{lem:zgrowth}
Let $\bar P$ be the law of $(\bar U,\bar V,Z)$, and suppose that $1+r_{\theta_\psi(z)}\ge0$ on $[0,1]^2$ for $P_Z$-almost every $z$, where $r_{\theta_\psi(z)}=\sum_{jk}\theta_{\psi,jk}(z)\phi_j\otimes\phi_k$. Let $a=\E\|\theta_\psi(Z)\|_F^2$. If $L_\Lambda\ge\log_2\{4K^2(K+2)^2\}$, then
\[
\max_{\lambda\in\Lambda}\E_{\bar P}\log\big\{1-\lambda+\lambda\big(1+r_{\theta_\psi(Z)}(\bar U,\bar V)\big)\big\}\ \ge\ c_K\,a,\qquad c_K=\frac1{8K^2(K+2)^2}.
\]
\end{lemma}
\begin{proof}
Let $r=r_{\theta_\psi(Z)}(\bar U,\bar V)$, and write $\langle A,B\rangle=\sum_{jk}A_{jk}B_{jk}$ for the Frobenius inner product. Conditioning on $Z$, $\E[r\mid Z]=\sum_{jk}\theta_{\psi,jk}(Z)\theta_{jk}(Z)$, and since $\theta-\theta_\psi$ is orthogonal in $L^2(P_Z)$ to the span of $\psi$, which contains $\theta_\psi$, $\E[r]=\E\langle\theta_\psi(Z),\theta(Z)\rangle=a$. Pointwise, $|r_{\theta_\psi(z)}(u,v)|\le K(K+2)\|\theta_\psi(z)\|_F$ by the Cauchy--Schwarz inequality and $|\phi_j|\le\sqrt{2j+1}$, so $b=\E[r^2]\le K^2(K+2)^2\E\|\theta_\psi(Z)\|_F^2=K^2(K+2)^2a$. The argument of Lemma~\ref{lem:growth} with these $a$ and $b$ gives the bound: $\lambda=\frac12$ if $a\ge b$, otherwise a $\lambda\in\Lambda\cap[a/(4b),a/(2b)]$, which exists because $a/(4b)\ge1/\{4K^2(K+2)^2\}\ge2^{-L_\Lambda}$.
\end{proof}

\begin{theorem}[Consistency of the skeleton, conditioning-dependent score]\label{thm:zconsistency}
Let every node have at most $d$ parents, let the search examine all sets with $|S|\le d$, and select edges by e-Bonferroni at level $\alpha_n$, with e-Lancaster-Z e-values computed on $B_n$ cells with Sinkhorn tolerance $\mathrm{tol}_n$ and averaged over $K$ and $\lambda\in\Lambda$. Assume (B), (C2), (C4) and (C5) of Theorem~\ref{thm:consistency}, (C1-Z) below, and, for every adjacent pair $(i,j)$ and every tested $S$, either the condition of (C3) or that of (C3-Z) below:
\begin{enumerate}
\item[(C1-Z)] $\alpha_ne^{\Delta_n}\to0$ in probability, with $\Delta_n$ the larger of the exponents of Propositions~\ref{prop:rates} and~\ref{prop:zrates};
\item[(C3-Z)] some truncation $K$ gives $\E\|\theta_\psi(Z)\|_F^2\ge\gamma_n^2$, $\sup_z\|\theta_\psi(z)\|_F\le\bar M$, and $1+r_{\theta_\psi(z)}\ge m_0$ on $[0,1]^2$ for $P_Z$-almost every $z$, for constants $\bar M$ and $m_0\in[\epsilon,1]$.
\end{enumerate}
Then $\Pr(\hat E=E)\to1$.
\end{theorem}
\begin{proof}
We first show that no false edge is selected. The e-Lancaster-Z e-value of a separating test is the average of an e-Lancaster e-value, bounded by Theorem~\ref{cor:dr}, and of a conditioning-dependent one, bounded by Theorem~\ref{thm:drz} and Proposition~\ref{prop:zrates}; its conditional mean is at most $e^{\Delta_n}$. Markov's inequality given the training data, a union bound over the non-adjacent pairs and (C1-Z) give $\Pr(\hat E\not\subseteq E)\to0$, as in the proof of Theorem~\ref{thm:consistency}.

We next show that no true edge is missed. The e-Lancaster-Z e-value is at least half of each of the two e-values it averages. For the pairs and sets that satisfy (C3), the proof of Theorem~\ref{thm:consistency} applies to the e-Lancaster half and gives $\log e_{ij\mid S}\ge n_1c_K\gamma_n^2/4-\log(2|\mathcal C|)$ for all of them with probability tending to one. For those that satisfy (C3-Z), fix the truncation given by (C3-Z). By Lemma~\ref{lem:zest}, $\mathsf D=K(K+2)\sup_z\|\hat\theta(z)-\theta_\psi(z)\|_F=O_P(\varepsilon_n+\sqrt{\log T_n/n_0})$ uniformly over the tests. For each $z$, the argument of the proof of Theorem~\ref{thm:consistency}, applied to $f_z=1+r_{\theta_\psi(z)}$, with $m_0\le f_z\le1+K(K+2)\bar M$, Lipschitz constant $\ell_K\|\theta_\psi(z)\|_F\le\ell_K\bar M$ and the per-point Sinkhorn scaling, bounds $|H(u',v',z)-f_z(u,v)|$, where $H(\cdot,\cdot,z)$ is the per-point doubly normalised score and the cell error is pivoted through $f_z(u',v')$ as in that proof, by $C\{\mathsf D+\mathrm{tol}+\|\theta_\psi(z)\|_F/B_n\}+\ell_K\bar M(|u-u'|+|v-v'|)$ with probability tending to one, uniformly in $z$ and over the tests, with $C$ depending on $K$, $\bar M$ and $m_0$. The transform error enters only through $\E[|\hat U-\bar U|+|\hat V-\bar V|\mid\mathrm{train}]\le2\varepsilon_n$ for a test point, and $\E\|\theta_\psi(Z)\|_F\le a^{1/2}$ with $a=\E\|\theta_\psi(Z)\|_F^2\ge\gamma_n^2$. Hence, by Lemma~\ref{lem:zgrowth}, the expected log-factor of the best $\lambda\in\Lambda$ is at least
\[
c_Ka-C\{\mathsf D+\mathrm{tol}+a^{1/2}/B_n\}-2\ell_K\bar M\varepsilon_n\ \ge\ c_Ka\Big[1-\frac{C'}{c_K}\Big\{\frac{\mathsf D+\mathrm{tol}+\varepsilon_n}{\gamma_n^2}+\frac1{B_n\gamma_n}\Big\}\Big]\ \ge\ \frac{c_K\gamma_n^2}2
\]
with probability tending to one, uniformly over the tests, by (C4) and (C5), with $\mathrm{tol}_n=o(\gamma_n^2)$ as in that proof. The log-factors are independent given the training data and lie in $[-\log2,\log\{2(1+K(K+2)\bar M)\}]$, so Hoeffding's inequality and a union bound over at most $T_n$ tests give $\log e_{ij\mid S}\ge n_1c_K\gamma_n^2/4-\log(2|\mathcal C|)$ for all of them with probability at least $1-T_n\exp(-c'n_1\gamma_n^4)\to1$; the factor two accounts for the average with e-Lancaster. In both cases this exceeds $\log(m/\alpha_n)$ by (C4).
\end{proof}

\begin{remark}[What is gained]
(i) The norm condition of (C3-Z) is weaker than that of (C3): since $\psi_0\equiv1$, the projection on the span of $\psi$ contains the projection on constants, so $\E\|\theta_\psi(Z)\|_F^2\ge\|\E\,\theta(Z)\|_F^2$, and the right-hand side is the squared norm of the marginal coefficients used in (C3). Effect modification, where $\E\,\theta(Z)=0$ but $\theta(z)\ne0$, satisfies (C3-Z) and not (C3). As a whole, however, (C3-Z) is not weaker: its positivity condition for every $z$ and the bound $\bar M$ are additional. For instance, with $K=1$ and $\theta_{11}(z)=0.2+0.3\,\psi_1(z)$, where $\psi_1$ is bounded, centred and equal to $2$ on a set of positive probability, the marginal score $1+0.2\,\phi_1\otimes\phi_1$ is positive, but $1+0.8\,\phi_1\otimes\phi_1$ is negative near the corners. This is why Theorem~\ref{thm:zconsistency} allows either condition for each pair and set: averaging with e-Lancaster secures the better of the two. (ii) If the truncation $K$ and the basis $\psi$ grow with $n$, every conditional dependence with a square-integrable conditional Lancaster expansion eventually has a non-zero projection, so (C3-Z) reduces to adjacency faithfulness; obtaining rates for such sieves is left open. (iii) The rates are those of Theorem~\ref{thm:consistency}, because the pointwise bound $|r_{\theta_\psi(z)}|\le K(K+2)\|\theta_\psi(z)\|_F$ gives $\E r^2\le K^2(K+2)^2\E\|\theta_\psi(Z)\|_F^2$, as in the marginal case; the price is in the constants, which depend also on $\bar M$, $m_0$ and the basis, and in the union bounds of Lemma~\ref{lem:zest}, which run over $(L+1)(L+1+K^2)$ entries per test.
\end{remark}

\section{Assumptions and guarantees}\label{sec:guarantees}\label{app:guarantees}

Table~\ref{tab:guarantees} separates what is proved from what is only observed in the experiments. The guarantees are of three kinds: exact finite-sample statements, finite-sample statements with an explicit inflation factor, and asymptotic statements; everything else is empirical.

\begin{table}[h!]\centering\footnotesize
\caption{Assumptions and guarantees. ``Exact'': finite-sample, under any dependence among the tests and without faithfulness. All statements on estimated conditionals are conditional on the training half.}\label{tab:guarantees}
\renewcommand{\arraystretch}{1.15}
\begin{tabular}{>{\raggedright\arraybackslash}p{2.5cm}>{\raggedright\arraybackslash}p{3.1cm}>{\raggedright\arraybackslash}p{2.8cm}>{\raggedright\arraybackslash}p{1.9cm}>{\raggedright\arraybackslash}p{3.4cm}}\toprule
result & conditional laws & search & multiplicity & guarantee\\\midrule
single CI e-value (Props.~\ref{prop:valid}, \ref{prop:zvalid}) & law of $X$ or of $Y$ given $Z$ known & --- & --- & exact: $\E[e\mid\mathrm{train}]\le1$ under $H_0$\\
edge e-values (Prop.~\ref{prop:edge}) & valid CI e-values, as in the row above & a fixed separating set of every non-adjacent pair tested with probability one (e.g.\ all $|S|\le d$, with $d$ at least the maximal in-degree) & e-BH / e-Bonferroni & exact: FDR $\le q$, FWER $\le\alpha$\\
worst case (Prop.~\ref{thm:robust}) & both estimated & as above & as above & finite-sample bound in total variation; valid but vacuous at realistic $n$\\
double robustness (Thms.~\ref{thm:dr}, \ref{cor:dr}, \ref{thm:drz}) & both estimated & as above & as above & exact identity for $\E[e\mid\mathrm{train}]$; FDR $\le q\,e^{\Delta_n}$, with $\Delta_n$ driven by the product of the two calibration errors; no protection if both models are wrong\\
rates (Props.~\ref{prop:rates}, \ref{prop:zrates}) & both consistent: $\eta_n\to0$, $n_1\eta_n\delta_U\delta_V\to0$, $n_1\mathrm{tol}\to0$ (with $\bar\theta_k=0$, $\delta_U\delta_V=o(n_0^{1/2}/n_1)$ suffices); one consistent, one misspecified: $\Delta_n=O_P(n_1\log T_n/n_0)$ & as above & as above & asymptotic: inflation factor $\to1$ if both are consistent; bounded but not $\to1$ with one consistent and a balanced split\\
consistency (Thms.~\ref{thm:consistency}, \ref{thm:zconsistency}) & consistent conditional models; adjacency faithfulness and detectable dependence ((C3)--(C5)); $B_n\to\infty$; e-values averaged over the grid $\Lambda$; for e-Lancaster-Z a bounded basis fixed in advance (B) and (C3) or (C3-Z) & as above & e-Bonferroni with $\alpha_n\to0$ & asymptotic: exact recovery of the skeleton (the implementation uses $\lambda=\frac12$, a fixed $B$ and an estimated basis)\\\midrule
adaptive PC-stable search & any & may violate the condition (\S\ref{sec:propagation}, Remark~\ref{rem:search}) & any & none; empirical only (\S\ref{sec:large12})\\
power, effect modification, real data & --- & --- & --- & empirical only (\S\S\ref{sec:large12}--\ref{sec:consistency-exp})\\\bottomrule
\end{tabular}
\end{table}

\section{The compared methods in detail}\label{app:methods}

This section describes the methods summarised in \S\ref{sec:sota} and Table~\ref{tab:sota}.

\begin{table}[htbp]\centering\footnotesize
\caption{Positioning. ``CI'' = conditional independence; ``model-X'' = known conditional law of one variable given the conditioning set.}\label{tab:positioning}
\setlength{\tabcolsep}{3pt}
\begin{tabular}{>{\raggedright\arraybackslash}p{2.5cm}>{\raggedright\arraybackslash}p{2.2cm}>{\raggedright\arraybackslash}p{2.2cm}>{\raggedright\arraybackslash}p{2.4cm}>{\raggedright\arraybackslash}p{2.2cm}>{\raggedright\arraybackslash}p{2.7cm}}\toprule
& Wang and Ramdas (2022); Podkopaev et al.\ (2023) (e-BH; SKIT) & Gr\"unwald et al.\ (2024b) & Niu et al.\ (2024) (dCRT) & Strobl et al.\ (2019a) (PC-p) & this work\\\midrule
hypothesis & generic; unconditional indep. & one CI test & one CI test & CI tests in PC & CI tests in a DAG search\\
validity of a test & exact (symmetry) & exact, needs model-X & asymptotic; doubly robust & asymptotic (test-dependent) & exact if the law of $X$ or of $Y$ given $Z$ is known; doubly robust with estimated conditionals\\
estimated conditionals & -- & worst-case total-variation bound & yes (rate conditions on conditional means) & -- & doubly robust identity (Thm.~\ref{thm:dr}); worst-case bound for the graph\\
nonlinear dependence & yes (kernels) & yes & through conditional means & with nonparametric tests & yes (Lancaster, NCP)\\
graph-level error control & -- & -- & -- & FDR (BY) & FDR (e-BH), FWER (e-Bonf.)\\\bottomrule
\end{tabular}
\end{table}

\begin{table}[htbp]\centering\small
\caption{Methods compared in this paper.}\label{tab:sota}
\begin{tabular}{>{\raggedright\arraybackslash}p{3.0cm}>{\raggedright\arraybackslash}p{3.3cm}>{\raggedright\arraybackslash}p{4.0cm}>{\raggedright\arraybackslash}p{3.3cm}}\toprule
method & detects & error control on the skeleton & cost\\\midrule
PC + Fisher-$z$ & linear dependence & none, BH or Bonferroni & negligible\\
PC + nonparanormal & monotone dependence & BH or Bonferroni & negligible\\
PC + GCM & dependence in conditional means & BH or Bonferroni & one regression per test\\
PC + KCI & general dependence & BH & $O(n^3)$ per test\\
PC + RCIT & general (approximates KCI) & BH or Bonferroni & $O(n)$ per test (fixed number of random features)\\
PC + dCRT (model-X p-value; \citealp{niu2024reconciling}) & dependence in conditional means & BH, BY or Bonferroni & one regression per variable and set\\
calibrated e-values \citep{csillag2025ppe} & linear (Fisher-$z$) or mean (GCM) dependence & e-BH or e-Bonferroni & one test per batch\\
GES (BIC) & linear Gaussian models & none & greedy search\\
NOTEARS & linear models & none & one optimisation\\
\textbf{e-Lancaster} & polynomial (Lancaster) dependence & \textbf{e-BH (FDR) or e-Bonferroni (FWER), any dependence among tests} & $O(nK^2)$ + regressions\\
\textbf{e-NCP} & learned low-rank dependence & \textbf{as above} & one small network per test (batched)\\
\textbf{e-KDE} & kernel (copula density) dependence & \textbf{as above} & a $50\times50$ smoothed histogram per test\\
\textbf{e-Lancaster-Z} & polynomial dependence that may change with $Z$ (effect modification) & \textbf{as above} & one ridge regression and one $B\times B$ Sinkhorn scaling per test point\\
\textbf{e-mix} & Lancaster or learned dependence & \textbf{as above} & e-Lancaster + e-NCP\\
predictor-based e-values \citep{reyero2026sequential} & dependence in the conditional mean (squared-error loss) & e-BH or e-Bonferroni, through our edge rule & a gradient-boosting fit and 20 resampled copies of $X$ per test and direction\\\bottomrule
\end{tabular}
\end{table}

\subsection{The PC algorithm and PC-stable}\label{sec:pc}

The PC algorithm \citep{spirtes2000} starts from the complete undirected graph and removes edges in rounds $\ell=0,1,2,\dots$. In round $\ell$, for every pair $(i,j)$ still adjacent and every set $S$ of size $\ell$ drawn from the current neighbours of $i$ (or of $j$), it tests $X_i\indep X_j\mid X_S$. As soon as one test accepts independence, the edge is removed and $S$ is stored as the separating set. The rounds stop when no node has enough neighbours left, or at a maximal size $d$. An orientation phase then uses the stored separating sets to orient v-structures and propagate orientations.

Restricting $S$ to the current neighbours makes PC fast on sparse graphs: for bounded degree the number of tests is polynomial in $p$. PC is consistent in high dimensions for sparse Gaussian graphs \citep{kalisch2007}. The output of the original algorithm depends on the order in which pairs are visited. PC-stable \citep{colombo2014} removes this dependence by freezing the neighbour sets at the start of each round. It is the standard choice, and we use it throughout.

PC needs a CI test and a significance level $\alpha$; independence is declared when $p>\alpha$. Its correctness is only guaranteed in the limit where every test is correct. Section~\ref{sec:propagation} of the main text explains what goes wrong with finite samples.

\begin{figure}[htbp]\centering
\begin{tikzpicture}[v/.style={circle, draw=black!60, minimum size=7mm, font=\small}, e/.style={-{Stealth[length=2mm]}, thick, black!65}, u/.style={thick, black!65}, bad/.style={very thick, draw={rgb,255:red,235;green,104;blue,52}}, miss/.style={thick, dashed, black!35}]
\node[font=\small\bfseries] at (1.6,1.75) {(a) true DAG};
\node[v] (j) at (0,0.6) {$X_j$};
\node[v] (k) at (1.6,1.2) {$X_k$};
\node[v] (i) at (3.2,0.6) {$X_i$};
\draw[e] (k) -- (j);
\draw[e] (k) -- (i);
\node[font=\scriptsize, black!60, align=center] at (1.6,-0.25) {$X_i$ and $X_j$ are dependent, but $X_i\indep X_j\mid X_k$:\\ the only separating set is $\{k\}$};
\begin{scope}[xshift=5.2cm]
\node[font=\small\bfseries] at (1.6,1.75) {(b) round 0: two misses};
\node[v] (j2) at (0,0.6) {$X_j$};
\node[v] (k2) at (1.6,1.2) {$X_k$};
\node[v] (i2) at (3.2,0.6) {$X_i$};
\draw[miss] (k2) -- (j2);
\draw[miss] (k2) -- (i2);
\draw[u] (j2) -- (i2);
\node[font=\scriptsize, black!60, align=center] at (1.6,-0.25) {$k-i$ and $k-j$ wrongly removed\\ (e.g.\ nonlinear dependence missed)};
\end{scope}
\begin{scope}[xshift=10.4cm]
\node[font=\small\bfseries] at (1.6,1.75) {(c) final output};
\node[v] (j3) at (0,0.6) {$X_j$};
\node[v] (k3) at (1.6,1.2) {$X_k$};
\node[v] (i3) at (3.2,0.6) {$X_i$};
\draw[bad] (j3) -- node[below, font=\scriptsize, text=black]{false edge} (i3);
\node[font=\scriptsize, black!60, align=center] at (1.6,-0.25) {$k\notin\mathrm{adj}(i)\cup\mathrm{adj}(j)$: $S=\{k\}$\\ is never tested, so $i-j$ survives};
\end{scope}
\end{tikzpicture}
\caption{Error propagation in PC: two missed edges out of the common cause $X_k$ remove it from the neighbour sets of $i$ and $j$, so the separating set $\{k\}$ is never tested and $i-j$ is reported as an edge.}\label{fig:propagation}
\end{figure}
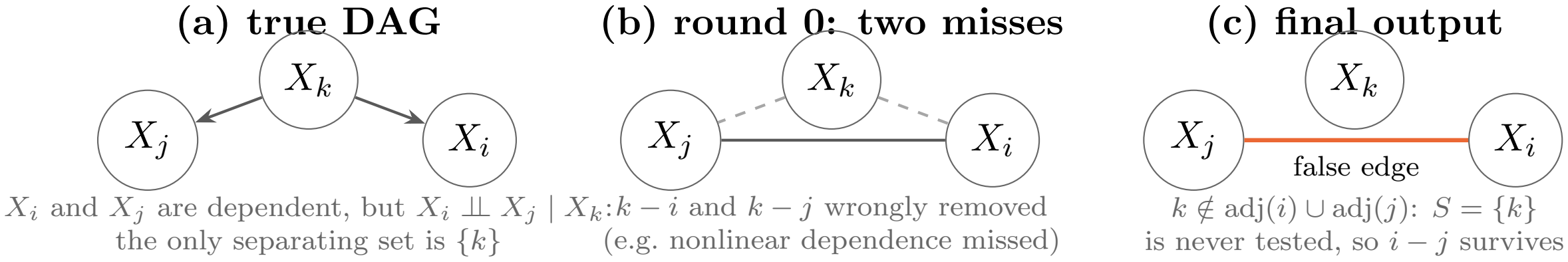

\paragraph{Error propagation: an example.} Figure~\ref{fig:propagation} illustrates the mechanism of \S\ref{sec:propagation}, and the misses it needs are not rare. Let $X_k$, $\varepsilon_i$ and $\varepsilon_j$ be independent $N(0,1)$ and let both effects be quadratic, $X_i=X_k^2+\varepsilon_i$ and $X_j=X_k^2+\varepsilon_j$. Then $\mathrm{Corr}(X_k,X_i)=\mathrm{Corr}(X_k,X_j)=0$, so a linear test removes both true edges in round 0 with probability close to $(1-\alpha)^2$, while $\mathrm{Corr}(X_i,X_j)=\mathrm{Var}(X_k^2)/\{\mathrm{Var}(X_k^2)+1\}=2/3$ keeps the false edge $i-j$.

\subsection{Conditional-independence tests}

The CI test is the engine of PC. We compare five tests and three further baselines that, like our proposal, use estimated conditional laws.
\begin{description}
\item[Fisher-$z$.] The test uses the sample partial correlation $\hat\rho_{ij\cdot S}$, obtained by inverting the correlation matrix of $(X_i,X_j,X_S)$. The statistic $z=\tfrac12\log\frac{1+\hat\rho}{1-\hat\rho}\sqrt{n-|S|-3}$ is approximately $N(0,1)$ under independence. It is exact for multivariate Gaussian data and detects linear dependence only.
\item[Nonparanormal Fisher-$z$.] Fisher-$z$ applied to the normal scores $\Phi^{-1}(\hat F_k(X_k))$ \citep{harris2013npn}. It is valid when the data are monotone transformations of a Gaussian vector (a Gaussian copula), but it is still blind to non-monotone dependence.
\item[GCM.] The generalised covariance measure \citep{shah2020hardness} regresses $X_i$ and $X_j$ on $X_S$, forms the products of residuals $R_t=\hat\varepsilon_{i,t}\hat\varepsilon_{j,t}$, and uses $T=\sqrt n\,\bar R/\mathrm{sd}(R)\approx N(0,1)$. It is valid when both regressions are estimated accurately enough. It detects only dependence that shows up in the conditional means. We use degree-3 polynomial regressions on normal scores, in sample on all $n$ points, one degree more than the quadratic models of the e-values and of the dCRT.
\item[KCI.] The kernel conditional-independence test \citep{zhang2011kci} embeds the variables in reproducing-kernel Hilbert spaces and tests whether the conditional cross-covariance operator between $(X_i,X_S)$ and $X_j$ given $X_S$ vanishes. The null distribution is approximated by a gamma law. KCI detects general nonlinear dependence, but it costs $O(n^3)$ per test because of kernel-matrix decompositions.
\item[RCIT.] The randomised CI test \citep{strobl2019rcit} approximates KCI with random Fourier features. It regresses the features of $X_i$ and $X_j$ on those of $X_S$ and tests the cross-covariance of the residuals. Its cost is linear in $n$, and its accuracy in causal discovery is close to that of KCI.
\item[dCRT.] The distilled conditional randomisation test, in the form studied by \citet{niu2024reconciling}, is a model-X p-value with an estimated conditional law. In the graph benchmarks we fit the same conditional model as for our e-values, on the normal-score scale (normal scores of all $n$ points, quadratic regression on $X_S$, Gaussian residuals), in sample on all $n$ points as in \citet{niu2024reconciling}, since a p-value needs no split, and use $T=\sum_t\hat\varepsilon_{i,t}\hat\varepsilon_{j,t}$ on that scale. Resampling the normal score of $X_i$ from the fitted Gaussian $N(\hat\mu_i(X_S),\hat\sigma_i^2)$, conditionally on $X_j$ and $X_S$ and on the fit, gives $\tilde T=\sum_t\tilde\varepsilon_t\hat\varepsilon_{j,t}$ with $\tilde\varepsilon_t$ i.i.d.\ $N(0,\hat\sigma_i^2)$, so the resampling law $N(0,\hat\sigma_i^2\sum_t\hat\varepsilon_{j,t}^2)$ is exact and no Monte Carlo is needed. In the robustness experiments (\S\ref{sec:robustcheck}, Tables~\ref{tab:robA} and~\ref{tab:robB}) the dCRT instead uses the same split and the same conditional models as the e-values (linear Gaussian regressions on the original scale, fitted on the $n_0$ training points and evaluated on the $n_1$ test points, with the residual of $X_i$ standardised by $\hat\sigma_i$), so that both procedures see the same estimated conditionals. It is the p-value counterpart of our e-values: same model-X information, different evidence measure and multiplicity correction.
\item[Calibrated e-values.] The e-values of \citet{csillag2025ppe}, without their prediction-powered correction since our data have no missing values: the data are split into batches of about 100 observations, a Fisher-$z$ p-value is computed on each batch, clipped to $[10^{-7},1]$ and mapped to an e-value by the calibrator $p\mapsto(1-p+p\log p)/\{p(\log p)^2\}$ \citep{vovk2021evalues}, and the batch e-values are multiplied. We also apply the same construction to batch GCM p-values. Both enter our pipeline exactly as our e-values do ($\min_S$, e-BH, e-Bonferroni), so the comparison isolates the CI e-value.
\item[Predictor-based e-values.] The model-X e-values of \citet{reyero2026sequential}, reimplemented from their code: a predictor of $Y$ from $(X,Z)$ (gradient boosting with the default settings of \texttt{scikit-learn}'s \texttt{GradientBoostingRegressor}: 100 trees of depth 3, learning rate 0.1, squared-error loss) is trained on the normal scores of the training half; on each batch of 10 test points its squared-error loss $q$ with the observed $X$ is compared with the losses $\tilde q_k$ obtained with 20 copies $\tilde X_k$ drawn from the estimated law of $X$ given $Z$, and the batch factor is the average over $k$ of $1+\lambda g(q,\tilde q_k)$, with $g$ the sign of $\tilde q_k-q$ or a clipped difference (coin betting); $\lambda$, and the clipping level, are chosen from their grids by the wealth accumulated on the previous batches. They use the same sample split and the same estimated conditional law of $X$ as our e-values, and the two directions are averaged.
\end{description}

\subsection{Score-based search: GES}

Greedy equivalence search \citep{chickering2002} moves between Markov equivalence classes, first adding and then removing edges, so as to maximise a decomposable score. With the BIC score of a linear Gaussian model, $\log\hat L-\tfrac{k}{2}\log n$, with $\hat L$ the maximised likelihood and $k$ the number of parameters, it is consistent for linear Gaussian data. It has no error control and is misspecified for nonlinear relations.

\subsection{Continuous optimisation: NOTEARS and successors}

NOTEARS \citep{zheng2018notears} learns a weighted adjacency matrix $W$. It minimises the least-squares loss $\frac1{2n}\|X-XW\|_F^2+\lambda\|W\|_1$ under the smooth acyclicity constraint $h(W)=\mathrm{tr}\,e^{W\circ W}-p=0$, solved by an augmented Lagrangian; edges are the entries above a threshold. NOTEARS-MLP \citep{zheng2020notearsmlp} replaces the linear model by neural networks. DAGMA \citep{bello2022dagma} uses a log-determinant constraint that is faster and more stable.

These methods are sensitive to the scale of the variables \citep{reisach2021}, so we standardise every node. They offer no error control. We use the linear NOTEARS; the nonlinear variants need PyTorch, which is not available in our computing environment.

\subsection{E-values in causal discovery}

Sequential tests of \emph{unconditional} independence by betting \citep{podkopaev2023skit} derive their validity from a symmetry of the null (exchanging pairs); no such symmetry is available for conditional independence given many sets, which is why one falls back on model-X. Model-X e-values for conditional independence exist when the conditional law of one variable given the others is known \citep{grunwald2024modelx,shaer2023modelx}. Our per-test e-value belongs to the class of \citet{grunwald2024modelx}: after the transform $U=F_{X\mid Z}(X\mid Z)$, the doubly normalised score $H_K(\cdot,V)$ of Step~3 integrates to at most one in $u$, so it is a (sub-)density of $U$ given $V$ and its mean is at most one. What we add is the treatment of a graph (edge e-values, multiplicity and the search condition), estimated conditionals, and two concrete score families.

\citet{csillag2025ppe} use e-values inside PC in a prediction-powered setting, where some variables are costly and mostly missing. They process the data in batches of $B=100$ observations, compute a Fisher-$z$ partial-correlation p-value on each batch, clip it to $[10^{-7},1]$, turn it into an e-value with a p-to-e calibrator \citep{vovk2021evalues}, rescale it to fit a labelling budget, correct it with predictions of the missing variables, and multiply the e-values across batches; PC uses each e-value to accept or reject one independence. For our purpose the approach has three limitations. Fisher-$z$ detects only partial correlation, so nonlinear dependence is missed or produces false edges, and its p-values are valid only asymptotically within each batch. Calibrating p-values into e-values is valid but loses power compared with e-values built directly as likelihood ratios. And model-X is set aside because the required conditionals ``are typically inaccessible in the context of causal discovery'' (\citealp[Sec.~3.4]{csillag2025ppe}); we instead use model-X e-values with \emph{estimated} conditionals and quantify the resulting error (\S\ref{sec:robust}). Their causal-discovery experiment uses a single six-node DAG with linear edges. We are not aware of work that combines edge-wise e-values with e-BH to control the FDR of the skeleton.

\subsection{Nonparametric e-value tests of independence}\label{app:eindep}

\begin{itemize}
\item \emph{Kernel tests.} The sequential kernelized independence test \citep{podkopaev2023skit} bets on pairs of observations with a payoff based on the HSIC witness function, and draws its validity from the symmetry of the null under exchanging the $Y$ values of two pairs. Its power depends on the choice of kernel and bandwidth, and the cost of updating the witness function grows quadratically with the number of observations.
\item \emph{Predictive tests.} \citet{podkopaev2023predictive} replace the kernel by a sequentially trained classifier that distinguishes the observed pairs from pairs with shuffled $Y$; the evidence comes from the classifier's accuracy, which requires enough data to train it.
\item \emph{Binning tests.} \citet{henzi2024rank} turn the observations into sequential ranks, which reduces independence to uniformity on the unit square, and build test martingales from the frequencies of the cells of a dyadic grid under a multinomial model, aggregating over several discretisation levels; the construction is inspired by the binary expansion test of \citet{zhang2019bet}. A histogram is a piecewise-constant estimate of the copula density: at depth $d$ it has $4^d$ cell probabilities, each estimated from few observations, and the information on the position of an observation within its cell is discarded. As \citet{neyman1937} observed for $\chi^2$-type tests, such omnibus constructions spread their power over many directions and are weak against the smooth departures that are typical of causal mechanisms.
\item \emph{Conditional independence.} Without the exchange symmetry, conditional tests fall back on model-X: the e-values of \citet{shaer2023modelx} bet with the loss of a predictor against copies of $X$ drawn from its known conditional law, \citet{grunwald2024modelx} characterise the growth-rate optimal e-value, and \citet{he2026skci} extend kernel betting to conditional independence. All assume the conditional law of $X$ given $Z$ known, or estimated well enough, for one test at a time.
\end{itemize}

The histogram-type score e-KDE of \S\ref{sec:kde} is the binning counterpart of e-Lancaster, and in our experiments it is slightly but consistently less powerful (\S\ref{sec:exhaustive}--\ref{sec:sachs}).

\subsection{e-Lancaster and the dCRT}\label{app:dcrt}

Both procedures are model-X tests with estimated conditional laws, but they differ in four respects. (i) \emph{What is measured.} The dCRT \citep{niu2024reconciling} uses a single statistic, the covariance of the residuals $\sum_t\{X_t-\hat\mu_X(Z_t)\}\{Y_t-\hat\mu_Y(Z_t)\}$, which detects dependence through the conditional means and is optimal against partially linear alternatives. e-Lancaster uses the $K^2$ moments $\hat\theta_{jl}$ of the transformed variables. The first, $\hat\theta_{11}$, is the rank-scale counterpart of the dCRT statistic; the others detect dependence in the shape of the conditional law, such as the variance or a U-shaped relation, which leaves the residual covariance at zero. (ii) \emph{How it is calibrated.} The dCRT compares its statistic with values obtained by resampling $X$ from the estimated law, and its p-value is asymptotically valid; e-Lancaster needs no resampling, because the conditional renormalisation makes it exact whenever $\hat F_{X\mid Z}$ is correct. (iii) \emph{What must be estimated well.} The double robustness of the dCRT concerns the conditional means of $X$ and $Y$; that of e-Lancaster (Theorem~\ref{thm:dr}) concerns the calibration of the whole conditional distribution functions. (iv) \emph{What is returned.} The dCRT returns a p-value, which must be combined across the graph by Bonferroni or Benjamini--Yekutieli; e-Lancaster returns an e-value, which e-BH combines under arbitrary dependence and which can be averaged across splits. The price of e-Lancaster is the sample split: with linear Gaussian data, where the residual covariance is the right statistic, the dCRT is more powerful (\S\ref{sec:exp}).

\section{Further experiments}\label{app:moreexp}

This section collects the experiments summarised in Section~\ref{sec:exp}: single tests with known conditional laws, the setting of PC-p, the consistency of the skeleton as $n$ grows, graphs with misspecified conditional models, and a graphical summary of the five- and twelve-node benchmarks.

\subsection{Single tests: robustness to estimated conditionals}\label{sec:robustcheck}

We check Theorem~\ref{thm:dr} and the worst-case bound of \S\ref{sec:robustgraph} on single tests in which the true conditionals are known, so that misspecification can be controlled.

Here $Z\in\mathbb R^2$ is Gaussian and $H_0:X\indep Y\mid Z$ holds. Both conditional laws are estimated by a Gaussian linear regression on $n_0$ training points, and the Lancaster e-value uses $n_1=800$ test points. We vary which conditional model is wrong: the mean of $X$ (quadratic), the mean of $Y$ (sine), or the noise law of $X$ (skewed). Over 300 runs per row, Table~\ref{tab:robA} reports the type-I error of the test $e\ge20$, the mean of the capped e-value, the per-observation bias $b=\E[h(U_t,V_t)\mid\mathrm{train}]-1$ of the score, averaged over the two truncation orders, so that $\E[e_t\mid\mathrm{train}]=1+\lambda b$ (estimated in each run by Monte Carlo with $2\times10^4$ fresh draws), and the implied mean $(1+\lambda b)^{n_1}$ of the uncapped e-value. The column $b$ is the median over runs of the per-run bias, whereas $(1+\lambda b)^{n_1}$ is the mean over runs of the per-run value; since $b\mapsto(1+\lambda b)^{n_1}$ is convex and steep for $n_1=800$, a few runs with a large bias (and the Monte Carlo error of $b$) make the mean much larger than the value at the median, which is why the two columns can disagree.

\begin{table}[htbp]\centering\footnotesize
\caption{Single CI test under $H_0$ with estimated conditionals, $n_1=800$ test points, 300 runs. Underlined: rejection rate more than two Monte Carlo standard errors above $0.05$ (above 0.075). dCRT: as in \citet{niu2024reconciling}, with conditionals estimated in the same way (same design, independent draws); cal.\ Fisher-$z$ e: calibrated e-value of \citet{csillag2025ppe} on all $n_0+n_1$ points. With one correct conditional model the bias vanishes as $n_0$ grows (double robustness); with both models wrong it does not.}\label{tab:robA}
\resizebox{\textwidth}{!}{\setlength{\tabcolsep}{3pt}
\begin{tabular}{llrcccccc}\toprule
& & & \multicolumn{4}{c}{e-Lancaster} & dCRT & cal.\ Fisher-$z$ e\\\cmidrule(lr){4-7}\cmidrule(lr){8-8}\cmidrule(lr){9-9}
conditional models & $n_0$ & $n_1$ & $\Pr(e\ge20)$ & $\E\min(e,660)$ & bias $b$ & $(1+\lambda b)^{n_1}$ & $\Pr(p\le0.05)$ & $\Pr(e\ge20)$\\\midrule
X correct; Y wrong mean & 100 & 800 & 0.000 & 0.50 & 0.0002 & 2.34 & \underline{0.097} & 0.000\\
 & 1000 & 800 & 0.000 & 0.79 & 0.0000 & 1.01 & 0.053 & 0.003\\
 & 10000 & 800 & 0.000 & 1.00 & 0.0000 & 1.00 & 0.053 & 0.000\\[2pt]
X wrong noise law; Y wrong mean & 100 & 800 & 0.000 & 0.63 & -0.0001 & 21.1 & \underline{0.140} & 0.000\\
 & 1000 & 800 & 0.000 & 0.88 & 0.0000 & 1.03 & 0.040 & 0.003\\
 & 10000 & 800 & 0.000 & 0.98 & 0.0000 & 1.01 & 0.067 & 0.000\\[2pt]
X wrong mean; Y correct & 100 & 800 & 0.007 & 0.78 & -0.0001 & 2.25 & \underline{0.100} & 0.000\\
 & 1000 & 800 & 0.000 & 0.98 & 0.0000 & 1.01 & 0.057 & 0.000\\
 & 10000 & 800 & 0.000 & 0.98 & 0.0000 & 1.00 & 0.060 & 0.000\\[2pt]
X and Y wrong means & 100 & 800 & 0.010 & 1.15 & 0.0021 & 30.9 & \underline{0.193} & 0.007\\
 & 1000 & 800 & 0.057 & 5.62 & 0.0025 & 3.40 & 0.067 & 0.023\\
 & 10000 & 800 & 0.050 & 5.21 & 0.0026 & 3.00 & \underline{0.103} & 0.000\\[2pt]
\bottomrule\end{tabular}
}
\end{table}

One correct model suffices. When the conditional of $X$ is correct, or when it is wrong but that of $Y$ is correct, the bias $b$ vanishes as $n_0$ grows and the e-value has mean one. This holds even though the other model is misspecified, and even with $n_1=800$ test points: this is the double robustness of Theorem~\ref{thm:dr}.

Two wrong models do not. When both means are misspecified, $b\approx0.0025$ does not decrease with $n_0$, the mean of the capped e-value is about 5.5, and the type-I error is 0.050--0.057 at $n_0\ge1000$, at the level of the test $e\ge20$ but no longer far below it. The bias is amplified by the $n_1$ factors of the product, as predicted.

The dCRT of \citet{niu2024reconciling}, computed from conditionals estimated in the same way, is also doubly robust in the limit: with one correct model its rejection rate approaches 0.05 as $n_0$ grows (0.053--0.060 at $n_0=10^4$). It is less accurate with small training samples (0.097--0.140 at $n_0=100$), and with both models wrong it stays above the level for every $n_0$ (0.067--0.193). The calibrated Fisher-$z$ e-value of \citet{csillag2025ppe} never rejects in these scenarios (at most 0.023): by the symmetry of $Z_1$, the quadratic and sine effects create no partial correlation, so a linear test is not misled here, but for the same reason it would have no power against such dependence.

The total-variation bound is valid but conservative. In all rows the observed error is below $0.05+\tau$, but $\tau$ is close to one, so Proposition~\ref{thm:robust} alone would not predict the good behaviour of the first three scenarios. Theorem~\ref{thm:dr} does.

For a score normalised in $u$ only, clipping creates a first-order term $\beta_1$ in Theorem~\ref{thm:dr}, weighted by the normalisation defect $\kappa_h$. For the doubly normalised score of Step~3 the defect is removed by construction, whether or not the floor is active. We checked this on the Lancaster scores fitted in the scenarios of Table~\ref{tab:robA} (40 fits per row, $K\in\{1,4\}$, $n_0\in\{100,1000,10^4\}$). With $K=4$ the floor is active in almost every fit at $n_0=100$ and in 5--25\% of the fits at $n_0=1000$; with $K=1$ never. In every fit the largest deviation of a row or column mean of $H$ from one is below $10^{-10}$, and the first-order term $\beta_1$, computed with the true law of $U$, is below $10^{-11}$. The remaining bias $\beta$, estimated with $2\times10^5$ fresh test points, is of the order of the Monte Carlo error when one model is correct (at most $10^{-3}$ for $n_0\ge1000$); with both means wrong it is $5\times10^{-3}$ for $K=4$ and does not decrease with $n_0$, the second-order term of the theorem.

Table~\ref{tab:robncp} repeats the single-test check for e-NCP, over 300 runs with $n_1=800$, with the network trained with and without the centring of \S\ref{sec:ncp}; in both cases the fitted score is doubly normalised on the cells before betting. With one correct conditional model both versions have capped mean 1.00--1.01 at $n_0=10^4$ and reject at most once in 300 runs, as Theorem~\ref{thm:dr} predicts for a doubly normalised score: once the score is doubly normalised, centring during training is no longer needed for double robustness. With both models wrong both versions are inflated (capped means 1.3--2.0), as for the other scores.

\begin{table}[htbp]\centering\footnotesize
\caption{Single CI test under $H_0$ with e-NCP, $n_1=800$, 300 runs: network trained without and with centring, both doubly normalised.}\label{tab:robncp}
\begin{tabular}{lrcccc}\toprule
& & \multicolumn{2}{c}{uncentred training} & \multicolumn{2}{c}{centred training (default)}\\
\cmidrule(lr){3-4}\cmidrule(lr){5-6}
conditional models & $n_0$ & $\Pr(e\ge20)$ & $\E\min(e,660)$ & $\Pr(e\ge20)$ & $\E\min(e,660)$\\\midrule
X correct; Y wrong mean & 1000 & 0.003 & 1.08 & 0.003 & 1.07\\
X correct; Y wrong mean & 10000 & 0.000 & 1.00 & 0.000 & 1.00\\
X wrong mean; Y correct & 1000 & 0.000 & 1.01 & 0.003 & 1.03\\
X wrong mean; Y correct & 10000 & 0.000 & 1.01 & 0.000 & 1.00\\
X and Y wrong means & 1000 & 0.010 & 1.64 & 0.007 & 1.97\\
X and Y wrong means & 10000 & 0.000 & 1.27 & 0.000 & 1.57\\
\bottomrule\end{tabular}

\end{table}

Table~\ref{tab:robkde} repeats the check for the kernel score of \S\ref{sec:kde}, with and without Sinkhorn scaling. Renormalised in $u$ only, the kernel score is valid when the model for $X$ is correct, but a misspecified model for $X$ alone gives a type-I error of about 0.5 and a capped mean near 190, even though the model for $Y$ is correct: this is the first-order term $\beta_1$ of Theorem~\ref{thm:dr}, which is not multiplied by the error of $V$. After Sinkhorn scaling the same scenario gives no rejection and a mean of 0.93--1.01, as Theorem~\ref{thm:dr} predicts for a doubly normalised score; with both models wrong the mean is inflated (1.5--2.7), as for the other scores.

\begin{table}[htbp]\centering\footnotesize
\caption{Single CI test under $H_0$ with the kernel score, $n_1=800$, 300 runs: renormalised in $u$ only, and Sinkhorn-scaled (e-KDE). Underlined: rejection rate above 0.075.}\label{tab:robkde}
\begin{tabular}{lrcccc}\toprule
& & \multicolumn{2}{c}{renormalised in $u$ only} & \multicolumn{2}{c}{Sinkhorn-scaled (e-KDE)}\\
\cmidrule(lr){3-4}\cmidrule(lr){5-6}
conditional models & $n_0$ & $\Pr(e\ge20)$ & $\E\min(e,660)$ & $\Pr(e\ge20)$ & $\E\min(e,660)$\\\midrule
X correct; Y wrong mean & 1000 & 0.027 & 3.68 & 0.007 & 1.20\\
X correct; Y wrong mean & 10000 & 0.007 & 1.02 & 0.000 & 1.02\\
X wrong mean; Y correct & 1000 & \underline{0.487} & 186.93 & 0.000 & 0.93\\
X wrong mean; Y correct & 10000 & \underline{0.673} & 197.98 & 0.000 & 1.01\\
X and Y wrong means & 1000 & \underline{0.520} & 189.42 & 0.013 & 2.66\\
X and Y wrong means & 10000 & \underline{0.690} & 223.57 & 0.000 & 1.51\\
\bottomrule\end{tabular}

\end{table}

\subsection{The setting of PC-p}\label{sec:ssv}

To compare with PC-p \citep{strobl2019pcp} on its own ground, we reproduce its low-dimensional simulation from the authors' MATLAB code. The DAGs have $p=20$ nodes, and each edge $i\to j$ ($i<j$) is present with probability $2/(p-1)$, about 20 edges on average, with weights $\pm U(0.1,1)$. The data are linear Gaussian, with root variables $N(0,1)$ and noise standard deviations drawn from $U(0,1)$, and $n=1000$; PC uses level $\alpha=0.01$, maximal depth 10 and the Gaussian (Fisher-$z$) CI test.
We add a second scenario with the same graphs and weights but nonlinear edges, drawn from $\{x,(x^2-1)/\sqrt2,\tanh2x,\sin2x\}$ and applied to the standardised parent. PC-p is reproduced on the skeleton as $\max_Sp$ with Benjamini--Yekutieli at $q=0.1$, with both Fisher-$z$ and RCIT. All CI tests use the same level-wise PC-stable search; for e-NCP, all the tests of a level are trained in one batch. We use 30 runs per scenario.

\begin{table}[htbp]\centering\footnotesize
\caption{The PC-p setting: $p=20$, about 20 edges, $n=1000$, PC-stable with $\alpha=0.01$ and depth up to 10, 30 runs. $q=0.1$ (BH, BY, e-BH) and $\alpha=0.05$ (Bonferroni, e-Bonferroni). Underlined: FDR above $q$. Time per run is for the nonlinear scenario.}\label{tab:ssv}
\setlength{\tabcolsep}{3pt}
\begin{tabular}{lccccccccr}\toprule
& \multicolumn{4}{c}{linear Gaussian (as in PC-p)} & \multicolumn{4}{c}{same graphs, nonlinear edges} & \\
\cmidrule(lr){2-5}\cmidrule(lr){6-9}
method & FDR & power & SHD & FWER & FDR & power & SHD & FWER & s/run\\\midrule
PC, Fisher-$z$ ($\alpha=0.01$) & 0.019 & 0.84 & 3.50 & 0.23 & \underline{0.169} & 0.65 & 9.67 & 0.93 & 0.0\\
PC-p: Fisher-$z$ + BY & 0.014 & 0.81 & 4.03 & 0.17 & \underline{0.143} & 0.62 & 9.83 & 0.80 & 0.0\\
Fisher-$z$ + BH (PC-fdr) & 0.019 & 0.84 & 3.57 & 0.23 & \underline{0.164} & 0.65 & 9.63 & 0.90 & 0.0\\
Fisher-$z$ + Bonferroni & 0.010 & 0.79 & 4.30 & 0.13 & \underline{0.128} & 0.60 & 9.83 & 0.80 & 0.0\\[2pt]
PC-p: RCIT + BY & 0.013 & 0.72 & 5.77 & 0.13 & 0.006 & 0.69 & 6.23 & 0.07 & 142.4\\
RCIT + BH (PC-fdr) & 0.019 & 0.77 & 4.93 & 0.23 & 0.012 & 0.75 & 5.10 & 0.17 & 142.4\\
RCIT + Bonferroni & 0.012 & 0.69 & 6.43 & 0.13 & 0.004 & 0.64 & 7.13 & 0.03 & 142.4\\[2pt]
calibrated Fisher-$z$ e + e-BH & 0.011 & 0.73 & 5.53 & 0.13 & \underline{0.102} & 0.57 & 10.00 & 0.67 & 0.4\\
calibrated Fisher-$z$ e + e-Bonferroni & 0.013 & 0.68 & 6.50 & 0.13 & 0.089 & 0.52 & 10.67 & 0.63 & 0.4\\
calibrated GCM e + e-BH & 0.012 & 0.73 & 5.53 & 0.13 & 0.044 & 0.51 & 10.20 & 0.40 & 0.6\\
calibrated GCM e + e-Bonferroni & 0.013 & 0.68 & 6.63 & 0.13 & 0.038 & 0.47 & 10.90 & 0.33 & 0.6\\[2pt]
dCRT + BH & 0.019 & 0.84 & 3.57 & 0.27 & \underline{0.168} & 0.63 & 10.07 & 0.93 & 0.2\\
dCRT + BY & 0.012 & 0.81 & 4.00 & 0.17 & \underline{0.146} & 0.60 & 10.07 & 0.90 & 0.2\\
dCRT + Bonferroni & 0.012 & 0.80 & 4.30 & 0.17 & \underline{0.122} & 0.59 & 9.87 & 0.87 & 0.2\\[2pt]
PC, RL coin-bet e + e-BH & 0.005 & 0.60 & 8.17 & 0.07 & 0.006 & 0.75 & 5.07 & 0.10 & 58.4\\
PC, RL coin-bet e + e-Bonferroni & 0.006 & 0.55 & 9.10 & \underline{0.07} & 0.004 & 0.70 & 6.00 & \underline{0.07} & 58.4\\[2pt]
\textbf{e-Lancaster + e-BH} & 0.013 & 0.70 & 6.13 & 0.17 & 0.058 & 0.73 & 6.27 & 0.63 & 2.8\\
\textbf{e-Lancaster + e-Bonferroni} & 0.008 & 0.63 & 7.43 & 0.10 & 0.037 & 0.68 & 7.03 & 0.40 & 2.8\\
\textbf{e-NCP + e-BH} & 0.011 & 0.69 & 6.37 & 0.13 & 0.056 & 0.74 & 6.17 & 0.57 & 62.1\\
\textbf{e-NCP + e-Bonferroni} & 0.006 & 0.64 & 7.37 & 0.07 & 0.040 & 0.68 & 7.00 & 0.43 & 62.1\\
\textbf{e-KDE + e-BH} & 0.011 & 0.66 & 6.93 & 0.13 & 0.053 & 0.70 & 6.73 & 0.57 & 2.9\\
\textbf{e-KDE + e-Bonferroni} & 0.006 & 0.60 & 7.97 & 0.07 & 0.038 & 0.66 & 7.43 & 0.43 & 2.9\\
\textbf{e-mix + e-BH} & 0.012 & 0.70 & 6.17 & 0.17 & 0.062 & 0.74 & 6.20 & 0.63 & 14.5\\
\textbf{e-mix + e-Bonferroni} & 0.006 & 0.64 & 7.30 & 0.07 & 0.040 & 0.68 & 6.97 & 0.43 & 14.5\\[2pt]
GES (BIC) & \underline{0.156} & 0.95 & 4.90 & 0.90 & \underline{0.295} & 0.74 & 11.87 & 1.00 & 0.3\\
NOTEARS (linear) & \underline{0.260} & 0.72 & 10.73 & 1.00 & \underline{0.188} & 0.42 & 13.53 & 0.90 & 0.8\\
\bottomrule\end{tabular}

\end{table}

With linear Gaussian data, the original PC-p setting, every method that controls an error rate does so, and the correctly specified Fisher-$z$ test is the most powerful: PC-p with Fisher-$z$ has power 0.81 and SHD 4.0. The e-value methods have FDR about 0.01 and power about 0.70; they pay for the sample split and the nonparametric score. GES and NOTEARS exceed the FDR level (0.16 and 0.26).

With nonlinear edges the Gaussian test breaks down: PC-p with Fisher-$z$ has FDR 0.14, above $q$, and power 0.62. With RCIT, PC-p is accurate (FDR 0.006) but expensive (142 s per run). The e-value methods keep the FDR below $q$ (0.053--0.062) with power 0.70--0.74 and SHD 6.2--6.7, the same SHD as PC-p with RCIT at about 1/50 of its cost (e-Lancaster, 2.8 s). RCIT with plain BH has the lowest SHD (5.1), together with the predictor-based e-values (5.1), which also have the highest power (0.75) and the lowest FWER under PC-stable (0.07--0.10), at about 58\,s per run; with linear Gaussian data they are the least powerful of the e-values (0.60). e-KDE behaves like the other e-values, with slightly lower power (FDR 0.053, power 0.70, SHD 6.7 with nonlinear edges; power 0.66 with linear ones).

Among the new baselines, with linear Gaussian data the dCRT behaves like Fisher-$z$ (with BY: FDR 0.012, power 0.81), and the calibrated e-values are slightly more powerful than ours (0.73 against 0.70). With nonlinear edges both break down or lose power: the dCRT exceeds the FDR level with BH and with BY (0.168 and 0.146), calibrated Fisher-$z$ e-values reach FDR 0.102 with power 0.57, and calibrated GCM e-values keep the FDR (0.044) but have power 0.51 and SHD 10.2, against 0.74 and 6.2 for our e-values.

As in \S\ref{sec:propagation}, e-Bonferroni does not control the FWER under the adaptive PC search in the nonlinear scenario (0.40--0.47). The estimated conditionals and the adaptive search both contribute; the exhaustive search of \S\ref{sec:exhaustive} is infeasible here ($p=20$, unbounded in-degree).

\subsection{Consistency: exact recovery as \texorpdfstring{$n$}{n} grows}\label{sec:consistency-exp}

We check Theorem~\ref{thm:consistency} on random DAGs with 8 nodes, 8 edges and in-degree at most 2, with mixed nonlinear edges as in \S\ref{sec:exhaustive}. All sets with $|S|\le2$ are examined, edges are selected by e-Bonferroni (or Bonferroni) at level $\alpha_n=1/n$, and $n$ ranges from 250 to 8000, with 50 runs per value. The e-Lancaster e-values are computed with two conditional models: the quadratic model of the other experiments, which cannot represent the sine and $\tanh$ mechanisms, and additive cubic splines with Gaussian errors, which are correctly specified for each variable given its parents. For comparison we run the dCRT with the spline model and Fisher-$z$, both with Bonferroni.

\begin{figure}[htbp]\centering
\includegraphics[width=\textwidth]{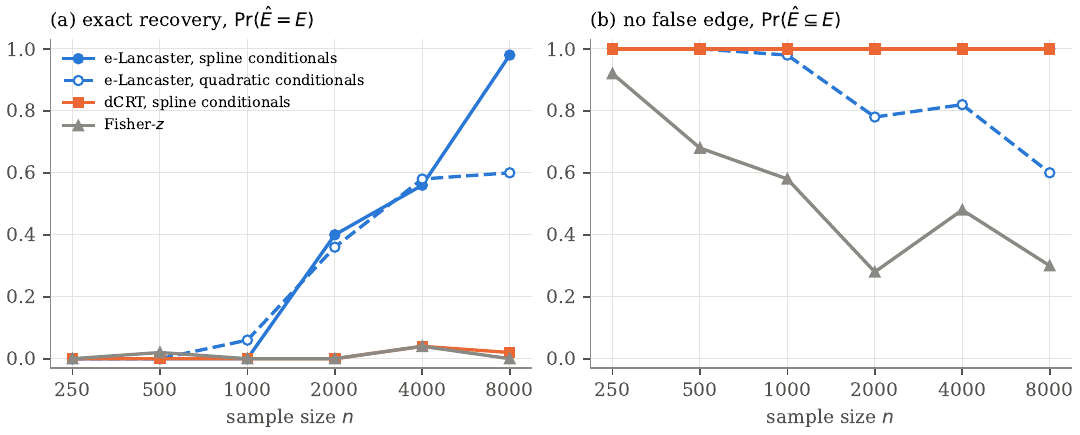}
\caption{Exact recovery of the skeleton as $n$ grows: 8-node DAGs with nonlinear edges, exhaustive search with $|S|\le2$, e-Bonferroni or Bonferroni at $\alpha_n=1/n$, 50 runs per $n$. In (b) the lines of e-Lancaster with spline conditionals and of the dCRT coincide at one.}\label{fig:consistency}
\end{figure}

With a consistent conditional model, the skeleton is recovered. e-Lancaster with spline conditionals never selects a false edge (at every $n$), and the probability of exact recovery rises from 0 at $n\le1000$ to 0.40 at $n=2000$, 0.56 at $n=4000$ and 0.98 at $n=8000$, with power 1.00. This is the behaviour predicted by Theorem~\ref{thm:consistency}. Averaging over $\lambda$, as in the theorem, gives the same results as $\lambda=\frac12$ (exact recovery 0.96 at $n=8000$).

With both conditional models wrong, false edges appear as $n$ grows. With the quadratic model, the probability of no false edge falls from 1.00 at $n\le500$ to about 0.8 at $n=2000$--4000 and 0.60 at $n=8000$, although power reaches 1.00; exact recovery is then capped by the false edges (0.60 at $n=8000$, against 0.98 with splines). This is assumption (C1) failing: for the separating tests of edges with sine or $\tanh$ mechanisms both models are misspecified, the bias of Theorem~\ref{thm:dr} does not vanish, and the product over $n_1$ test points amplifies it.

Mean-based and linear tests are not consistent here. The dCRT with the same spline models never selects a false edge, but its power stops at about 0.72, because the residual covariance does not detect the non-monotone (quadratic) edges; it recovers the skeleton exactly in at most 4\% of the runs. Fisher-$z$ is both misspecified and blind to these edges: it never recovers the skeleton and includes a false edge in 50--70\% of the runs at large $n$.

A learned conditional model is enough. The spline model is correctly specified by construction. To check that consistency does not require knowing the form of the mechanisms, we replace it by a \emph{neural location model}: the conditional mean of each variable given the conditioning set is fitted on the training half by a multilayer perceptron (two hidden layers of width 32, 600 Adam steps, all the regressions of a graph trained in one batch), and $F_{X\mid Z}$ is estimated by the empirical distribution function of the training residuals, shifted by the fitted mean. This model is consistent for the additive-noise mechanisms used here, but nothing about their form is supplied. With the same graphs and seeds (the first 20 runs), e-Lancaster never selects a false edge at any $n$, and the probability of exact recovery rises to 0.50 at $n=4000$ and 1.00 at $n=8000$ (Table~\ref{tab:consmlp}). Its power is slightly below that of the spline model at small $n$, the price of a more flexible fit on half of the data.

\begin{table}[htbp]\centering\footnotesize
\caption{Exact recovery of the skeleton by e-Lancaster with three conditional models: the setting of Figure~\ref{fig:consistency} (8-node DAGs, nonlinear edges, $|S|\le2$, e-Bonferroni at $\alpha_n=1/n$). The neural location model uses the same graphs and seeds as the first 20 runs of the other two and was run for $n\ge500$ only, so the column $n=250$ of Figure~\ref{fig:consistency} is omitted; the last column gives the number of runs per $n$. Underlined: a false edge in more than 5\% of the runs.}\label{tab:consmlp}
\begin{tabular}{lcccccc}\toprule
 & \multicolumn{5}{c}{$n$} & \\\cmidrule(lr){2-6}
conditional model & 500 & 1000 & 2000 & 4000 & 8000 & runs\\\midrule
\multicolumn{7}{l}{\emph{probability of exact recovery}}\\
quadratic & 0.00 & 0.06 & 0.36 & 0.58 & 0.60 & 50\\
additive splines & 0.00 & 0.00 & 0.40 & 0.56 & 0.98 & 50\\
neural location model & 0.00 & 0.00 & 0.20 & 0.50 & \textbf{1.00} & 20\\[2pt]
\multicolumn{7}{l}{\emph{probability of no false edge}}\\
quadratic & 1.00 & 0.98 & \underline{0.78} & \underline{0.82} & \underline{0.60} & \\
additive splines & 1.00 & 1.00 & 1.00 & 1.00 & 1.00 & \\
neural location model & 1.00 & 1.00 & 1.00 & 1.00 & 1.00 & \\[2pt]
\multicolumn{7}{l}{\emph{power}}\\
quadratic & 0.59 & 0.78 & 0.92 & 0.96 & 1.00 & \\
additive splines & 0.51 & 0.72 & 0.89 & 0.94 & 1.00 & \\
neural location model & 0.40 & 0.67 & 0.86 & 0.92 & 1.00 & \\
\bottomrule\end{tabular}

\end{table}

\subsection{Graphs with misspecified conditional models}\label{sec:robustgraphexp}

Random eight-node DAGs (10 edges, in-degree at most 3) are analysed by exhaustive search with $|S|\le3$. All conditionals are estimated by Gaussian linear regressions, and the e-values are doubly normalised Lancaster e-values (the code averages the two orderings of the pair, but reuses for the second the transposed fit of the first, so that the two e-values coincide); we use 60 runs per row. With linear Gaussian mechanisms every conditional model is correct, and the bound of Proposition~\ref{thm:robust} can be computed exactly from the population covariance. With quadratic and $\tanh$ mechanisms, both conditional models of a separating test are typically wrong.

\begin{table}[htbp]\centering\footnotesize
\caption{Eight-node DAGs, exhaustive search, Gaussian linear conditional models, $q=0.1$, $\alpha=0.05$, 60 runs. The bound of Proposition~\ref{thm:robust} is computed exactly for linear Gaussian mechanisms; it is not available (--) for nonlinear ones. Underlined: FDR above $q$, or FWER above $\alpha$. dCRT: as in \citet{niu2024reconciling}, with conditionals estimated in the same way (same design, independent draws; max$_S$ p, BH and Bonferroni); cal.\ Fisher-$z$ e: calibrated e-values of \citet{csillag2025ppe} on all $n_0+n_1$ points (min$_S$ e, e-BH and e-Bonferroni).}\label{tab:robB}
\resizebox{\textwidth}{!}{\setlength{\tabcolsep}{2.5pt}
\begin{tabular}{lrrcccccccccc}\toprule
& & & \multicolumn{4}{c}{e-Lancaster} & \multicolumn{3}{c}{dCRT} & \multicolumn{3}{c}{cal.\ Fisher-$z$ e}\\\cmidrule(lr){4-7}\cmidrule(lr){8-10}\cmidrule(lr){11-13}
mechanisms & $n_0$ & $n_1$ & FDR & bound & FWER & power & FDR & FWER & power & FDR & FWER & power\\\midrule
linear (correct) & 500 & 500 & 0.000 & 28.1 & 0.000 & 0.77 & 0.002 & 0.000 & 0.83 & 0.000 & 0.000 & 0.79\\
 & 500 & 100 & 0.000 & 14.2 & 0.000 & 0.42 & 0.004 & 0.000 & 0.63 & 0.000 & 0.000 & 0.74\\
 & 5000 & 500 & 0.000 & 9.8 & 0.000 & 0.78 & 0.005 & 0.000 & 0.83 & 0.000 & 0.000 & 0.83\\
 & 5000 & 100 & 0.000 & 4.6 & 0.000 & 0.43 & 0.003 & 0.000 & 0.63 & 0.000 & 0.000 & 0.82\\
nonlinear (wrong) & 500 & 500 & \underline{0.145} & -- & \underline{0.667} & 0.90 & \underline{0.190} & \underline{0.567} & 0.57 & \underline{0.136} & \underline{0.550} & 0.57\\
 & 500 & 100 & 0.065 & -- & \underline{0.250} & 0.46 & \underline{0.169} & \underline{0.367} & 0.32 & \underline{0.180} & \underline{0.583} & 0.48\\
 & 5000 & 500 & \underline{0.140} & -- & \underline{0.650} & 0.92 & \underline{0.247} & \underline{0.700} & 0.54 & \underline{0.244} & \underline{0.767} & 0.59\\
 & 5000 & 100 & 0.083 & -- & \underline{0.217} & 0.51 & \underline{0.131} & \underline{0.283} & 0.39 & \underline{0.169} & \underline{0.633} & 0.64\\
\bottomrule\end{tabular}
}
\end{table}

With correct conditional models no false edge is ever selected, although the total-variation bound is far above one (4.6--28). The bound sums worst-case distances over all non-edges and is very conservative, whereas Theorem~\ref{thm:dr} correctly predicts no inflation.

With both conditional models wrong, the FDR \emph{exceeds} $q$: 0.14 to 0.15 at $n_1=500$. The excess grows with the number of test points (0.07--0.08 at $n_1=100$) and does not shrink with more training data ($n_0=5000$). This is the behaviour predicted by Theorem~\ref{cor:dr} under misspecification. In the twelve-node experiments the conditionals are estimated with a more flexible model (normal scores and quadratic regressions), and the FDR stays below $q$.

On the same graphs, with linear mechanisms the dCRT and the calibrated Fisher-$z$ e-values are also accurate (FDR at most 0.005, no false edge with Bonferroni or e-Bonferroni) and more powerful when there are few test points (0.63--0.82 against 0.42--0.43 at $n_1=100$); the calibrated e-values use all $n_0+n_1$ points, the dCRT and e-Lancaster only the $n_1$ test points. With nonlinear mechanisms their FDR is higher than that of e-Lancaster in all rows but one (0.13--0.25 against 0.07--0.15; the calibrated e-values have 0.136 against 0.145 at $n_0=n_1=500$), their FWER is similarly inflated (0.28--0.77 against 0.22--0.67), and at $n_1=500$ their power is much lower (0.54--0.59 against 0.90--0.92). The dCRT uses the same misspecified conditional model as e-Lancaster, and the calibrated e-values rely on a linear test; neither is protected when both conditional models are wrong.

The practical message is that validity with estimated conditionals rests on estimating the conditional distribution functions well enough for at least one variable of each separating test. When this is in doubt, flexible conditional-density estimators and a smaller test fraction should be used.

\subsection{FDR against power}

\begin{figure}[htbp]\centering
\includegraphics[width=\textwidth]{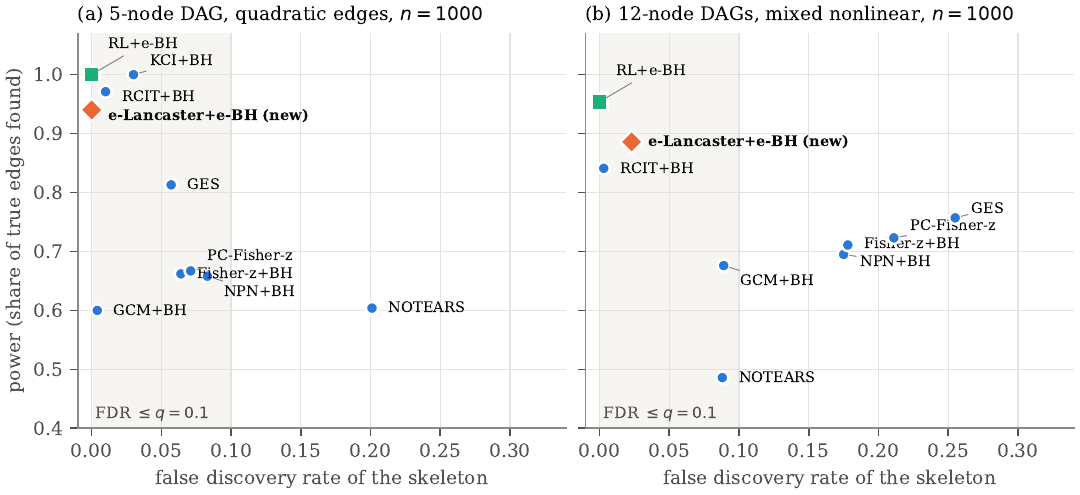}
\caption{FDR against power at $n=1000$; the shaded band is FDR $\le q=0.1$ and the top left corner is best. (a) Five-node DAG with quadratic edges. (b) Random twelve-node DAGs with mixed nonlinear edges. Methods built for linear models lose both power and FDR control. The diamond marks e-Lancaster.}\label{fig:graph}
\end{figure}

\section{Results with \texorpdfstring{$n=500$}{n=500}}\label{app:n500}

This section repeats the five-node and the PC-stable twelve-node experiments with $n=500$ (Tables~\ref{tab:g5n500} and~\ref{tab:g12n500}); the set-up and the layout of the tables are those of the main text.

\begin{table}[htbp]\centering\footnotesize
\caption{Five-node DAG, $n=500$, all conditioning sets, 200 runs per scenario; layout as in Table~\ref{tab:g5}.}\label{tab:g5n500}
\resizebox{\textwidth}{!}{\setlength{\tabcolsep}{3pt}
\begin{tabular}{lccccccccr}\toprule
& \multicolumn{4}{c}{monotone (Gaussian copula)} & \multicolumn{4}{c}{quadratic edges} & \\
\cmidrule(lr){2-5}\cmidrule(lr){6-9}
method & FDR (s.e.) & power & SHD & FWER & FDR (s.e.) & power & SHD & FWER & s/run\\\midrule
PC, Fisher-$z$, $\alpha=0.05$ (no correction) & \underline{0.101 (0.006)} & 1.00 & 0.62 & 0.58 & 0.041 (0.006) & 0.64 & 1.98 & 0.17 & 0.01\\
PC, Fisher-$z$ + BH & \underline{0.110 (0.006)} & 1.00 & 0.69 & 0.61 & 0.035 (0.006) & 0.64 & 1.97 & 0.14 & 0.01\\
PC, nonparanormal + BH & 0.014 (0.003) & 0.99 & 0.11 & 0.08 & 0.036 (0.007) & 0.61 & 2.10 & 0.14 & 0.01\\
PC, GCM + BH & 0.015 (0.004) & 0.99 & 0.12 & 0.09 & 0.005 (0.002) & 0.60 & 2.02 & 0.02 & 0.03\\
PC, dCRT + BH & 0.014 (0.003) & 0.99 & 0.11 & 0.08 & 0.005 (0.002) & 0.60 & 2.02 & 0.02 & 0.15\\
PC, dCRT + Bonferroni & 0.000 (0.000) & 0.99 & 0.07 & 0.00 & 0.001 (0.001) & 0.60 & 2.00 & 0.01 & 0.15\\[2pt]
PC, calibrated Fisher-$z$ e + e-BH & 0.014 (0.004) & 0.95 & 0.32 & 0.08 & 0.004 (0.002) & 0.63 & 1.86 & 0.01 & 0.19\\
PC, calibrated Fisher-$z$ e + e-Bonferroni & 0.007 (0.003) & 0.87 & 0.70 & 0.04 & 0.000 (0.000) & 0.62 & 1.92 & 0.00 & 0.19\\
PC, calibrated GCM e + e-BH & 0.001 (0.001) & 0.94 & 0.33 & 0.01 & 0.000 (0.000) & 0.60 & 2.00 & 0.00 & 0.31\\
PC, calibrated GCM e + e-Bonferroni & 0.000 (0.000) & 0.89 & 0.57 & 0.00 & 0.000 (0.000) & 0.60 & 2.00 & 0.00 & 0.31\\[2pt]
PC, RCIT + BH & 0.004 (0.002) & 0.82 & 0.90 & 0.02 & 0.005 (0.002) & 0.92 & 0.41 & 0.03 & 1.48\\
PC, KCI + BH & 0.019 (0.004) & 0.95 & 0.34 & 0.10 & 0.030 (0.005) & 1.00 & 0.18 & 0.17 & 73.59\\
PC, KCI + Bonferroni & 0.003 (0.002) & 0.88 & 0.59 & 0.01 & 0.002 (0.001) & 1.00 & 0.01 & 0.01 & 73.59\\[2pt]
GES (BIC score) & \underline{0.145 (0.007)} & 1.00 & 0.92 & 0.75 & 0.050 (0.006) & 0.81 & 1.20 & 0.24 & 0.01\\
NOTEARS (linear) & 0.005 (0.003) & 0.66 & 1.71 & 0.01 & \underline{0.179 (0.008)} & 0.61 & 2.67 & 0.72 & 0.10\\[2pt]
PC, RL coin-bet e + e-BH & 0.000 (0.000) & 0.77 & 1.16 & 0.00 & 0.003 (0.001) & 0.98 & 0.10 & 0.01 & 10.20\\
PC, RL coin-bet e + e-Bonferroni & 0.000 (0.000) & 0.68 & 1.61 & 0.00 & 0.000 (0.000) & 0.92 & 0.42 & 0.00 & 10.20\\[2pt]
\textbf{PC, e-Lancaster + e-BH} & 0.000 (0.000) & 0.90 & 0.51 & 0.00 & 0.000 (0.000) & 0.84 & 0.80 & 0.00 & 0.60\\
\textbf{PC, e-Lancaster + e-Bonferroni} & 0.000 (0.000) & 0.83 & 0.88 & 0.00 & 0.000 (0.000) & 0.82 & 0.89 & 0.00 & 0.60\\
\textbf{PC, e-NCP + e-BH} & 0.000 (0.000) & 0.88 & 0.60 & 0.00 & 0.001 (0.001) & 0.86 & 0.69 & 0.01 & 80.10\\
\textbf{PC, e-NCP + e-Bonferroni} & 0.000 (0.000) & 0.82 & 0.91 & 0.00 & 0.000 (0.000) & 0.82 & 0.89 & 0.00 & 80.10\\
\textbf{PC, e-KDE + e-BH} & 0.001 (0.001) & 0.85 & 0.76 & 0.01 & 0.000 (0.000) & 0.83 & 0.86 & 0.00 & 1.60\\
\textbf{PC, e-KDE + e-Bonferroni} & 0.000 (0.000) & 0.80 & 1.00 & 0.00 & 0.000 (0.000) & 0.80 & 0.98 & 0.00 & 1.60\\
\textbf{PC, e-mix + e-BH} & 0.000 (0.000) & 0.90 & 0.53 & 0.00 & 0.001 (0.001) & 0.86 & 0.71 & 0.01 & 81.10\\
\textbf{PC, e-mix + e-Bonferroni} & 0.000 (0.000) & 0.82 & 0.90 & 0.00 & 0.000 (0.000) & 0.82 & 0.88 & 0.00 & 81.10\\
\bottomrule\end{tabular}
}
\end{table}

\begin{table}[htbp]\centering\footnotesize
\caption{Random twelve-node DAGs, $n=500$, PC-stable with $|S|\le3$, 100 runs.}\label{tab:g12n500}
\setlength{\tabcolsep}{3pt}
\begin{tabular}{lccccccccr}\toprule
& \multicolumn{4}{c}{linear Gaussian (control)} & \multicolumn{4}{c}{mixed nonlinear edges} & \\
\cmidrule(lr){2-5}\cmidrule(lr){6-9}
method & FDR & power & SHD & FWER & FDR & power & SHD & FWER & s/run\\\midrule
PC, Fisher-$z$, $\alpha=0.05$ (no correction) & 0.029 & 0.92 & 1.56 & 0.29 & \underline{0.188} & 0.68 & 6.74 & 0.93 & 0.03\\
PC, Fisher-$z$ + BH & 0.018 & 0.90 & 1.64 & 0.19 & \underline{0.150} & 0.65 & 6.55 & 0.85 & 0.03\\
PC, Fisher-$z$ + Bonferroni & 0.011 & 0.86 & 2.05 & \underline{0.12} & 0.094 & 0.58 & 6.73 & \underline{0.59} & 0.03\\[2pt]
PC, nonparanormal + BH & 0.017 & 0.90 & 1.64 & 0.18 & \underline{0.142} & 0.64 & 6.62 & 0.81 & 0.03\\
PC, nonparanormal + Bonferroni & 0.011 & 0.86 & 2.04 & \underline{0.12} & 0.085 & 0.57 & 6.76 & \underline{0.53} & 0.03\\[2pt]
PC, GCM + BH & 0.020 & 0.90 & 1.64 & 0.21 & 0.068 & 0.62 & 5.98 & 0.48 & 0.07\\
PC, GCM + Bonferroni & 0.012 & 0.86 & 2.09 & \underline{0.13} & 0.030 & 0.56 & 6.48 & \underline{0.23} & 0.07\\[2pt]
PC, dCRT + BH & 0.017 & 0.90 & 1.62 & 0.17 & \underline{0.114} & 0.64 & 6.30 & 0.68 & 0.12\\
PC, dCRT + Bonferroni & 0.011 & 0.86 & 2.05 & \underline{0.12} & 0.067 & 0.57 & 6.56 & \underline{0.44} & 0.12\\[2pt]
PC, calibrated Fisher-$z$ e + e-BH & 0.019 & 0.83 & 2.65 & 0.19 & 0.067 & 0.55 & 6.87 & 0.46 & 0.19\\
PC, calibrated Fisher-$z$ e + e-Bonferroni & 0.014 & 0.78 & 3.22 & \underline{0.14} & 0.051 & 0.50 & 7.37 & \underline{0.32} & 0.19\\
PC, calibrated GCM e + e-BH & 0.016 & 0.82 & 2.70 & 0.17 & 0.022 & 0.53 & 6.78 & 0.17 & 0.30\\
PC, calibrated GCM e + e-Bonferroni & 0.013 & 0.77 & 3.32 & \underline{0.13} & 0.011 & 0.49 & 7.18 & \underline{0.09} & 0.30\\[2pt]
PC, RCIT + BH & 0.019 & 0.84 & 2.51 & 0.20 & 0.001 & 0.71 & 4.06 & 0.01 & 5.65\\
PC, RCIT + Bonferroni & 0.008 & 0.74 & 3.75 & \underline{0.08} & 0.000 & 0.55 & 6.29 & 0.00 & 5.65\\[2pt]
GES (BIC score) & \underline{0.145} & 0.97 & 3.09 & 0.78 & \underline{0.267} & 0.72 & 7.77 & 0.97 & 0.14\\
NOTEARS (linear) & \underline{0.158} & 0.89 & 4.04 & 0.94 & 0.084 & 0.48 & 8.02 & 0.49 & 0.51\\[2pt]
PC, RL coin-bet e + e-BH & 0.010 & 0.67 & 4.78 & 0.09 & 0.000 & 0.77 & 3.25 & 0.00 & 18.60\\
PC, RL coin-bet e + e-Bonferroni & 0.007 & 0.50 & 7.04 & 0.05 & 0.000 & 0.56 & 6.17 & 0.00 & 18.60\\[2pt]
\textbf{PC, e-Lancaster + e-BH} & 0.017 & 0.80 & 3.03 & 0.17 & 0.008 & 0.75 & 3.63 & 0.08 & 1.92\\
\textbf{PC, e-Lancaster + e-Bonferroni} & 0.009 & 0.71 & 4.11 & \underline{0.09} & 0.002 & 0.63 & 5.18 & 0.02 & 1.92\\
\textbf{PC, e-NCP + e-BH} & 0.015 & 0.77 & 3.33 & 0.15 & 0.005 & 0.75 & 3.52 & 0.06 & 176.90\\
\textbf{PC, e-NCP + e-Bonferroni} & 0.008 & 0.69 & 4.45 & \underline{0.08} & 0.002 & 0.64 & 5.02 & 0.02 & 176.90\\
\textbf{PC, e-KDE + e-BH} & 0.013 & 0.75 & 3.68 & 0.12 & 0.003 & 0.69 & 4.35 & 0.03 & 2.70\\
\textbf{PC, e-KDE + e-Bonferroni} & 0.011 & 0.65 & 4.94 & \underline{0.09} & 0.002 & 0.57 & 6.04 & 0.02 & 2.70\\
\textbf{PC, e-mix + e-BH} & 0.017 & 0.79 & 3.12 & 0.17 & 0.007 & 0.76 & 3.45 & 0.08 & 232.30\\
\textbf{PC, e-mix + e-Bonferroni} & 0.010 & 0.71 & 4.17 & \underline{0.09} & 0.002 & 0.65 & 4.90 & 0.02 & 232.30\\
\bottomrule\end{tabular}

\end{table}

\section{Choice of the truncation order}\label{sec:kchoice}

We compare e-Lancaster with a fixed truncation order $K\in\{1,2,3,4\}$ and with the mixtures over $K\in\{1,4\}$, used throughout the paper, and over $K\in\{1,\dots,4\}$, all with the doubly normalised score of Step~3. Table~\ref{tab:kchoice1} uses single tests with the scenarios of \S\ref{sec:reyero}, a high-frequency sine ($0.6\sin4X$) and a cubic link ($0.15(X^3-3X)$), 200 runs each; Table~\ref{tab:kchoice2} uses the eight-node graphs of \S\ref{sec:consistency-exp} with spline conditionals and e-BH, 20 runs.

\begin{table}[htbp]\centering\footnotesize
\caption{Single CI test: rejection rate of $e\ge20$ for e-Lancaster with fixed or mixed truncation order, 200 runs.}\label{tab:kchoice1}
\begin{tabular}{lrcccccc}\toprule
scenario & $n$ & $K=1$ & $K=2$ & $K=3$ & $K=4$ & mix $\{1,4\}$ & mix $\{1,\dots,4\}$\\\midrule
null & 500 & 0.00 & 0.01 & 0.01 & 0.01 & 0.01 & 0.01\\
 & 1000 & 0.00 & 0.01 & 0.01 & 0.01 & 0.01 & 0.01\\[2pt]
linear & 500 & 0.96 & 0.94 & 0.90 & 0.77 & 0.94 & 0.94\\
 & 1000 & 1.00 & 1.00 & 1.00 & 1.00 & 1.00 & 1.00\\[2pt]
sine & 500 & 0.71 & 0.67 & 0.99 & 0.99 & 0.99 & 0.99\\
 & 1000 & 0.99 & 0.97 & 1.00 & 1.00 & 1.00 & 1.00\\[2pt]
sine 4x & 500 & 0.00 & 0.00 & 0.09 & 0.12 & 0.05 & 0.05\\
 & 1000 & 0.00 & 0.00 & 0.23 & 0.21 & 0.14 & 0.15\\[2pt]
quadratic & 500 & 0.00 & 1.00 & 0.99 & 0.99 & 0.99 & 1.00\\
 & 1000 & 0.00 & 1.00 & 1.00 & 1.00 & 1.00 & 1.00\\[2pt]
cubic & 500 & 0.01 & 0.03 & 0.48 & 0.40 & 0.35 & 0.39\\
 & 1000 & 0.12 & 0.20 & 0.95 & 0.95 & 0.94 & 0.95\\[2pt]
variance & 500 & 0.00 & 1.00 & 0.99 & 0.99 & 0.99 & 1.00\\
 & 1000 & 0.01 & 1.00 & 1.00 & 1.00 & 1.00 & 1.00\\
\bottomrule\end{tabular}

\end{table}

\begin{table}[htbp]\centering\footnotesize
\caption{Eight-node DAGs with nonlinear edges, spline conditionals, exhaustive search over $|S|\le2$, e-BH at $q=0.1$, 20 runs. The FDR is zero for every variant except $K=4$ at $n=2000$ (0.006).}\label{tab:kchoice2}
\begin{tabular}{lcccc}\toprule
 & \multicolumn{2}{c}{$n=1000$} & \multicolumn{2}{c}{$n=2000$}\\\cmidrule(lr){2-3}\cmidrule(lr){4-5}
truncation & power & SHD & power & SHD\\\midrule
$K=1$ & 0.59 & 3.25 & 0.62 & 3.00\\
$K=2$ & 0.88 & 1.00 & 0.94 & 0.45\\
$K=3$ & 0.92 & 0.65 & 0.97 & 0.20\\
$K=4$ & 0.88 & 0.95 & 0.97 & 0.30\\
mix $\{1,4\}$ & 0.88 & 0.95 & 0.97 & 0.25\\
mix $\{1,\dots,4\}$ & 0.91 & 0.75 & 0.97 & 0.20\\
\bottomrule\end{tabular}

\end{table}

\begin{itemize}
\item \emph{All variants are valid}: under the null they reject in at most 1\% of the runs, and on the graphs no variant has a false edge except $K=4$ in one run at $n=2000$.
\item \emph{A small fixed $K$ is blind to what it cannot represent.} With $K=1$ the score is Spearman's correlation: it misses quadratic and spread dependence entirely, and on the graphs its power stops at about 0.6. With $K=2$ it misses odd nonlinear links (sine 0.67 and cubic 0.03 at $n=500$).
\item \emph{A large fixed $K$ costs power when the dependence is simple}: for linear dependence at $n=500$, $K=4$ rejects in 77\% of the runs against 96\% for $K=1$, because it spreads the bet over sixteen coefficients.
\item \emph{The mixtures are never far from the best fixed order and never fail.} On single tests both are within a few points of the best fixed $K$ in every row except the cubic link at $n=500$ (0.35 and 0.39 against 0.48 for $K=3$); on the graphs the mixture over $K\in\{1,\dots,4\}$ matches the best fixed order ($K=3$: power 0.92 and 0.97, SHD 0.65 and 0.20), and the mixture over $\{1,4\}$ is slightly behind at $n=1000$ (power 0.88, SHD 0.95). The best fixed order depends on the unknown dependence, which is why we mix; including all orders up to four is a little better than $\{1,4\}$, at twice the cost of fitting.
\item \emph{Oscillating dependence is beyond a short expansion}: for $0.6\sin4X$ no variant rejects in more than 23\% of the runs at $n=1000$; this requires a larger $K$ or the learned basis of e-NCP.
\end{itemize}

\section{Residuals versus conditional transforms}\label{sec:residual}

Single test $X\indep Y\mid Z$ with $Z\sim N(0,1)$, $n=1000$, 200 runs: a homoscedastic null ($X=0.5Z+\varepsilon_1$, $Y=0.5Z+\varepsilon_2$), a heteroscedastic null ($X=0.5Z+s(Z)\varepsilon_1$, $Y=0.5Z+s(Z)\varepsilon_2$, $s(z)=0.3+|z|$), linear dependence ($Y=0.5Z+0.3X+\varepsilon_2$) and dependence in the spread ($Y=0.5Z+(0.4+0.6|X|)\varepsilon_2$). All methods use cubic-spline regressions on $Z$. Residual HSIC: HSIC permutation test (100 permutations) on the residuals of $X$ and $Y$. GCM: normalised residual covariance. e-Lancaster with the residual transform: $U$ is the empirical distribution function of the training residuals at the test residual, a location model. e-Lancaster with the location-scale transform: the residuals are divided by a fitted scale $\hat s(z)=\exp\{\hat g(z)/2\}$, where $\hat g$ is the regression of $\log(\hat\varepsilon^2+10^{-8})$ on the same cubic-spline basis in $Z$ (a truncated power basis with knots at $-1,-\frac13,\frac13,1$), and the standardised residuals are mapped to $(0,1)$ by the empirical distribution function of the standardised training residuals, $(r+\frac12)/(n_0+1)$ with $r$ the number of training values below. The same transforms are used in \S\ref{sec:moments}. Rejection is $p\le0.05$ or $e\ge20$.

\begin{table}[htbp]\centering\footnotesize
\caption{Residuals versus conditional transforms: rejection rates, 200 runs, $n=1000$. Underlined: false rejections far above the nominal level.}\label{tab:residual}
\resizebox{\textwidth}{!}{\begin{tabular}{lcccc}\toprule
scenario & residual HSIC & GCM & e-Lancaster, residual transform & e-Lancaster, location-scale transform\\\midrule
null, homoscedastic & 0.03 & 0.03 & 0.00 & 0.00\\
null, heteroscedastic & \underline{1.00} & 0.07 & \underline{0.99} & 0.01\\
linear & 1.00 & 1.00 & 1.00 & 1.00\\
spread & 1.00 & 0.02 & 1.00 & 0.99\\
\bottomrule\end{tabular}
}
\end{table}

Under the heteroscedastic null both residual-based tests of independence fail, the HSIC test and e-Lancaster built on a location model, because the residuals of $X$ and $Y$ share the scale $s(Z)$. The GCM stays close to its level, since it uses only the covariance, but for the same reason it is blind to dependence in the spread (2\%). e-Lancaster with location-scale transforms is valid under both nulls and detects both alternatives. The relevant distinction is therefore not residuals against e-values, but how much of the conditional law the transform removes.

\section{Which features of the conditional law are detected}\label{sec:moments}

Which features of the conditional law of $Y$ given $(X,Z)$ does each test detect? We take $Z\sim N(0,1)$, $X=0.5Z+\varepsilon_1$ and $Y=0.5Z+\eta$, where $\eta$ depends on $\varepsilon_1$ through a single feature of its conditional law: its mean (linearly, $\eta=0.3\varepsilon_1+\varepsilon_2$, or quadratically, $\eta=0.4(\varepsilon_1^2-1)/\sqrt2+\varepsilon_2$); its spread ($\eta=(0.4+0.6|\varepsilon_1|)\varepsilon_2$); its skewness ($\eta=\sqrt{1-w^2}\,\varepsilon_2+w\,\mathrm{sign}(\varepsilon_1)(E-1)$ with $E\sim\mathrm{Exp}(1)$ and $w=0.9$, so that the conditional mean and variance do not depend on $X$); or its tails ($\eta$ Gaussian if $\varepsilon_1<0$ and a $t_5$ variable scaled to variance one otherwise, so that mean, variance and skewness do not depend on $X$). Two null scenarios, with constant and with $Z$-dependent spread, check the level. All regressions are cubic splines in $Z$; e-Lancaster uses location-scale transforms. Table~\ref{tab:moments} reports rejection rates over 200 runs with $n=1000$ and $n=2000$; KCI, whose cost is cubic in $n$, is run at $n=1000$ only.

\begin{table}[htbp]\centering\footnotesize
\caption{Rejection rates of a single CI test, 200 runs (p-values at $0.05$, e-values at $e\ge20$); the rows give the feature of the conditional law of $Y$ that changes with $X$. Underlined: false rejections above $0.075$. The Monte Carlo standard error of a rate near $0.05$ is $0.015$.}\label{tab:moments}
\resizebox{\textwidth}{!}{\setlength{\tabcolsep}{3.5pt}
\begin{tabular}{lccccccccc}\toprule
& \multicolumn{5}{c}{$n=1000$} & \multicolumn{4}{c}{$n=2000$}\\\cmidrule(lr){2-6}\cmidrule(lr){7-10}
changes in & GCM & res.\ HSIC & KCI & e-Lanc. & e-Lanc.\ $K{=}8$ & GCM & res.\ HSIC & e-Lanc. & e-Lanc.\ $K{=}8$\\\midrule
null, homoscedastic & 0.07 & 0.07 & 0.07 & 0.01 & 0.01 & 0.04 & 0.07 & 0.01 & 0.00\\
null, heteroscedastic & 0.03 & \underline{1.00} & 0.05 & 0.00 & 0.00 & \underline{0.09} & \underline{1.00} & 0.01 & 0.00\\[2pt]
mean, linear & 1.00 & 1.00 & 1.00 & 1.00 & 1.00 & 1.00 & 1.00 & 1.00 & 1.00\\
mean, quadratic & 0.06 & 1.00 & 1.00 & 1.00 & 0.96 & 0.05 & 1.00 & 1.00 & 1.00\\
variance & 0.07 & 1.00 & 1.00 & 1.00 & 0.99 & 0.07 & 1.00 & 1.00 & 1.00\\
skewness & 0.05 & 1.00 & 1.00 & 0.98 & 0.95 & 0.05 & 1.00 & 1.00 & 1.00\\
tails & 0.06 & 0.45 & 0.29 & 0.03 & 0.02 & 0.06 & 0.74 & 0.10 & 0.03\\
\bottomrule\end{tabular}
}
\end{table}

e-Lancaster detects dependence in the mean, linear or not, in the spread and in the skewness in 98--100\% of the runs at $n=1000$ and in all runs at $n=2000$, and is the most conservative under both nulls (at most 1\% false rejections). The GCM, which measures the residual covariance, sees only the linear mean ($0.05$--$0.07$ elsewhere), and an HSIC test on the residuals detects everything but also rejects the heteroscedastic null in every run. KCI has the same power as e-Lancaster in these scenarios, at a cost cubic in $n$. Dependence confined to the tails is the hard case for every method: at $n=1000$ KCI detects it in 29\% of the runs, residual HSIC in 45\% and e-Lancaster in 3\%; at $n=2000$ e-Lancaster reaches 10\% and residual HSIC 74\%, but the latter is not valid under heteroscedasticity, and the GCM exceeds the level there too ($0.09$). A change from Gaussian to $t_5$ tails moves little probability mass, and it does so in the extreme quantiles, where low-degree Legendre polynomials on a grid of 50 cells carry little weight; a larger $K$ does not help, since it adds variance faster than signal.

\section{Symmetrisation: average, minimum, or a doubly normalised score}\label{sec:symm}

The e-value normalised in $u$ only is exact when the law of $X$ given $Z$ is correct; the one normalised in $v$ only, when the law of $Y$ given $Z$ is. Their average, used in an earlier version of the method, is valid only if both laws are correct: when clipping is active, the direction normalised in $v$ has a first-order bias if only the law of $X$ is correct (Theorem~\ref{thm:dr} with the roles exchanged). Two constructions are valid if either law is correct: the minimum of the two directional e-values, which is at most the valid one, and the doubly normalised score of Step~3, which is the one we use (mean at most one if either law is correct). Table~\ref{tab:symmval} checks validity when one conditional law is wrong, Table~\ref{tab:symmpow} compares power on single tests, and Table~\ref{tab:symmgraph} compares the three constructions on the eight-node graphs of \S\ref{sec:consistency-exp}.

\begin{table}[htbp]\centering\footnotesize
\caption{Validity under $H_0$: $X=0.7Z+\varepsilon_1$, $Y=0.7Z+(0.5+0.5|Z|)\varepsilon_2$; each transform is either exact or a homoscedastic Gaussian with linear mean fitted on the training half (wrong for $Y$). Rejection rate of $e\ge20$ and, in brackets, mean of $\min(e,1000)$; 1000 runs.}\label{tab:symmval}
\begin{tabular}{llrccc}\toprule
law of $X$ & law of $Y$ & $n$ & average & minimum & doubly normalised\\\midrule
exact & exact & 500 & 0.002 [0.95] & 0.002 [0.94] & 0.003 [0.96]\\
exact & exact & 2000 & 0.004 [1.12] & 0.004 [1.12] & 0.004 [1.13]\\
exact & wrong & 500 & 0.004 [1.03] & 0.004 [1.02] & 0.004 [1.03]\\
exact & wrong & 2000 & 0.003 [0.98] & 0.003 [0.98] & 0.002 [0.97]\\
wrong & exact & 500 & 0.004 [1.00] & 0.004 [0.99] & 0.004 [0.98]\\
wrong & exact & 2000 & 0.003 [1.00] & 0.003 [1.00] & 0.002 [1.00]\\
\bottomrule\end{tabular}

\end{table}

\begin{table}[htbp]\centering\footnotesize
\caption{Single tests with estimated conditionals (scenarios of Table~\ref{tab:kchoice1}): rejection rate of $e\ge20$, 200 runs.}\label{tab:symmpow}
\begin{tabular}{lrccc}\toprule
scenario & $n$ & average & minimum & doubly normalised\\\midrule
null & 500 & 0.01 & 0.01 & 0.01\\
 & 1000 & 0.01 & 0.01 & 0.01\\
linear & 500 & 0.94 & 0.94 & 0.94\\
 & 1000 & 1.00 & 1.00 & 1.00\\
sine & 500 & 0.99 & 0.99 & 0.99\\
 & 1000 & 1.00 & 1.00 & 1.00\\
quadratic & 500 & 0.99 & 0.99 & 0.99\\
 & 1000 & 1.00 & 1.00 & 1.00\\
cubic & 500 & 0.40 & 0.39 & 0.39\\
 & 1000 & 0.91 & 0.91 & 0.91\\
variance & 500 & 1.00 & 1.00 & 1.00\\
 & 1000 & 1.00 & 1.00 & 1.00\\
\bottomrule\end{tabular}

\end{table}

\begin{table}[htbp]\centering\footnotesize
\caption{Eight-node DAGs with nonlinear edges, exhaustive search over $|S|\le2$, 20 runs; $q=0.1$, $\alpha=0.05$.}\label{tab:symmgraph}
\begin{tabular}{llcccc}\toprule
conditionals, $n$ & construction & FDR (e-BH) & power (e-BH) & SHD (e-BH) & FWER (e-Bonf.)\\\midrule
splines, 1000 & average & 0.000 & 0.89 & 0.90 & 0.00\\
 & minimum & 0.000 & 0.89 & 0.90 & 0.00\\
 & doubly normalised & 0.000 & 0.88 & 0.95 & 0.00\\[2pt]
quadratic, 1000 & average & 0.020 & 0.90 & 0.95 & 0.05\\
 & minimum & 0.020 & 0.90 & 0.95 & 0.05\\
 & doubly normalised & 0.020 & 0.90 & 0.95 & 0.05\\[2pt]
quadratic, 2000 & average & 0.096 & 0.98 & 1.05 & 0.35\\
 & minimum & 0.096 & 0.98 & 1.05 & 0.35\\
 & doubly normalised & 0.096 & 0.98 & 1.05 & 0.35\\
\bottomrule\end{tabular}

\end{table}

In these simulations the three constructions are indistinguishable. Even with one wrong conditional law the average does not reject more than the other two (Table~\ref{tab:symmval}): under the null the estimated coefficients are of order $n_0^{-1/2}$ and clipping is rarely active, so the failure of the average is a matter of guarantee rather than of observed error. Power differs by at most 0.01 on single tests and graphs. With quadratic conditionals at $n=2000$, where both conditional laws are wrong for the sine and $\tanh$ edges, all three lose error control in the same way: no symmetrisation protects against two wrong conditional laws. We therefore use the doubly normalised score, which has the guarantee at no cost in power and also removes the numerical quadrature of the earlier normaliser.

\section{Same score, two calibrations: e-values against CRT p-values}\label{sec:samescore}

To separate the contribution of the score from that of the e-value calibration, we use the same doubly normalised Lancaster score, with the same split, transforms and fitted coefficients, in two ways: as the e-value of Step~3, rejected when $e\ge20$ or combined by e-BH and e-Bonferroni; and as the statistic $T=\log e$ of a conditional randomisation test, whose null distribution is obtained by redrawing $U_t$ from its model-X law (uniform, independently of $(V_t,Z_t)$) $B=199$ times, with edge p-values $\max_Sp$ combined by BH, Benjamini--Yekutieli or Bonferroni. Single tests use the scenarios of Table~\ref{tab:kchoice1} with estimated quadratic conditionals (200 runs); graphs use the eight-node DAGs of \S\ref{sec:consistency-exp} with spline conditionals (20 runs).

\begin{table}[htbp]\centering\footnotesize
\caption{Single CI test: rejection rate of the same Lancaster score calibrated as an e-value ($e\ge20$) or as a CRT p-value ($p\le0.05$, $B=199$), 200 runs.}\label{tab:samescore1}
\begin{tabular}{lrcc}\toprule
scenario & $n$ & e-value ($e\ge20$) & CRT p-value ($p\le0.05$)\\\midrule
null & 500 & 0.00 & 0.08\\
 & 1000 & 0.00 & 0.06\\[2pt]
linear & 500 & 0.93 & 1.00\\
 & 1000 & 1.00 & 1.00\\[2pt]
sine & 500 & 0.99 & 1.00\\
 & 1000 & 1.00 & 1.00\\[2pt]
quadratic & 500 & 0.99 & 1.00\\
 & 1000 & 1.00 & 1.00\\[2pt]
cubic & 500 & 0.39 & 0.70\\
 & 1000 & 0.90 & 0.97\\[2pt]
variance & 500 & 0.99 & 1.00\\
 & 1000 & 1.00 & 1.00\\
\bottomrule\end{tabular}

\end{table}

\begin{table}[htbp]\centering\footnotesize
\caption{Eight-node DAGs, spline conditionals, $|S|\le2$, 20 runs; $q=0.1$, $\alpha=0.05$. Same score; edge e-values $\min_Se$, edge p-values $\max_Sp$. With $B=199$ the smallest CRT p-value is $0.005>\alpha/m$, so Bonferroni cannot reject.}\label{tab:samescore2}
\begin{tabular}{llcccc}\toprule
$n$ & procedure & FDR & power & SHD & FWER\\\midrule
1000 & e-value + e-BH & 0.000 & 0.88 & 0.95 & 0.00\\
 & e-value + e-Bonferroni & 0.000 & 0.82 & 1.40 & 0.00\\
 & CRT p-value + BH & 0.000 & 0.96 & 0.30 & 0.00\\
 & CRT p-value + Benjamini--Yekutieli & 0.000 & 0.88 & 1.00 & 0.00\\
 & CRT p-value + Bonferroni & 0.000 & 0.00 & 8.00 & 0.00\\[2pt]
2000 & e-value + e-BH & 0.000 & 0.97 & 0.25 & 0.00\\
 & e-value + e-Bonferroni & 0.000 & 0.94 & 0.45 & 0.00\\
 & CRT p-value + BH & 0.006 & 0.98 & 0.20 & 0.05\\
 & CRT p-value + Benjamini--Yekutieli & 0.000 & 0.97 & 0.20 & 0.00\\
 & CRT p-value + Bonferroni & 0.000 & 0.00 & 8.00 & 0.00\\
\bottomrule\end{tabular}

\end{table}

\begin{itemize}
\item \emph{For a single test the p-value calibration is more powerful.} The threshold $e\ge20$ is conservative, being justified by Markov's inequality, whereas the CRT uses the null distribution of the statistic: for the cubic link at $n=500$ the rejection rate is 0.70 against 0.39. The CRT exceeds the nominal level under the null (0.06--0.08), because with estimated conditionals the redrawn $U$ is uniform while the observed one is not; the e-value, whose bias is of second order, does not reject.
\item \emph{On graphs, most of the power comes from the score.} With a procedure valid under arbitrary dependence the two calibrations are equivalent: e-BH and Benjamini--Yekutieli on the CRT p-values have the same power (0.88 at $n=1000$ and 0.97 at $n=2000$) and no false edge. BH on the CRT p-values is more powerful (0.96 at $n=1000$) and had no false edge here, but its FDR control requires positive dependence, which edge p-values $\max_Sp$ computed from shared data are not known to satisfy. Bonferroni needs $B\ge m/\alpha$ resamples per test, here more than 560, which over the 616 tests of a graph is costly; e-Bonferroni needs none.
\item \emph{What the e-value representation adds} is therefore not power at a fixed procedure, but guarantees without resampling: exact or doubly robust validity of each test, FDR control under arbitrary dependence, FWER control without a resampling budget, and the averaging of evidence across splits.
\end{itemize}


\begin{thebibliography}{40}\small
\bibitem[Albert et~al.(2022)]{albert2022hsic} Albert, M., Laurent, B., Marrel, A. and Meynaoui, A. (2022). Adaptive test of independence based on HSIC measures. \emph{Ann. Statist.} 50(2), 858--879.

\bibitem[Bello et~al.(2022)]{bello2022dagma} Bello, K., Aragam, B. and Ravikumar, P. (2022). DAGMA: learning DAGs via M-matrices and a log-determinant acyclicity characterization. \emph{NeurIPS}.

\bibitem[Benjamini and Hochberg(1995)]{bh1995} Benjamini, Y. and Hochberg, Y. (1995). Controlling the false discovery rate: a practical and powerful approach to multiple testing. \emph{J. R. Stat. Soc. B} 57(1), 289--300.

\bibitem[Benjamini and Yekutieli(2001)]{by2001} Benjamini, Y. and Yekutieli, D. (2001). The control of the false discovery rate in multiple testing under dependency. \emph{Ann. Statist.} 29(4), 1165--1188.

\bibitem[Berger(1982)]{berger1982} Berger, R.~L. (1982). Multiparameter hypothesis testing and acceptance sampling. \emph{Technometrics} 24(4), 295--300.

\bibitem[Bergsma(2011)]{bergsma2011partial} Bergsma, W. (2011). Nonparametric testing of conditional independence by means of the partial copula. arXiv:1101.4607.

\bibitem[Berrett et~al.(2020)]{berrett2020crt} Berrett, T.~B., Wang, Y., Barber, R.~F. and Samworth, R.~J. (2020). The conditional permutation test for independence while controlling for confounders. \emph{J. R. Stat. Soc. B} 82(1), 175--197.

\bibitem[Bianchi et~al.(2023)]{bianchi2023wpc} Bianchi, P., Elgui, K. and Portier, F. (2023). Conditional independence testing via weighted partial copulas. \emph{J. Multivariate Anal.} 193, 105120.

\bibitem[Cand\`es et~al.(2018)]{candes2018} Cand\`es, E., Fan, Y., Janson, L. and Lv, J. (2018). Panning for gold: model-X knockoffs for high dimensional controlled variable selection. \emph{J. R. Stat. Soc. B} 80(3), 551--577.

\bibitem[Chickering(2002)]{chickering2002} Chickering, D.~M. (2002). Optimal structure identification with greedy search. \emph{J. Mach. Learn. Res.} 3, 507--554.

\bibitem[Colombo and Maathuis(2014)]{colombo2014} Colombo, D. and Maathuis, M.~H. (2014). Order-independent constraint-based causal structure learning. \emph{J. Mach. Learn. Res.} 15, 3741--3782.

\bibitem[Csillag et~al.(2025)]{csillag2025ppe} Csillag, D., Struchiner, C.~J. and Goedert, G.~T. (2025). Prediction-powered e-values. \emph{ICML}, PMLR 267. arXiv:2502.04294.

\bibitem[Faltenbacher et~al.(2026)]{faltenbacher2026pcerrors} Faltenbacher, S., Wahl, J., Herman, R.~J. and Runge, J. (2026). How PC-based methods err: towards better reporting of assumption violations and small sample errors. In \emph{Proceedings of the 42nd Conference on Uncertainty in Artificial Intelligence}, PMLR 337, 1498--1519.

\bibitem[Gr\"unwald et~al.(2024a)]{grunwald2024safe} Gr\"unwald, P., de Heide, R. and Koolen, W. (2024a). Safe testing. \emph{J. R. Stat. Soc. B} 86(5), 1091--1128.

\bibitem[Gr\"unwald et~al.(2024b)]{grunwald2024modelx} Gr\"unwald, P., Henzi, A. and Lardy, T. (2024b). Anytime-valid tests of conditional independence under model-X. \emph{J. Amer. Statist. Assoc.} arXiv:2209.12637.

\bibitem[Harris and Drton(2013)]{harris2013npn} Harris, N. and Drton, M. (2013). PC algorithm for nonparanormal graphical models. \emph{J. Mach. Learn. Res.} 14, 3365--3383.

\bibitem[He and Sutherland(2026)]{he2026skci} He, Z. and Sutherland, D.~J. (2026). Sequential kernel-based conditional independence testing via adaptive betting. \emph{ICML}. arXiv:2606.18993.

\bibitem[Henzi and Law(2024)]{henzi2024rank} Henzi, A. and Law, M. (2024). A rank-based sequential test of independence. \emph{Biometrika} 111(4), 1169--1186.

\bibitem[Hoeffding(1963)]{hoeffding1963} Hoeffding, W. (1963). Probability inequalities for sums of bounded random variables. \emph{J. Amer. Statist. Assoc.} 58(301), 13--30.

\bibitem[Horn and Johnson(2013)]{horn2013} Horn, R.~A. and Johnson, C.~R. (2013). \emph{Matrix Analysis}, 2nd edn. Cambridge University Press.

\bibitem[Kalainathan et~al.(2020)]{kalainathan2020cdt} Kalainathan, D., Goudet, O. and Dutta, R. (2020). Causal Discovery Toolbox: uncovering causal relationships in Python. \emph{J. Mach. Learn. Res.} 21(37), 1--5.

\bibitem[Kalisch and B\"uhlmann(2007)]{kalisch2007} Kalisch, M. and B\"uhlmann, P. (2007). Estimating high-dimensional directed acyclic graphs with the PC-algorithm. \emph{J. Mach. Learn. Res.} 8, 613--636.

\bibitem[Kallenberg and Ledwina(1999)]{kallenberg1999} Kallenberg, W.~C.~M. and Ledwina, T. (1999). Data-driven rank tests for independence. \emph{J. Amer. Statist. Assoc.} 94(445), 285--301.

\bibitem[Kostic et~al.(2024)]{kostic2024ncp} Kostic, V.~R., Lounici, K., Pacreau, G., Turri, G., Novelli, P. and Pontil, M. (2024). Neural conditional probability for uncertainty quantification. \emph{NeurIPS} 37. arXiv:2407.01171.

\bibitem[Lancaster(1958)]{lancaster1958} Lancaster, H.~O. (1958). The structure of bivariate distributions. \emph{Ann. Math. Statist.} 29(3), 719--736.

\bibitem[Leiner et~al.(2025)]{leiner2025scalable} Leiner, J., Manzo, B., Ramdas, A. and Tansey, W. (2025). Scalable causal structure learning via amortized conditional independence testing. \emph{Proc. 4th Conf. Causal Learning and Reasoning (CLeaR)}, PMLR 275, 174--200.

\bibitem[Li and Wang(2009)]{li2009pcfdr} Li, J. and Wang, Z.~J. (2009). Controlling the false discovery rate of the association/causality structure learned with the PC algorithm. \emph{J. Mach. Learn. Res.} 10, 475--514.

\bibitem[Liu et~al.(2022)]{liu2022dcrt} Liu, M., Katsevich, E., Janson, L. and Ramdas, A. (2022). Fast and powerful conditional randomization testing via distillation. \emph{Biometrika} 109(2), 277--293.

\bibitem[Malinsky(2026)]{malinsky2026cautious} Malinsky, D. (2026). A cautious approach to constraint-based causal model selection. arXiv:2404.18232.

\bibitem[Neyman(1937)]{neyman1937} Neyman, J. (1937). ``Smooth test'' for goodness of fit. \emph{Skand. Aktuarietidskr.} 20, 149--199.

\bibitem[Niu et~al.(2024)]{niu2024reconciling} Niu, Z., Chakraborty, A., Dukes, O. and Katsevich, E. (2024). Reconciling model-X and doubly robust approaches to conditional independence testing. \emph{Ann. Statist.} 52(3). arXiv:2211.14698.

\bibitem[Petersen and Hansen(2021)]{petersen2021qr} Petersen, L. and Hansen, N.~R. (2021). Testing conditional independence via quantile regression based partial copulas. \emph{J. Mach. Learn. Res.} 22(70), 1--47.

\bibitem[Pearson(1900)]{pearson1900} Pearson, K. (1900). On the criterion that a given system of deviations from the probable in the case of a correlated system of variables is such that it can be reasonably supposed to have arisen from random sampling. \emph{Philos. Mag.} 50(302), 157--175.

\bibitem[Podkopaev and Ramdas(2023)]{podkopaev2023predictive} Podkopaev, A. and Ramdas, A. (2023). Sequential predictive two-sample and independence testing. \emph{NeurIPS} 36. arXiv:2305.00143.

\bibitem[Podkopaev et~al.(2023)]{podkopaev2023skit} Podkopaev, A., Bl\"obaum, P., Kasiviswanathan, S. and Ramdas, A. (2023). Sequential kernelized independence testing. \emph{ICML}, PMLR 202, 27957--27993.

\bibitem[Ramdas and Wang(2025)]{ramdas2025book} Ramdas, A. and Wang, R. (2025). Hypothesis testing with e-values. \emph{Found. Trends Statist.} 1(1--2), 1--390.

\bibitem[Ramdas et~al.(2023)]{ramdas2023game} Ramdas, A., Gr\"unwald, P., Vovk, V. and Shafer, G. (2023). Game-theoretic statistics and safe anytime-valid inference. \emph{Statist. Sci.} 38(4), 576--601.

\bibitem[Rayner and Best(1989)]{rayner1989} Rayner, J.~C.~W. and Best, D.~J. (1989). \emph{Smooth Tests of Goodness of Fit}. Oxford University Press, New York.

\bibitem[Reisach et~al.(2021)]{reisach2021} Reisach, A.~G., Seiler, C. and Weichwald, S. (2021). Beware of the simulated DAG! Causal discovery benchmarks may be easy to game. \emph{NeurIPS}.

\bibitem[Reyero-Lobo et~al.(2026)]{reyero2026sequential} Reyero-Lobo, A., Meziu, M., Arias, S.~U. and Gr\"unwald, P. (2026). Sequential conditional independence testing with machine learning models. arXiv:2610.11388.

\bibitem[Sachs et~al.(2005)]{sachs2005} Sachs, K., Perez, O., Pe'er, D., Lauffenburger, D.~A. and Nolan, G.~P. (2005). Causal protein-signaling networks derived from multiparameter single-cell data. \emph{Science} 308(5721), 523--529.

\bibitem[Scheidegger et~al.(2022)]{scheidegger2022wgcm} Scheidegger, C., H\"orrmann, J. and B\"uhlmann, P. (2022). The weighted generalised covariance measure. \emph{J. Mach. Learn. Res.} 23(273), 1--68.

\bibitem[Shaer et~al.(2023)]{shaer2023modelx} Shaer, S., Maman, G. and Romano, Y. (2023). Model-X sequential testing for conditional independence via testing by betting. \emph{AISTATS}, PMLR 206.

\bibitem[Shah and Peters(2020)]{shah2020hardness} Shah, R.~D. and Peters, J. (2020). The hardness of conditional independence testing and the generalised covariance measure. \emph{Ann. Statist.} 48(3), 1514--1538.

\bibitem[Sinkhorn and Knopp(1967)]{sinkhorn1967} Sinkhorn, R. and Knopp, P. (1967). Concerning nonnegative matrices and doubly stochastic matrices. \emph{Pacific J. Math.} 21(2), 343--348.

\bibitem[Spirtes et~al.(2000)]{spirtes2000} Spirtes, P., Glymour, C. and Scheines, R. (2000). \emph{Causation, Prediction, and Search}, 2nd ed. MIT Press.

\bibitem[Strobl et~al.(2019a)]{strobl2019pcp} Strobl, E.~V., Spirtes, P.~L. and Visweswaran, S. (2019a). Estimating and controlling the false discovery rate of the PC algorithm using edge-specific p-values. \emph{ACM Trans. Intell. Syst. Technol.} 10(5), 46. arXiv:1607.03975.

\bibitem[Strobl et~al.(2019b)]{strobl2019rcit} Strobl, E.~V., Zhang, K. and Visweswaran, S. (2019b). Approximate kernel-based conditional independence tests for fast non-parametric causal discovery. \emph{J. Causal Inference} 7(1).

\bibitem[Szabadv\'ary(2026)]{szabadvary2026legendre} Szabadv\'ary, J.~H. (2026). Betting on moments: Legendre jumper martingales for online exchangeability testing. arXiv:2606.20859.

\bibitem[Tsybakov(2009)]{tsybakov2009} Tsybakov, A.~B. (2009). \emph{Introduction to Nonparametric Estimation}. Springer.

\bibitem[Vovk and Wang(2021)]{vovk2021evalues} Vovk, V. and Wang, R. (2021). E-values: calibration, combination and applications. \emph{Ann. Statist.} 49(3), 1736--1754.

\bibitem[Wang and Ramdas(2022)]{wang2022ebh} Wang, R. and Ramdas, A. (2022). False discovery rate control with e-values. \emph{J. R. Stat. Soc. B} 84(3), 822--852.

\bibitem[Zhang(2019)]{zhang2019bet} Zhang, K. (2019). BET on independence. \emph{J. Amer. Statist. Assoc.} 114(528), 1620--1637.

\bibitem[Zhang et~al.(2011)]{zhang2011kci} Zhang, K., Peters, J., Janzing, D. and Sch\"olkopf, B. (2011). Kernel-based conditional independence test and application in causal discovery. \emph{UAI}.

\bibitem[Zhang et~al.(2026)]{zhang2026drci} Zhang, Y., Huang, L., Yang, Y. and Shao, X. (2026). Doubly robust conditional independence testing with generative neural networks. \emph{J. R. Stat. Soc. B} 88(1). arXiv:2407.17694.

\bibitem[Zheng et~al.(2018)]{zheng2018notears} Zheng, X., Aragam, B., Ravikumar, P. and Xing, E.~P. (2018). DAGs with NO TEARS: continuous optimization for structure learning. \emph{NeurIPS}.

\bibitem[Zheng et~al.(2020)]{zheng2020notearsmlp} Zheng, X., Dan, C., Aragam, B., Ravikumar, P. and Xing, E.~P. (2020). Learning sparse nonparametric DAGs. \emph{AISTATS}.

\end{thebibliography}
\end{document}